\documentclass[
nofootinbib,
amsmath,
amssymb,
aps,
prd]{revtex4-2}

\usepackage{graphicx}
\usepackage{graphics}
\usepackage{dcolumn}
\usepackage{bm}
\usepackage{mathtools}
\usepackage{physics}
\usepackage{dirtree}
\usepackage{xcolor}

\usepackage{todonotes}
\usepackage{dsfont}
\usepackage{lineno}

\newcommand{\rr}{\bm{r}}
\newcommand{\br}{\bm{r}}
\newcommand{\bq}{\bm{q}}
\newcommand{\beq}{\begin{equation}}
\newcommand{\eeq}{\end{equation}}
\newcommand{\beqa}{\begin{eqnarray}}
\newcommand{\eeqa}{\end{eqnarray}}
\newcommand{\wLambda}{{\widetilde\Lambda}}
\newcommand{\MC}{{\rm MC}}

\def\lsim{\raise0.3ex\hbox{$<$\kern-0.75em\raise-1.1ex\hbox{$\sim$}}}
\def\gsim{\raise0.3ex\hbox{$>$\kern-0.75em\raise-1.1ex\hbox{$\sim$}}}
\usepackage{hyperref}

\begin{document}

\preprint{APS/123-QED}

\title{Quarkonium in a hot quark-gluon plasma beyond the dipole limit: the QTRAJ-INF open-quantum-system code}

\author{Andrea Beraudo}
\email{beraudo@to.infn.it}
\affiliation{INFN - Sezione di Torino, via Pietro Giuria 1, I-10125 Torino, Italy}

\author{Miguel Ángel Escobedo}
\email{miguel.a.escobedo@ub.edu}
\affiliation{Departament de Física Quàntica i Astrofísica and Institut de Ciències del Cosmos, Universitat de Barcelona, Martí i Franquès 1, 08028 Barcelona, Catalonia, Spain}

\author{Jorge M. Mtz-Vera}
\email{jmtzvera@proton.me}
\affiliation{Dipartimento di Fisica,
Università di Torino and INFN Torino,
Via P. Giuria 1, I-10125 Torino, Italy}
\affiliation{Departament de Física Quàntica i Astrofísica and Institut de Ciències del Cosmos, Universitat de Barcelona, Martí i Franquès 1, 08028 Barcelona, Catalonia, Spain}

\author{Paolo Parotto}
\email{paolo.parotto@unito.it}
\affiliation{Dipartimento di Fisica,
Università di Torino and INFN Torino,
Via P. Giuria 1, I-10125 Torino, Italy
}

\date{\today}

\begin{abstract}
An improved numerical implementation of the open-quantum-system theory – the QTRAJ-INF code – is developed and applied to describe the evolution of heavy quark-antiquark pairs inside a hot deconfined medium. The natural phenomenological application of the setup will be the study of quarkonium production in relativistic heavy-ion collisions. 

In analogy to its parent version – QTRAJ 1.0 – the problem is formulated in terms of a Lindblad equation. In QTRAJ-INF, medium effects enter through gauge-field thermal correlators evaluated within the Hard Thermal Loop approximation. This gives rise both to screening corrections to the real $Q\overline Q$ potential and to an \emph{infinite} set of jump operators describing quantum transitions to different color and angular-momentum states of the pair which -- all together -- induce the development of an imaginary part in the $Q\overline Q$ potential, reminiscent of the optical potentials often employed in the study of nuclear reactions. The Lindblad equation is solved through a quantum-trajectories algorithm: a stochastic Monte Carlo evolution of the initial pair wave-function, eventually leading to an ensemble of independent trajectories differing for the sequence of occurred quantum transitions. Final observables are then evaluated by taking an average of the relevant quantum matrix elements over such an ensemble of wave-functions

At variance with a deterministic evolution of the density matrix, such a formulation of the problem is faster on its own and particularly suited to a parallel numerical implementation, representing the big advantage of the QTRAJ approach. Concerning the features of such a new version of the code, while the pNRQCD description of quarkonium implemented in QTRAJ 1.0 was based on a dipole limit -- valid for $rT \ll 1$ -- here we relax such an assumption, allowing one to treat also $Q\overline Q$ pairs with separation of order or larger than the Debye radius, thus extending the range of phenomenological applicability. 

Lastly, we display some numerical predictions of the new code for the survival probability of different bottomonium states in nuclear collisions at LHC energies, and we perform a systematic cross-check against QTRAJ 1.0 outcomes in the dipole regime.

\end{abstract}


\maketitle

\newpage

\begingroup
  \linespread{1.0}\selectfont
  \setlength{\parskip}{1pt}
  \tableofcontents
\endgroup
\newpage

\section{\label{sec:level1} Introduction}
Since the seminal work by Matsui and Satz~\cite{Matsui:1986dk}, the modification of quarkonium production in heavy-ion collisions (HICs) as compared to the proton-proton benchmark has been studied as a signature of the onset of color deconfinement.

There are several reasons supporting the usage of quarkonium as a probe of the fireball produced in HICs.
First of all, $Q\overline Q$ pairs\footnote{We prefer to use this more generic term, since quarkonium would implicitly entail its existence in the fireball as a well-defined eigenstate of the QCD Hamiltonian} can only be produced in hard processes occurring during the very first instants of the collision, much earlier than the formation of a thermalized Quark-Gluon Plasma (QGP). Hard nucleon-nucleon collisions take place during the crossing of the two Lorentz-contracted nuclei, lasting for a time $\tau_{\rm cross}\approx 2R_A/\gamma=2R_A\,m_p/E_{\rm beam}$,
{where $R_A\approx 6.5$ fm is the nuclear radius, $m_p$ is the proton mass, $E_{\rm beam}$ is the energy per nucleon in the circulating beam and $\gamma$ is the corresponding Lorentz factor}. At top RHIC and LHC energies one has $E_{\rm beam}\approx 100$ GeV and 2500 GeV, respectively. This translates into $\tau_{\rm cross}^{\rm RHIC}\approx 0.1$ fm/c and $\tau_{\rm cross}^{\rm LHC}\approx 5\cdot 10^{-3}$ fm/c.

Let us now consider the $Q\overline{Q}$ production mechanism at the partonic level, for instance in a gluon-fusion process. The formation time of the pair is set by the inverse virtuality of the intermediate state, providing the upper bound $\tau_{c\bar c}\,\lsim\, 1/2m_c\,\lsim\, 0.1 $ fm/c and $\tau_{b\bar b}\,\lsim\, 1/2m_b\,\lsim \,0.02 $ fm/c. These timescales are to compare with the estimates $\tau_0\sim 0.5$ fm/c for the start of the hydrodynamic evolution of the deconfined fireball, lasting for about 10 fm/c before freeze-out (FO). Furthermore, the rate of $Q\overline Q$ creation/annihilation reactions within the fireball is always much smaller than its expansion rate, or -- equivalently -- the heavy-quark (HQ) chemical equilibration time is much larger than the fireball lifetime (i.e. for charm at $T\!=\!400$ MeV one estimates $\Gamma_{\rm chem}^{-1}\approx 60$ fm/c~\cite{Bodeker:2012gs}). Concerning hadronization, the possibility of formation of heavy-flavor (HF) hadrons via excitation of $Q\overline Q$ pairs from the vacuum is completely negligible: {for instance, such a process is} suppressed by a factor $\sim 10^{-12}$ in {the string-fragmentation model implemented in} PYTHIA~\cite{Sjostrand:2006za}.
Hence, all the detected final-state HF hadrons (both open-HF and quarkonia) arise from $Q\overline Q$ pairs produced before the formation of a thermalized fireball and all the initially produced $Q\overline Q$ pairs probe the deconfined medium from its pre-equilibrium stage until hadronization.  

Furthermore, a rich set of $c\bar c$ and $b\bar b$ bound states exists in nature, covering a wide range of binding energies $E_b$ and root-mean-squared radii ${r_{\rm rms}}\equiv\sqrt{\langle r^2\rangle}$. This introduces physical scales referring to the pair -- the \emph{system}, in the language of Open Quantum Systems (OQSs)  -- which can be compared with intrinsic scales of the surrounding \emph{environment}, in particular the temperature, $T$, and the Debye screening radius, $r_D$, of chromoelectric interactions. Hence, different quarkonium states probe 
regimes in which the ratios of the above physical scales, $E_b/T$ and $r_{\rm rms}/r_D$, 
take very different values.

In Ref.~\cite{Matsui:1986dk}, the proposed mechanism for quarkonium suppression in HICs was the Debye screening of the attractive chromoelectric interaction of the pair due to the presence of the environment, the plasma. Based on screened $Q\overline Q$ potentials extracted from lattice-QCD calculations~\cite{Karsch:2000kv}, a sequential suppression model of charmonium yields moving from peripheral to central nuclear collisions was proposed~\cite{Digal:2001ue}, medium effects expected to be stronger for more spread and loosely-bound states.

Attempts of finding signatures of such a mechanism in data for $J/\psi$ production collected at SPS were carried out by the experimental collaborations in~\cite{NA50:2000brc,NA60:2006ncq}. 
Moving to higher center-of-mass energies, as the ones reached at RHIC and at the LHC, such a simple picture is complicated by the possibility of recombination~\cite{Braun-Munzinger:2000csl,Thews:2000rj,Grandchamp:2002wp} -- either during the propagation in the fireball or at the hadronization hypersurface -- since multiple $c\overline c$ pairs are produced in the same nuclear collision. In this case, a theoretical study addressing the in-medium evolution of a single $Q\overline Q$ pair has to be limited to bottomonium, whose production cross-section is much smaller.

An interesting conceptual progress was the discovery that the in-medium $Q\overline Q$ evolution can be described by an effective \emph{complex} potential (reminiscent of the optical potential employed in the study of nuclear reactions), whose imaginary part -- {as shown} in Refs.~\cite{Laine:2006ns,Beraudo:2007ky} -- simply arises from one-gluon-exchange collisions of the pair with the light thermal partons of the medium. Such collisions, when involving a color singlet $Q\overline Q$  pair, lead to a transition to an octet state, where the potential gets slightly repulsive and therefore cannot support bound states, thus providing a further mechanism of quarkonium suppression beside the color screening.

A framework to incorporate the effects of screening, collisions with medium partons and recombination within a consistent quantum-mechanical setup, without relying on a semiclassical approximation, is offered by the formalism of open quantum systems (OQSs)~\cite{Breuer:2007juk}, which was already applied to quarkonium suppression in Refs.~\cite{Akamatsu:2014qsa,Blaizot:2017ypk,Brambilla:2016wgg,Brambilla:2017zei,Blaizot:2015hya,Yao:2018nmy}. In this formalism the ensemble of all heavy quarks in the medium is regarded  as an open \emph{system} coupled to an external \emph{environment} by an interaction Hamiltonian (in most cases the system is represented by a single $Q\overline Q$ pair, but extensions to an arbitrary number of heavy quarks and antiquarks were also explored~\cite{Blaizot:2017ypk}). 
Then, one focuses on the evolution of the \emph{reduced density matrix} of the system, obtained by taking the trace over all possible states of the environment, which are not measured.
Such an evolution is described by a so-called master equation, and must preserve the fundamental properties of a density matrix, which must be Hermitian, with non-negative eigenvalues and unit trace. The equation that, within a Markovian approximation (i.e. in the absence of memory effects), respects the above constraints is called Lindblad or GKSL equation~\cite{Lindblad:1975ef,Gorini:1975nb}.

Even in the case of a homogeneous and static environment, solving the Lindblad equation is a computationally expensive task. Moreover, to get realistic phenomenological predictions for quarkonium production in HIC's one has to consider as an environment a highly inhomogeneous fireball undergoing a hydrodynamic expansion. A Monte Carlo approach is much more suited to address such a situation. In particular, the so-called quantum trajectories (or Monte Carlo wave-function) method \cite{Dalibard:1992zz,Daley_2014} is adopted. In this method instead of solving a deterministic Lindblad equation for a $N_H\times N_H$ reduced density 
matrix -- $N_H$ being the dimensions of the Hilbert space of the system -- one performs a stochastic evolution of the wave-function, an array of size $N_H$.
The drawback is that, in order to have small statistical errors, the final observables must be obtained by taking an average over a large sample of stochastic trajectories followed by every instance of the wave-function. However, being the trajectories independent, this part of the problem can be trivially parallelized.

The quantum-trajectories method was applied to the problem of quarkonium production in {HICs} in Ref.~\cite{Brambilla:2020qwo}, leading to a public release of the QTRAJ 1.0 code~\cite{Omar:2021kra}. Actually, the above studies refer to the so-called dipole limit, in which $r_QT\ll 1$, $r_Q$ being the size of the pair and $T$ the medium temperature. The last inequality can equivalently be written as $r_Q/r_D\ll 1$, since for realistic values of the coupling the Debye mass $m_D\equiv 1/r_D$ is connected to the temperature by a coefficient of order unity.

The studies carried out in Refs.~\cite{Brambilla:2020qwo,Omar:2021kra} were based on potential non-relativistic QCD (pNRQCD) \cite{Pineda:1997bj,Brambilla:1999xf}, an Effective Field Theory ({EFT}) useful for non-relativistic systems in which the hierarchy $M_Q\gg \frac{1}{r_Q}\gg E_b$ is fulfilled (being $M_Q$ the heavy quark mass and $E_b$ the binding energy). 
Notice that this last scale hierarchy is certainly satisfied by any Coulomb-like bound state at weak coupling, for which it reduces to $\mu\gg \alpha\,\mu/n^2\gg (1/2)\,\alpha^2\,\mu/n^2$, $\mu$ being the reduced mass of the system, $\alpha\equiv C_F \alpha_s$ the effective Coulomb coupling for a color-singlet $Q\overline Q$ pair and $n$ the principal quantum number. Switcing on the temperature, the master equation in the case $r_QT\ll 1$ was studied in \cite{Brambilla:2016wgg,Brambilla:2017zei}. If one further restricts to the ${\frac{1}{r_Q}}\gg T\gg E_b$ regime, a Lindblad equation is obtained, with the needed information about the medium encoded in few transport coefficients. This Lindblad equation was studied using the quantum trajectories method in \cite{Brambilla:2020qwo} and the corresponding code, QTRAJ 1.0, was made publicly available \cite{Omar:2021kra}. Later developments included several improvements, like the inclusion of $\frac{E_b}{T}$ corrections \cite{Brambilla:2022ynh}. The approach based on pNRQCD and QTRAJ 1.0 compares well with experimental observations and, at the moment, it is the only fully quantum three-dimensional computation of quarkonium suppression.

Nevertheless, the fact that QTRAJ 1.0 is only applicable in the dipole limit is a severe limitation.
As a back-of-the envelope estimate, considering that $r_D\sim 1/gT$, with $g\approx 2$, and taking as an initial and final temperature of the in-medium evolution the values $T_i\approx 0.5$ GeV and $T_f\approx 0.2$ GeV, one gets that the Debye radius varies in the range $0.2\,\lsim\, r_D\lsim\, 0.5$ fm.
Hence, the approximation $r\ll r_D$ is only valid for the more tightly bounded states, like $\Upsilon(1S)$. The applicability is more dubious for bottomonium excited states and {for the entire} charmonium spectrum.

In this work, we aim to relax the dipole limit implemented in QTRAJ 1.0, exploring a kinematical regime in which a Lindblad equation is also found: the case in which quarkonium's evolution is well described within the one-gluon-exchange ({OGE}) approximation \cite{Blaizot:2017ypk}.
This endeavor requires overcoming several technical challenges, which we will thoroughly discuss in our manuscript,
but in return it will allow the application of the QTRAJ approach
to broader range of physical systems, including excited bottomonium states and charmonium. For the moment, let us just briefly summarize these challenges. In the quantum trajectories method, the evolution of quarkonium is seen as an evolution with a non-Hermitian Hamiltonian interrupted by random quantum jumps. In the dipole limit, these jumps can change the {orbital} angular momentum of the pair by {one unit ($\Delta\ell=\pm 1$)}. However, in the implementation proposed in this manuscript, we can have transitions in which the angular momentum {changes} by an arbitrary {integer amount}. Moreover, while in the dipole limit quantum transitions are described by a finite set of operators, we will show that in the {OGE} approximation we have an infinite continuum amount of possible jumps, depending on the momentum of the exchanged gluon. 

Our manuscript is structured as follows: in {Sec.}~\ref{sec:OQS} we review the generalities of the Open Quantum Systems (OQS) approach as applied to quarkonium suppression. In {Sec.~\ref{sec:plane}} we illustrate how, {in the case of an isotropic medium, the problem can be formulated in a spherical basis, thus reducing the dimensionality of the problem. Sec.~\ref{sec:QTmethod} is devoted to the description of the Quantum-Trajectories method and of its application to in-medium quarkonium evolution. In Sec.~\ref{sec:dipole} we discuss the dipole limit, $r_Q/r_D\ll 1$, of our results, exploring its (limited) range of validity in actual phenomenological applications and studying in which domain pNRQCD results are recovered. In Sec.~\ref{sec:numerical},
as an illustration of the potential of the method, we present numerical results for bottomonium production in HICs, obtained by adopting a schematic description of the fireball evolution. Finally, in Sec.~\ref{sec:conclusions}, we summarize the main theoretical advances achieved through the development of our improved open-quantum-systems framework for describing the dynamics of $Q\overline Q$ pairs in a deconfined QCD plasma, and discuss the challenges that remain to be addressed before reliable predictions for bottomonium production in heavy-ion collisions can be made.}

\section{\label{sec:OQS} Quarkonium as an OQS: the Master Equation approach.}

In order to fix the notation and for the benefit of the reader, we review some concepts of the OQS framework \cite{Breuer:2007juk}. The density matrix of an isolated quantum system evolves via the Liouville--von Neumann equation:
\begin{equation}
\frac{d \rho}{dt} = -i\left[ H,\rho \right]\,.\label{eq:LvN}    
\end{equation}
 If one is interested in the evolution of a quantum system interacting with an environment, it is useful to formally define the \emph{universe} as the union of a \emph{system} ($Q$ in the following, for the heavy quarks) and an \emph{environment} ($E$).

{In this case it is useful to decompose its Hamiltonian as follows:
\begin{equation}
    H=H_Q\otimes \mathds{1}_E+\mathds{1}_Q\otimes H_E+H_I\,,\label{eq:Hfull}
\end{equation}
where $H_Q$ ($H_E$) is the Hamiltonian acting only on the system (environment) and $H_I$ is the interaction Hamiltonian, coupling the system to the environment, with general structure
\begin{equation}
    H_I\equiv A_Q\otimes B_E\,.
\end{equation}}
 The reduced density matrix of the system $\rho_Q$ is then obtained by tracing the full density matrix over the environment degrees of freedom, namely:
\begin{equation}
    \text{tr}_{\text{E}} \{ \rho \} \equiv \rho_Q\,.\label{eq:redDM}
\end{equation}
An equation that rules the evolution of the reduced density matrix is called a master equation. In general, deriving a master equation for a system is quite complex, and several types of master equations can exist for a given system. Among these, one of the most common is the Gorini–Kossakowski–Sudarshan–Lindblad (GKSL), or simply Lindblad, equation~\cite{Lindblad:1975ef,Gorini:1975nb}, {which} has the following form:
\begin{equation}
    \frac{\partial \rho_Q}{\partial t}=-i[H'_Q,\rho_Q]+\sum_n\left(C_n\rho_Q C_n^\dagger-\frac{1}{2}\{C_n^\dagger C_n,\rho_Q\}\right)\,.
    \label{eq:Lindblad_or}
\end{equation}
{In the above,} $H'_Q$ is a Hermitian Hamiltonian (possibly including medium effects, as discussed in the following) describing the unitary part of the evolution of the system, and the sum is taken over all possible quantum transitions described by the operators $C_n$, called \emph{collapse} or \emph{jump operators}. {This second contribution to the evolution equation is known as \emph{dissipator}.} 
The Lindblad equation is widely adopted in the literature, because all Markovian master equations that preserve the defining properties of a density matrix -- unit trace and non-negative eigenvalues -- can be shown to take this form~\cite{Gorini:1975nb,Lindblad:1975ef}. 
However, even taking the Markovian approximation, it is not always easy to derive the Lindblad equation of a system from a Hamiltonian describing the evolution of the universe. Moreover, the number of collapse operators in the Lindblad equation is not known \textit{a priori}; for instance, in the present case, there will be infinitely many such operators.

Focusing now on the case of a \(Q\overline Q\) pair interacting with a QGP, we identify the heavy-quark pair with the system and the QGP with the environment. Up to now, the Lindblad equation for in-medium quarkonium evolution has been discussed in two limits: the {dipole} limit $r_Q T \ll 1$ -- furthermore assuming $T\gg E_b$ -- addressed in Refs.~\cite{Brambilla:2016wgg, Brambilla:2017zei}, and the {OGE} limit considered in Refs.~\cite{Akamatsu:2014qsa,Blaizot:2017ypk,Blaizot:2018oev,Akamatsu:2020ypb}. So far, efficient tools to obtain phenomenological predictions from the Lindblad equation were only available in the {dipole} limit. Our motivation in this work is to develop these tools also for the {OGE} approximation.

To address this task, we work within the conceptual setup  presented in Refs.~\cite{Blaizot:2017ypk,Blaizot:2018oev}, briefly recalling the main steps leading to the formulation of the problem in terms of a Lindblad equation. We will be treating heavy quarks in NRQCD, neglecting terms suppressed by powers of $T/M_Q$, working in the Coulomb gauge for convenience, neglecting the center-of-mass motion and considering only the relative dynamics of a single $Q\overline Q$ pair. In the singlet-octet basis one has:
\begin{equation}
    H_Q=\begin{pmatrix}
        -\frac{\Delta}{M_Q}+V_s(r) & 0\\
        0 & -\frac{\Delta}{M_Q}+V_o(r)
    \end{pmatrix}\,,\label{eq:HQ}
\end{equation}
where $M_Q/2$ is the reduced mass of the pair and {the singlet/octet potentials are}
\begin{equation}
    V_s(r)=-C_F\frac{\alpha_s}{r}\,,\qquad
    V_o(r)=\frac{1}{2N_c}\frac{\alpha_s}{r}\,,
\end{equation}
$N_c=3$ being the number of colors.
Finally,
{neglecting $T/M_Q$ corrections (always strongly suppressed in the case of bottom quarks in a heavy-ion environment)}
{the interaction Hamiltonian}
\begin{equation}
    H_I=-g\int d^3x\, A_0^a(\bm{x})\,n^a(\bm{x})\,,\label{eq:HI}
\end{equation}
{only involves the coupling of the temporal component of the gauge field $A_0^a(\bm{x})$ with the color-charge density} $n^a(\bm{x})$ associated to the heavy quarks. For a single $Q\overline Q$ pair, $n^a(\bm x)$ reads:
\begin{equation}
n^a(\bm{x})=\delta^3(\bm{x}-\hat{\bm{r}}_Q)\,t^a\otimes \mathds{1}-\mathds{1}\otimes \delta^3(\bm{x}-\hat{\bm{r}}_{\,\overline Q})\,\tilde t^a\,,
\end{equation}
where $\hat{\bm{r}}_{Q/\overline Q}$ is the position operator of the quark/antiquark, $\tilde{t}^a\equiv(t^a)^T$ is a color matrix in the anti-fundamental representation and the minus sign reflects the opposite color charge carried by the antiquark.

Working in the singlet-octet basis, the reduced density matrix $\rho_Q$ defined in Eq.~(\ref{eq:redDM})
{would have the general $N_c^2\times N_c^2$ structure
\begin{equation}
    \rho_Q=\rho_s|s\rangle\langle s|+\sum_{c=1}^{N_c^2-1}\rho_o^c |o^c\rangle\langle o^c|\,.
\end{equation}
By exploiting the fact that there is no preferred orientation of the pair in color space, one can define
\begin{equation}
\rho_o^c\equiv\rho_o/(N_c^2-1)\quad{\rm and}\quad
|o\rangle\langle o|\equiv\frac{1}{N_c^2-1}\sum_c |o^c\rangle\langle o^c|\,,
\end{equation}}
so that, {at the price of losing information on the individual octet states}, $\rho_Q$ takes a simpler $2\times 2$ diagonal form in color space:
\begin{equation}
    \rho_Q=\left(\begin{array}{cc}
    \rho_s & 0 \\
    0 & \rho_o
    \end{array}\right)\,.
\end{equation}
{Taking the trace over all degrees of freedom but colors, ${\rm Tr}\rho_s$ is the probability for the pair to be in a singlet state, while ${\rm Tr}\rho_o$ gives the inclusive probability for the pair to be in any of the  octet states. If color is fully randomized one has ${\rm Tr}\rho_s=1/N_c^2$ and ${\rm Tr}\rho_o=(N_c^2-1)/N_c^2$.
We will use this equilibrium condition as a consistency check of our calculations}.

The most general equation governing the evolution of $\rho_Q$ is obtained by inserting Eqs.~(\ref{eq:Hfull}),~(\ref{eq:HQ}) and~(\ref{eq:HI}) into Eq.~(\ref{eq:LvN}), tracing then over all possible configurations of the environment $E$. In the following, the latter is assumed to be {homogeneous and isotropic, and} in a state of thermodynamic equilibrium at temperature $T=1/\beta$, described by the density matrix\footnote{Notice that this assumption prevents the direct application of the formalism developed here to the early pre-equilibrium stage, which is characterized by a strong local momentum-space anisotropy induced by the rapid longitudinal expansion of the fireball.
We defer the study of the $Q\overline Q$ dynamics in the pre-equilibrium phase to future work.}
\begin{equation}
    \rho_E=\frac{e^{-\beta H_E}}{Z_E}\,,\qquad
    Z_{E}\equiv{\rm Tr}_Ee^{-\beta H_E}\,.
\end{equation}

The approximations performed to recast the evolution equation for $\rho_Q$ into a Lindblad form are described in detail in Ref.~\cite{Blaizot:2018oev}. One arrives to the following equation:
\begin{equation}
    \frac{d\rho_Q}{dt}=-i\,[H_Q',\rho_Q]
    +\sum_{i=0}^2\int\frac{\,d^3q}{(2\pi)^3}\left(C^{(i)}_{{\bm{q}}}\rho_Q C_{{\bm{q}}}^{(i)\dagger}-\frac{1}{2}\{C_{{\bm{q}}}^{(i)\dagger} C^{(i)}_{{\bm{q}}},\rho_Q\}\right)\,.
    \label{eq:lindblad}
\end{equation}
Notably, also the unitary evolution of the pair receives medium corrections, entering into the Hermitian Hamiltonian $H_Q'$ given by
\begin{equation}
    H_Q'=\frac{\bm{p}^{2}}{M_Q}\otimes\mathds{1}_c
    +\left(\begin{array}{cc}
        \mathrm{Re}\,V_s^{\text{scr}}(r) & 0 \\
        0 & \mathrm{Re}\,V_o^{\text{scr}}(r)
    \end{array}\right)\,,
\end{equation}
where $\mathds{1}_c$ is the identity matrix in color space and $\mathrm{Re}\,V_s^{\text{scr}}$ ($\mathrm{Re}\,V_o^{\text{scr}}$) is the real part of the screened singlet (octet) potential, function of the {$Q\overline Q$} relative distance only. Concerning the jump operators, one has
\begin{equation}    C^{(0)}_{{\bm{q}}}=L_{\bm{q}}\otimes\left(\begin{array}{cc}
        0 & \frac{1}{\sqrt{2N_c}} \\
        \sqrt{C_F} & 0
    \end{array}\right)\,,\label{eq:C0-def}
\end{equation}
accounting for the singlet-to-octet ($s\to o$) and octet-to-singlet ($o\to s$) transitions, where 
\begin{equation}
L_{\bm{q}} = L^\dagger_{\bm{q}} \equiv g \sqrt{\Delta^> (\omega\!=\!0,q)}\, S_{\bm{q}\cdot \hat{\bm{r}}}. \label{jumpop}
\end{equation}
In this last formula, we have introduced the symbol $S_{\bm{q}\cdot \hat{\bm{r}}}\equiv2\sin\left(\frac{\bm{q}\cdot\hat{\bm{r}}}{2}\right)$, $\hat{\bm r}$ being the relative-distance operator.

$\Delta^>$ is the forward propagator of the $A_0$ field in Coulomb gauge, defined as $\Delta^>(t)\equiv\langle A_0(t)A_0(0)\rangle_0$, where
\begin{equation}
\langle\dots\rangle_0\equiv \frac{1}{Z_E}\,{\rm Tr}_E\left[e^{-\beta H_E}\dots\right]\,.
\end{equation}
{In the following, we will adopt the compact notation}
\begin{equation}
\Delta^>(q) \equiv \Delta^> (\omega\!=\!0,\bm{q}).
\end{equation}
As will be elaborated upon below, the presence of the $S_{\bm{q}\cdot \hat{\bm{r}}}$ operator entails that the $s\to o$ and $o\to s$ transitions necessarily involve a change in parity of the $Q\overline Q$ state. On the contrary, the octet-to-octet ($o\to o$) transitions are divided into two kinds: parity changing, described by the jump operator
\begin{equation}
    C^{(1)}_{\bm{q}}=\sqrt{\frac{N_c^2-4}{4N_c}}L_{\bm{q}}\otimes\left(\begin{array}{cc}
        0 & 0 \\
        0 & 1
    \end{array}\right)\,\label{eq:C1-def}
\end{equation}
and parity conserving, described by
\begin{equation}
    C^{(2)}_{\bm{q}}=\sqrt{\frac{N_c}{4}}\bar{L}_{\bm{q}}\otimes\left(\begin{array}{cc}
        0 & 0 \\
        0 & 1
    \end{array}\right)\,,\label{eq:C2-def}
\end{equation}
where 
\begin{equation}
\bar{L}_{\bm{q}} = \bar{L}^\dagger_{\bm{q}} \equiv g \sqrt{\Delta^> (q)}\, C_{\bm{q}\cdot \hat{\bm{r}}}\,. \label{jumpop2}
\end{equation}
In the last equation, $C_{\bm{q}\cdot \hat{\bm{r}}}\equiv 2\cos\left(\frac{\bm{q}\cdot\hat{\bm{r}}}{2}\right)$.

Some remarks about this Lindblad equation are in order. First, we note that the number of collapse operators (labeled by the continuous parameter, actually a 3-vector, $\bm{q}$) is infinite. This is one of the main challenges that we have to face in order to obtain phenomenological predictions from this Lindblad equation.\\
Second, in this work we are only considering the Lindblad equation in the $\frac{\Delta E_{nm}}{T}\to 0$ limit. This corresponds to ignoring the $\mathcal{L}_3$ term in the notation of \cite{Blaizot:2017ypk} and to treating the energy differences between different eigenstates {of $H_Q'$} (the change of energy in a \emph{jump}) as negligible compared to the temperature. {This, by the way, prevents the pairs from reaching thermalization.}
In \cite{Delorme:2024rdo,Daddi-Hammou:2025hdz}, the equation was simulated including this $\mathcal{L}_3$ term,
but only in a one-dimensional setting.\\
Finally, we have deliberately avoided giving explicit formulas for the real part of the potential and the $\Delta^>$ propagator, as we wanted to keep our derivation as general as possible. As a result, we develop a framework that is able to simulate any evolution that falls under the OGE approximation. However, later on, we are going to particularize our results to the Hard Thermal Loop  (HTL) \cite{Braaten:1989mz,Frenkel:1989br,Blaizot:2001nr} approximation whenever we do an explicit numerical evaluation. This is valid for the case $M_Q\gg \pi T\gg gT\sim\frac{1}{r_Q}\gg |E_{mn}|$.
Notice that, in the above hierarchy, we have employed $\pi T$ as a typical hard thermal scale, consistently with the average energy per particle $\sim 3 T$ in a ultrarelativistic plasma. This makes the range of validity of the above ordering broader, even outside the strict weak-coupling limit where the HTL scheme is derived.
More details on our HTL implementation are given in Appendix \ref{appendix:HTL}.

\section{Plane-wave expansion}
\label{sec:plane}
Eq. (\ref{eq:lindblad}) would need a huge lattice to be directly solved in three spatial dimensions. However, it can be further simplified by exploiting rotational invariance. We assume that the initial density matrix has a diagonal structure not only in color space, but also with respect to angular momentum, so that we can write
\begin{equation}
    \rho_Q= \sum_{\ell=0}^\infty\sum_{m=-\ell}^\ell|\ell m\rangle\,\rho_Q^{\ell m}\,\langle \ell m|\,.
\end{equation}
From now on, we will simplify the notation: even if not specified, the sums over the magnetic quantum numbers are always bounded by their corresponding angular-momentum eigenvalue; the sums over the angular momentum eigenvalue will be taken from $0$ to $\infty$, unless specified otherwise. Rotational invariance entails that there is no preferred polarization, i.e. for a given $\ell$, all the $2\ell+1$ eigenvalues $m$ of $\hat L_z$ are equally likely, allowing us to define, for any $m$,
\begin{equation}
{\rho^{\ell m}\equiv\frac{1}{2\ell+1}\rho^\ell}\,.\label{eq:rhol-av}
\end{equation}
Accordingly, the initial reduced density matrix takes the form:  
\begin{equation}
    \rho_Q=\sum_\ell\frac{1}{2\ell+1}\sum_m |\ell m\rangle\,\rho_Q^\ell\,\langle \ell m|\,.
    \label{eq:rhoexpansion}
\end{equation}
We will use this shorthand notation from here on.
{If one simply focuses on the occupation probability of}
{the subspace of $\hat{\bm{L}}^2$ with eigenvalue $\ell(\ell+1)$,}
{one can recast}
the reduced density matrix in an $m$-independent form,
\begin{equation}
   |\bar \ell\rangle\langle\bar \ell|\equiv  \frac{1}{2\ell+1}\sum_m|\ell m\rangle\langle \ell m| \quad \Longrightarrow \quad     \rho_Q=\sum_\ell|\bar \ell\rangle\,{\rho_Q^\ell}\,\langle \bar \ell|\,,
\label{eq:reduced-angmom}
\end{equation}
more convenient to employ if one wants to extract information independent of the magnetic quantum number.
In the above, $\rho_Q^\ell$ has now a matrix structure not in 3D coordinate space, but only in the 1D radial-distance space:
\begin{equation}
\rho_Q^\ell\equiv\int r^2dr\int r'^2dr'\, |r\rangle \rho_Q^{\ell}(r,r')\langle r'|\,.\label{eq:rhodistance}
\end{equation}
Because of this, the matrix elements of the reduced density matrix in full coordinate space,
\begin{equation}
    \rho_Q(\rr_1,\rr_2)\equiv\langle \rr_1|\rho_Q|\rr_2\rangle=
    \langle r_1|\langle \Omega_1|\,\rho_Q\,|\Omega_2\rangle|r_2\rangle  =
    \langle \Omega_1|\langle r_1|\,\rho_Q\,|r_2\rangle |\Omega_2\rangle =
    \langle \Omega_1|\rho_Q(r_1,r_2) |\Omega_2\rangle,
    \label{eq:rhocoord}
\end{equation}
can be expanded in spherical harmonics -- more details about this  in Appendix \ref{appendix:spherical} -- defined in Dirac notation as 
\begin{equation}
    \langle \Omega|\ell m\rangle\equiv Y_\ell^m(\Omega)\,.\label{eq:spherical-def}
\end{equation}
Inserting Eqs.~(\ref{eq:rhoexpansion}) and~(\ref{eq:spherical-def}) into Eq.~(\ref{eq:rhocoord}) one gets then:
\begin{equation}
 \rho_Q(\bm r_1, \bm r_2)=\sum_\ell\frac{1}{2\ell+1}\sum_m Y_\ell^m(\Omega_1)\, {\rho_Q^\ell(r_1,r_2)}\, Y_\ell^{m*}(\Omega_2)\,.\label{eq:ME-expYY} 
\end{equation}

The rotational symmetry of the Hamiltonian and the isotropy of the environment
imply that a density matrix with the structure in Eq.~(\ref{eq:rhoexpansion}) will remain diagonal in angular momentum space during its in-medium evolution. We can prove this by analyzing how $\rho_Q$ changes in an elementary time-step $\Delta t$ under the action of the jump operators. To do so, these operators must be expressed in a spherical basis, which allows every collapse operator to induce well-defined transitions between different angular-momentum states.
The starting point of our proof, common to both parity-changing and parity-conserving transitions,
is the standard expansion of a plane wave as an infinite series of spherical waves:
\begin{equation}   e^{i\bm{q}\cdot\hat{\bm{r}}}=4\pi\sum_\ell\sum_m i^\ell j_\ell(q\hat r)Y^m_\ell(\Omega_{\bm{q}})Y^{m*}_\ell(\Omega_{\hat{\bm{r}}})\,,
\end{equation}
 where $j_\ell(q\hat r)$ are spherical Bessel functions and $Y^m_\ell(\Omega_{\bm{q}})$ are spherical harmonics. By means of Euler's formula $e^{i\bm{q}\cdot\hat{\bm{r}}} = \cos (\bm{q}\!\cdot\!\hat{\bm{r}}) +i\sin(\bm{q}\!\cdot\!\hat{\bm{r}})$, we may obtain:
\begin{equation}
\sin\left(\frac{\bm{q}\!\cdot\!\hat{\bm{r}}}{2}\right)=    4\pi\sum_t\sum_m^{2t+1} (-1)^t \ j_{2t+1}\!\!\left(\frac{q\hat r}{2}\right) \ Y^m_{2t+1}(\Omega_{\bm{q}})Y^{m*}_{2t+1}(\Omega_{\hat{\bm{r}}})
,\label{eq:sin-exp}
\end{equation}
and
\begin{equation}
\cos\left(\frac{\bm{q}\!\cdot\!\hat{\bm{r}}}{2}\right)= 4\pi\sum_t\sum_m^{2t}(-1)^t \ j_{2t}\!\!\left(\frac{q\hat r}{2}\right) \ Y^m_{2t}(\Omega_{\bm{q}})Y^{m*}_{2t}(\Omega_{\hat{\bm{r}}})
.\label{eq:cos-exp}
\end{equation}
The above expansions enter into the expressions for the parity-changing  ($C^{(0)},C^{(1)}$) and parity-conserving ($C^{(2)}$) jump operators, respectively. Let us now consider the two cases in more detail, {referring the reader to App.~\ref{appendix:spherical} for some omitted technical derivations.}

\subsection{Parity-changing transitions}
To address this first kind of transitions, let us study the particular case of a pair initially in a color-singlet state:
\begin{equation}
    \rho_Q=\left(\begin{array}{cc}
        \rho_s & 0 \\
        0 & 0
    \end{array}\right).
\end{equation}
The only non-trivial contribution to the evolution of the density matrix arises from a $s\to o$ transition, described by the \emph{parity-changing} jump operator in Eq.~(\ref{eq:C0-def}). In the RHS of Eq.~(\ref{eq:lindblad}) one gets then:
\begin{equation}
    C^{(0)}_{{\bm{q}}}\rho_QC^{(0)\dagger}_{{\bm{q}}}=\left(\begin{array}{cc}
        0 & 0 \\
        0 & C_FL_{\bm{q}}\rho_sL^\dagger_{\bm{q}}
    \end{array}\right)\,.\label{eq:s-to-ojump}
\end{equation}
After expanding in spherical harmonics all the operators entering into Eq.~(\ref{eq:s-to-ojump}) our goal is to show that the resulting expression has no off-diagonal matrix element in angular-momentum space. One can write 
\begin{equation}{C_FL_{\bm{q}}\rho_sL^\dagger_{\bm{q}}=C_F\!\!\int\!\! d\rr\!\int\!\! d\rr' L_{\bq} |\br\rangle \rho_s(\br,\br')\langle \br'|L_{\bq}^\dagger=C_F\!\int\!\! d\rr\!\int\!\! d\rr' L_{\bq} |\br\rangle\sum_{\ell,m_\ell}\frac{1}{2\ell+1} Y_\ell^{m_\ell}(\Omega_r) \rho_s^\ell(r,r') Y_\ell^{m_\ell*}(\Omega_{r'})\langle \br'|L_{\bq}^\dagger\,},
\end{equation}
where we used the expansion in Eq.~(\ref{eq:ME-expYY}) in the coordinate basis, because both $L_{\bq}$ and $L_{\bq}^\dagger$ contain the position operator. After expanding the jump operators $L_{\bq}$ and $L_{\bq}^\dagger$ according to Eq.~(\ref{eq:sin-exp}) one gets
\begin{multline}
{C_FL_{\bm{q}}\rho_sL^\dagger_{\bm{q}}
=4\,g^2(4\pi)^2C_F\Delta^>(q)\!\int\! r^2dr d\Omega_r \!\int\! r'^2 dr' d\Omega_{r'}\sum_{t,m}\sum_{t',m'}\sum_{\ell,m_\ell}(-1)^{t+t'}j_{2t+1}\left(\frac{qr}{2}\right)Y^m_{2t+1}(\Omega_{{q}})Y^{m*}_{2t+1}(\Omega_{{r}})\times}\\
{\times\frac{1}{2\ell+1} Y_\ell^{m_\ell}(\Omega_r) \rho_s^\ell(r,r') Y_\ell^{m_\ell*}(\Omega_{r'}) j_{2t'+1}\left(\frac{qr'}{2}\right)Y^{m'*}_{2t'+1}(\Omega_{{q}})Y^{m'}_{2t'+1}(\Omega_{{r'}})\,|r\rangle|\Omega_r\rangle\langle r'|\langle \Omega_{r'}|}\,.
\end{multline}
In the Lindblad equation the sum over all jump operators involves an integration over the exchaged momentum. By exploiting the orthonormality of the spherical harmonics -- {see Eq.~(\ref{eq:orthonormalYY})} -- the angular integration over the exchanged momentum in the transition simplifies the above expression, which  -- after defining
$D(q)\equiv 4\,g^2(4\pi)^2\Delta^>(q) $ --
 becomes:
{\begin{multline}
 \int\! d\Omega_q C_FL_{\bm{q}}\rho_sL^\dagger_{\bm{q}}=
C_F\,D(q)\!\int\! r^2dr d\Omega_r \!\int\! r'^2 dr' d\Omega_{r'}\sum_{t,m}\sum_{\ell,m_\ell} \frac{1}{2\ell+1}j_{2t+1}\!\left(\frac{qr}{2}\right)Y^{m*}_{2t+1}(\Omega_{{r}})\times\\
\times Y_\ell^{m_\ell}(\Omega_r)
\rho_s^\ell(r,r')Y_\ell^{m_\ell*}(\Omega_{r'}) j_{2t+1}\left(\frac{qr'}{2}\right)Y^{m}_{2t+1}(\Omega_{{r'}})\,|r\rangle|\Omega_r\rangle\langle r'|\langle \Omega_{r'}|\label{eq:regeneration term}
\end{multline}}

We now consider the matrix structure of the above expression in angular-momentum space, eventually finding that, after performing the proper angular integrations, all off-diagonal matrix elements identically vanish.
{From Eq.~(\ref{eq:spherical-def}) one gets:
\begin{multline}
    \langle \ell_1,m_1| \int\! d\Omega_q C_FL_{\bm{q}}\rho_sL^\dagger_{\bm{q}}\, |\ell_2,m_2\rangle=C_F\,D(q)\!\int\! r^2dr  \!\int\! r'^2 dr' \sum_{t,m}\sum_{\ell,m_\ell} \frac{1}{2\ell+1} \int d\Omega_r Y_{\ell_1}^{m_1*}(\Omega_r)Y^{m*}_{2t+1}(\Omega_{{r}})Y_\ell^{m_\ell}(\Omega_r)\times\\
\times\int d\Omega_{r'} Y_\ell^{m_\ell*}(\Omega_{r'}) Y^{m}_{2t+1}(\Omega_{{r'}})Y_{\ell_2}^{m_2}(\Omega_{r'})\,
j_{2t+1}\!\left(\frac{qr}{2}\right)\rho_s^\ell(r,r')j_{2t+1}\!\left(\frac{qr'}{2}\right)\,|r\rangle \langle r'|\,.\label{eq:matrix-element}
\end{multline}}
{In the above equation, the two \emph{angular integrations} of the spherical harmonics \emph{over the pair separation}  can be performed using the Wigner's $3\!-\!j$ symbol \cite{Edmonds:1955fi}, exploiting the equalities 
\begin{equation}
 \int d\Omega\, Y_{\ell_1}^{m_1}(\Omega)\,Y^{m_2}_{\ell_2}(\Omega)\,Y_{\ell_3}^{m_3}(\Omega)=\sqrt{\frac{(2\ell_1+1)(2\ell_2+1)(2\ell_3+1)}{4\pi}}
 \begin{pmatrix}
 \ell_1 & \ell_2 & \ell_3 \\
 0 & 0 & 0
 \end{pmatrix}_{\!\!W}
  \begin{pmatrix}
 \ell_1 & \ell_2 & \ell_3 \\
 m_1 & m_2 & m_3
 \end{pmatrix}_{\!\!W}\,,
\end{equation}
where $m_1+m_2+m_3=0$, and
\begin{equation}
    Y_\ell^{m*}(\Omega)=(-1)^{-m}Y_\ell^{-m}(\Omega)\,.
\end{equation}
The remaining steps of the proof, based on the orthogonality properties of the Wigner's $3\!-\!j$ symbols, are presented in App.~\ref{appendix:spherical}. Here we directly quote the final result,
\begin{multline}
   \langle \ell_1,m_1| \int\! d\Omega_q C_FL_{\bm{q}}\rho_sL^\dagger_{\bm{q}}\, |\ell_2,m_2\rangle= \delta_{\ell_1\ell_2}\,\delta_{m_1 m_2}\,C_F\,D(q)\!\int\! r^2dr  \!\int\! r'^2 dr' \sum_{t,\ell} \delta(\ell,2t+1,\ell_1) \frac{4t+3}{4\pi} \left[\begin{pmatrix}
 \ell & 2t+1 & \ell_1 \\
 0 & 0 & 0
 \end{pmatrix}_W\right]^2\,\times\\
 \times j_{2t+1}\!\left(\frac{qr}{2}\right)\,\rho_s^\ell(r,r')\,j_{2t+1}\!\left(\frac{qr'}{2}\right)\,|r\rangle \langle r'|\,,\label{eq:s2o-final}
\end{multline}
where the diagonal structure with respect to angular momentum is apparent. 
In the above we have $\delta(\ell,2t+1,\ell_1)=1$ when the angular momenta satisfy the triangular identity, namely 
\begin{equation*}
    |\ell-(2t+1)|\le \ell_1\le \ell+(2t+1)\,,
\end{equation*}
and $\delta(\ell,2t+1,\ell_1)=0$ otherwise.
Notice that the result is also independent of the magnetic quantum number, consistently with the isotropy of the environment.}

The above matrix element, describing a singlet-to-octet transition, contains a sum over all possible angular momenta $\ell_g=2t+1$ carried by the exchanged gluon. The dipolar limit, implemented in the original QTRAJ 1.0 code~\cite{Omar:2021kra}, corresponds to keeping only the $t=0$ term in the above series, {thus allowing only transitions changing the orbital angular momentum of the pair by one unit, $\Delta \ell=\pm 1$.} The inclusion of jumps with arbitrary values of angularmomentum exchange is one of the major challenges that we have to address in developing a numerical setup to perform efficient Monte Carlo simulations of Eq. \eqref{eq:lindblad}.

So far we focused on the $C_{\bm q}^{(0)}$ collapse operator. However, concerning the action on the $Q\overline Q$ orbital angular momentum, also the $C_{\bm q}^{(1)}$ operator, responsible for a fraction of the $o\to o$ transitions, displays the same behavior. Both operators are proportional to $\sin\left({\bm q}\!\cdot\!\hat{\bm r}/{2}\right)$ and, as such, they induce jumps from states with even (odd) angular momentum to states with odd (even) angular momentum. In the next section we are going to discuss the $C_{\bm q}^{(2)}$ collapse operator, also inducing $o\to o$ transitions, but proportional to $\cos\left({\bm q}\!\cdot\!\hat{\bm r}/{2}\right)$. We are going to show that this collapse operator induces jumps from states with even (odd) angular momentum to states with even (odd) angular momentum, thus without changing parity. In particular, it can induce jumps in which the angular momentum of the pair is not changed at all. 

\subsection{Parity-conserving transitions}
To study parity-conserving transitions we focus on the case of a pair starting from an octet state, whose reduced density matrix in color space reads
\begin{equation}
    \rho_Q=\left(\begin{array}{cc}
        0 & 0 \\
        0 & \rho_o
    \end{array}\right)\,,
\end{equation}
and, in the RHS of Eq.~(\ref{eq:lindblad}), we consider the effect of the term
\begin{equation}
    C^{(2)}_{{\bm{q}}}\rho_Q C_{{\bm{q}}}^{(2)\dagger}=\left(\begin{array}{cc}
        0 & 0 \\
        0 & \frac{N_c}{4}\bar{L}_{\bm{q}}\rho_o\bar{L}_{\bm{q}}^\dagger
    \end{array}\right)\,.
\end{equation}
Everything proceeds analogously to the previous section, except for replacing $\ell_g =2t+1\to 2t$ for the angular momentum exchanged with the medium. Also in this case only diagonal matrix elements provide a non-vanishing contribution:
{\begin{multline}
   \langle \ell_1,m_1| \int\! d\Omega_q \frac{N_c}{4}\bar L_{\bm{q}}\rho_o \bar L^\dagger_{\bm{q}}\, |\ell_2,m_2\rangle= \delta_{\ell_1\ell_2}\,\delta_{m_1 m_2}\,\frac{N_c}{4} D(q)\!\int\! r^2dr  \!\int\! r'^2 dr' \sum_{t,\ell} \delta(\ell,2t,\ell_1) \frac{4t+1}{4\pi} \left[\begin{pmatrix}
 \ell & 2t & \ell_1 \\
 0 & 0 & 0
 \end{pmatrix}_W\right]^2\,\times\\
 \times j_{2t}\!\left(\frac{qr}{2}\right)\,\rho_o^\ell(r,r')\,j_{2t}\!\left(\frac{qr'}{2}\right)\,|r\rangle \langle r'|\,.\label{eq:o2o-final}
\end{multline}
This completes our proof, and we can now move on to the formulation of the Lindblad equation in the spherical basis.}

\subsection{The Lindblad equation in the spherical basis}
Thanks to the diagonal structure of the reduced density matrix in the color and angular-momentum basis -- shown to be preserved during the in-medium evolution --, 
we can not recast the Lindblad equation into a more convenient form, better suited for an efficient numerical implementation.
In practice, {when working in the angular-momentum basis}, for each given kind of color transition {$c\longrightarrow c'$} labeled by the index $i=0,1,2$, in Eq.~(\ref{eq:lindblad}) the 3D integration over the exchanged momentum $\bm q$ is replaced by a 1D integration over its modulus $q$, a sum over the exchanged angular momentum ({$\ell_g=2t+1$} or {$\ell_g=2t$}) and a sum over all possible initial/final angular momentum states $\ell'$ of the pair, for the gain/loss terms, respectively.

{Lets us separately consider the possible structures involved in the calculation, always considering a rotationally invariant system, for which Eq.~(\ref{eq:rhol-av}) holds and a sum over all magnetic quantum numbers is implicitly assumed.}
The term describing a jump populating the $|\ell,c\rangle$ state has the form
\begin{equation}
\langle \ell,c|C\,\rho_Q\, C^\dagger|\ell,c\rangle={\sum_{\ell'c'}\langle \ell,c|C|\ell',c'\rangle \rho^{\ell'}_{c'}\langle \ell',c'| C^\dagger|\ell,c\rangle=\sum_{\ell'c'}\langle \ell,c|C|\ell',c'\rangle \rho^{\ell'}_{c'}\langle \ell,c| C|\ell',c'\rangle^*}\,,
\end{equation}
where the diagonal structure of $\rho_Q$ in color and angular momentum has been exploited.
The term responsible for the non unitary evolution of the pair, due to the transition from $|\ell,c\rangle$ to any possible final state involves the evaluation of
\begin{equation}
\langle \ell,c|C^\dagger C\,\rho_Q |\ell,c\rangle=\sum_{\ell'c'}\langle \ell,c|C^\dagger|\ell',c'\rangle\langle \ell',c'|C|\ell,c\rangle\,{\rho^\ell_c}=
\sum_{\ell'c'}\langle \ell',c'|C|l,c\rangle^*\langle \ell',c'|C|\ell,c\rangle\,{\rho^\ell_c}
\end{equation}
and analogously for the second contribution to the anticommutator in Eq.~(\ref{eq:lindblad}). After introducing the compact notation $k\equiv\{\ell,c\}$, the final expression for the Lindblad equation reads then: 
\begin{equation}
    \frac{d\rho^k}{dt}=-i[H,\rho]^k+\sum_{i,t,k'}\int_0^\infty\frac{\,dqq^2}{(2\pi)^3}\left(C^{(i)}_{q,t,k'\to k}\,\rho^{k'}\, C^{(i)*}_{q,t,k'\to k}-\frac{1}{2}\{C^{(i)*}_{q,t,k\to k'}C^{(i)}_{q,t,k\to k'},\rho^k\}\right)\,,
    \label{eq:expLindblad}
\end{equation}
where, exploiting  Eqs.~(\ref{eq:s2o-final}) and~(\ref{eq:o2o-final}), one has:
\begin{equation}
        {C^{(0)}_{q,t,k'\to k}}=2g\sqrt{4\pi \Delta^>(q)(2\ell+1)(4t+3)}\,\left(\begin{array}{ccc}
        \ell' & 2t+1 & \ell \\
        0 & 0 & 0
    \end{array}\right)_{\! \! W} \left[j_{2t+1}\left(\frac{q\hat{r}}{2}\right)\otimes\left(\begin{array}{cc}
        0 & \frac{1}{\sqrt{2N_c}} \\
        \sqrt{C_F} & 0
    \end{array}\right)_{cc'}\right],\label{eq:C0-operator}
\end{equation}
\begin{equation}
    {C^{(1)}_{q,t,k'\to k}}=2g\sqrt{4\pi \Delta^>(q)(2\ell+1)(4t+3)}\,\left(\begin{array}{ccc}
        \ell' & 2t+1 & \ell \\
        0 & 0 & 0
    \end{array}\right)_{\! \! W} \left[j_{2t+1}\left(\frac{q\hat{r}}{2}\right)\otimes\left(\begin{array}{cc}
        0 & 0 \\
        0 & \sqrt{\frac{(N_c^2-4)}{4N_c}}
    \end{array}\right)_{cc'}\right]\label{eq:C1-operator}
\end{equation}
{for parity-flipping transitions ($\ell_g=2t+1$)} and, finally,
\begin{equation}
    {C^{(2)}_{q,k'\to k}}= 2g\sqrt{4 \pi\Delta^>(q)(2\ell+1)(4t+1)}\,\left(\begin{array}{ccc}
        \ell' & 2t & \ell \\
        0 & 0 & 0
    \end{array}\right)_{\! \! W} \left[j_{2t}\left(\frac{qr}{2}\right)\otimes\left(\begin{array}{cc}
        0 & 0 \\
        0 & \sqrt{\frac{N_c}{4}}
    \end{array}\right)_{cc'}\right]\label{eq:C2-operator}
\end{equation}
{for parity-conserving transitions ($\ell_g=2t$). Note that the Wigner $3j$-symbols implicitly contain the triangular identity $\delta(\ell',\ell_g,\ell)$ satisfied by the three angular momenta.}

The advantages of expanding the Lindblad equation in a spherical basis will become clear when discussing the quantum trajectories method in the next section. Thanks to this expansion and to the quantum-trajectories approach, one can effectively address a one-dimensional problem, involving at each time step the evaluation only of the radial wave-function of the pair on a 1D discretized lattice, and the simulation of its possible transition to a different color and angular-momentum state. This in turn results in a substantial reduction in computational cost.

\section{The quantum trajectories method}
\label{sec:QTmethod}
In this section, we review the basics of the application of the quantum trajectories method \cite{Dalibard:1992zz} to the solution of the Lindblad equation.
Before moving to the case of quarkonium production in a hot environment, we keep the discussion as general as possible, starting from
Eq. (\ref{eq:Lindblad_or}).

As a first step, we define  partial decay--width operators associated to each collapse operator,
\begin{equation}
    \Gamma_n\equiv C_n^\dagger C_n\,,
\end{equation}
which, if summed over $n$ ({for a continuous set of jump operators the discrete sum is replace by an integral}) yield the total decay--width operator
\begin{equation}    \Gamma\equiv\sum_n\Gamma_n\,.\label{eq:sumgammas}
\end{equation}
This total decay width can be included into the definition of the following effective \emph{non-Hermitian} Hamiltonian
\begin{equation}
H_{\text{eff}}\equiv H_Q'-\frac{i\Gamma}{2}\,,\label{eq:non-Herm-Hamilt}
\end{equation}
analogous to the optical potential often used in the study of nuclear scattering processes. Inserting the above definitions into Eq.~(\ref{eq:Lindblad_or}), up to $\mathcal O(dt^2)$ corrections, we can write the change of the reduced density matrix in the infinitesimal time-step $dt$ as
\begin{equation}
    \rho_Q(t+dt) = \rho(t) + \frac{d\rho_Q(t)}{dt}dt+  \mathcal{O}(dt^2) = \rho_Q-i H_{\text{eff}} \rho_Q\,dt + i\rho_QH_{\text{eff}}^\dagger\, dt + \sum_nC_n \rho_Q C_n^\dagger\, dt + \mathcal{O}(dt^2).
\end{equation}
The above result can be recast into the form
\begin{equation}
    \rho_Q(t+dt) = (1-iH_{\text{eff}}dt)\rho_Q(1+iH^\dagger_{\text{eff}}dt) + \sum_nC_n \rho_Q C_n^\dagger\,dt + \mathcal{O}(dt^2).\label{eq:rho-t+dt}
\end{equation}
 Now,  let us start from a density matrix which initially describes a pure state, $\rho_Q(t)=|\Psi\rangle\langle\Psi|$.
Due to the linearity of the equation, a subsequent generalization to the density matrix
of a statistical ensemble of pure states of the form
\begin{equation}
\rho_Q=\sum_\alpha p_\alpha |\alpha\rangle\langle\alpha|\,,\quad{\rm with}\quad\sum_\alpha p_\alpha=1\quad{\rm and}\quad \langle\alpha|\alpha\rangle=1\,,\label{eq:stat-ens}  
\end{equation}
will be straightforward. Let us now consider the diagonal matrix element $\langle\Phi| \rho_Q(t+dt)|\Phi\rangle$, representing the probability that, after the infinitesimal time-step $dt$ the system occupies the state $|\Phi\rangle$, {which we assume} \emph{orthogonal to the initial one}. At linear order in $dt$ the first term in Eq.~(\ref{eq:rho-t+dt}) cannot induce such a transition, since $\langle\Phi|\Psi\rangle=0$. On the contrary, the second term provides a contribution given by
\begin{equation*}
\sum_n\langle\Phi|C_n|\Psi\rangle\langle\Psi|C_n^\dagger|\Phi\rangle\,dt=\sum_n|\langle\Phi|C_n|\Psi\rangle|^2\,dt\,,
\end{equation*}
which is non-zero if any of the jump operators $C_n$ has a non-vanishing matrix element between the initial and final state. The interpretation of $\Gamma_n$ {($\Gamma$)} as partial {(total)} decay--width operator follows from its expectation value,
\begin{equation*}
    \left(\sum_n\right)\langle\Psi|C_n^\dagger C_n |\Psi\rangle= \left(\sum_n\right)\sum_f\langle\Psi|C_n^\dagger|f\rangle\langle f| C_n |\Psi\rangle=\left(\sum_n\right)\sum_f|\langle f| C_n |\Psi\rangle |^2\,,
\end{equation*}
where a sum over the complete set of possible final states has been inserted. Hence, we can define the probabilities of having (or not) a jump in the time step $dt$,

\begin{equation}
    P_{\text{jump}} = \langle \Psi | \Gamma(t)|\Psi \rangle dt \quad \quad \text{and} \quad \quad {P}_{\text{no-jump}}\equiv \bar P_{\rm jump} = 1 -P_{\text{jump}}\,,
\end{equation}
which can be used to show that  $\rho_Q(t+dt)$ takes the form of the density matrix of a statistical ensemble of (properly normalized) states given in Eq.~(\ref{eq:stat-ens}).

For this purpose, after expanding
$P_{\text{jump}} = \sum_n P^n_{\text{jump}}$ one can conveniently express Eq.~(\ref{eq:rho-t+dt}) as
\begin{eqnarray}    \rho_Q(t+dt)&=&\bar{P}_{\text{jump}}\frac{(1-iH_{\text{eff}}dt)|\Psi\rangle\langle\Psi|(1+iH_{\text{eff}}^\dagger dt)}{\bar{P}_{\text{jump}}}+P_{\text{jump}}\sum_n\frac{P^n_{\text{jump}}}{P_{\text{jump}}}\frac{C_n|\Psi\rangle\langle\Psi|C_n^\dagger\,dt}{P^n_{\text{jump}}}\,\nonumber\\
{}&=&\bar{P}_{\text{jump}}\frac{1-iH_{\text{eff}}\,dt}{\sqrt{1-\langle\Psi|\Gamma|\Psi\rangle\,dt}}|\Psi\rangle\langle\Psi|\frac{1+iH_{\text{eff}}^\dagger dt}{\sqrt{1-\langle\Psi|\Gamma|\Psi\rangle\,dt}}+P_{\text{jump}}\sum_n\frac{P^n_{\text{jump}}}{P_{\text{jump}}}\frac{C_n|\Psi\rangle\langle\Psi|C_n^\dagger}{\sqrt{\langle\Psi|\Gamma_n|\Psi\rangle}\sqrt{\langle\Psi|\Gamma_n|\Psi\rangle}}\label{eq:stat-ens-t+dt}.
\end{eqnarray}
In this way, the states reached after the infinitesimal time-step $dt$ either due to the action of the in-medium effective Hamiltonian,
\begin{equation}
    |\Psi'\rangle\equiv \frac{1-iH_{\text{eff}}\,dt}{\sqrt{1-\langle\Psi|\Gamma|\Psi\rangle\,dt}}|\Psi\rangle\label{eq:non-herm}
\end{equation}
or due to collapse operator $C_n$,
\begin{equation}
    |\Psi_n\rangle\equiv \frac{C_n|\Psi\rangle}{\sqrt{\langle\Psi|\Gamma_n|\Psi\rangle}}\,,\label{eq:Psi_n-norm}
\end{equation}
are both properly normalized to unity. Notice that the denominator in Eq.~(\ref{eq:non-herm}) restores unitarity in the evolution driven by the non-Hermitian operator $H_{\rm eff}$.  

Written in this way, it is easy to understand the evolution described by the Lindblad equation as a stochastic process. In the infinitesimal time-step $dt$, with probability $\bar{P}_{\text{jump}}$, the state $|\Psi\rangle$ will evolve according to the non-Hermitian Hamiltonian $H_{\text{eff}}$. On the other hand, with probability $P^n_{\text{jump}}$, $|\Psi\rangle$ will jump to the new state $\frac{C_n|\Psi\rangle}{\sqrt{\langle\Psi|\Gamma_n|\Psi\rangle}}$. Note that, in view of its numerical implementation, in Eq.~(\ref{eq:stat-ens-t+dt}) it was convenient to express the joint probability $P^n_{\text{jump}}$ as the product of the probability $P_{\rm jump}$ that any jump occurs and the conditional probability $P^n_{\text{jump}}/P_{\rm jump}$ of selecting the particular jump described by the operator $C_n$. In symbols:
\begin{equation}
P^n_{\text{jump}}\equiv P( n \ \cap \ \text{jump}  ) = P_{\text{jump}} \  P( n \ | \ \text{jump} )\,.\label{eq:cond-prob}
\end{equation}
The quantum trajectories method basically consists in numerically implementing the above algorithm for every elementary time-step $dt$. The main advantage lies in avoiding the storage of the entire density matrix at each step of the simulation, as the algorithm operates at the level of wave-functions. Moreover, in the case of quarkonium physics, this method takes advantage of the symmetries of the problem. Because of rotational and color symmetries, $H_{\text{eff}}$ has a diagonal structure, thus it does not mix states with different angular momentum or color. Transitions between different angular momentum or color states can only happen when a quantum jump occurs~\footnote{Notice that, also in this case, as discussed in sec.~\ref{sec:plane}, the reduced density matrix $\rho_Q$ maintains its block-diagonal structure.}.
This implies that the most numerically costly step, the evolution with $H_{\text{eff}}$, is effectively a one-dimensional problem.

Now, let us discuss a case closer to our problem, namely a Lindblad equation in which the collapse operators are identified by at least two independent parameters:
\begin{equation}
    \frac{d\rho_Q}{dt}=-i[H,\rho_Q]+\sum_{n,m}\left(C_{n,m}\rho_Q C_{n,m}^\dagger-\frac{1}{2}\{C_{n,m}^\dagger C_{n,m},\rho_Q\}\right)\,.
\end{equation}
Again, we can define a partial decay--width operator
\begin{equation}
    \Gamma_{n,m}=C_{n,m}^\dagger C_{n,m}\,,
\end{equation}
but we can also define a semi--inclusive decay--width operator $\Gamma_n=\sum_{m}\Gamma_{n,m}$ and a total decay--width $\Gamma=\sum_n\Gamma_n$. The corresponding transition probabilities are given by
\begin{equation}
    P_{\text{jump}}^{n,m} = \langle\Psi|\Gamma_{n,m}|\Psi\rangle dt\,, \quad \quad  P_{\text{jump}}^n=\langle\Psi|\Gamma_n|\Psi\rangle dt\,, \quad \quad P_{\text{jump}}=\langle\Psi|\Gamma|\Psi\rangle dt\,.
\end{equation}
All the above quantities are related by the chain rule for the conditional probability
\begin{equation}
P^{n,m}_{\rm jump}\equiv P(m \cap n \cap \text{jump}) = 
    P(m|n \cap \text {jump})\, P(n\cap  \text{jump} ) = P(m|n \cap \text {jump})\,P(n|{\rm jump})\,P({\rm jump})\,,
\end{equation}
{where for $P_{\rm jump}^n$ Eq.~(\ref{eq:cond-prob}) still holds.}
With these ingredients, we again rewrite the Lindblad equation in a form more suited to model a stochastic process:
\begin{equation}    \rho_Q(t+dt)=\bar{P}_{\text{jump}}\frac{(1-iH_{\text{eff}}\,dt)|\Psi\rangle\langle\Psi|(1+iH_{\text{eff}}^\dagger\, dt)}{\bar{P}_{\text{jump}}}+
    P_{\text{jump}} \sum_n \frac{P_{\text{jump}}^n}{P_{\text{jump}}} \sum_m\frac{P^{n,m}_{\text{jump}}}{P^n_{\text{jump}}}\frac{C_{n,m}|\Psi\rangle\langle\Psi|C_{n,m}^\dagger\,dt}{P^{n,m}_{\text{jump}}}\,,
\end{equation}
{which can be understood again as a stochastic evolution.} We now discuss how the above general setup is applied to study the evolution of a single $Q\overline Q$ pair in a hot QGP through a Monte Carlo approach.  
\begin{enumerate}
    \item First, starting at time $t_i$, we determine when the next quantum jump takes place. This is done by extracting a random number $r_1\in[0,1]$ and performing an evolution of the state $|\Psi\rangle$ -- initially with norm $\langle\Psi|\Psi\rangle=1$ -- through the non-Hermitian Hamiltonian $H_{\rm eff}$ until its norm gets smaller than $r_1$. Suppose this occurs at time $t_{j}$, with $j>i$. From $t_i$ to $t_j$ the evolution of the system wave-function -- {driven by $H_{\text{eff}}$} -- is deterministic. If at time $t_j$ the temperature of the environment is below the decoupling temperature $T_{\rm dec}$ we stop the evolution for that given pair; otherwise we go to step 2.
    \item At time $t_j$ a quantum jump occurs. Four selection rules, discussed in detail in the following subsections, describe the transition from the initial wave-function to the new state {after the jump}. Thus, according to the respective (conditional) probabilities we randomly select:
    \begin{enumerate}
    \item The color/parity channel of the transition, labeled by the index $k=0,1,2$ of the respective jump operators defined in Eqs.~(\ref{eq:C0-def}),~(\ref{eq:C1-def}) and~(\ref{eq:C2-def}). In particular:
    \begin{itemize}
        \item If the system is in a singlet state we can only have a $s\to o$ transition, described by the parity-changing operator $C^{(0)}$;
        \item If the system is an octet state three different transitions are possible: parity-changing $o\to s$, described by $C^{(0)}$; parity-changing $o\to o$, described by $C^{(1)}$; parity conserving $o\to o$ described by $C^{(2)}$.
    \end{itemize}
    \item The modulus of the linear momentum of the exchanged virtual gluon, $q$.
    \item The value of $t$, fixing the angular momentum $\ell_g\!=\!2t\!+\!1$ (if $k=0,1$) or $\ll_g\!=\!2t$ (if $k=2$) of the exchanged gluon.
    \item The final angular momentum $\ell_f$ of the system, given its initial value $\ell_i$ and the one of the exchanged gluon $\ell_g$, obeying the triangular inequality  $\left|\ell_i - \ell_f \right| \leq \ell_f < \left| \ell_i + \ell_g \right|$
    \end{enumerate}
\item Evaluate the normalized wave-function of the new state by properly generalizing Eq.~(\ref{eq:Psi_n-norm}) and go back to step 1.
\end{enumerate}
 We now analyze in detail the total decay width in Sec.~\ref{sec:totwidth} and the implementation of the above selection rules in Secs.~\ref{sec:selection-q}-\ref{sec:selection-lf}.

\subsection{The total decay-width}
\label{sec:totwidth}
In this subsection we are going to explicitly evaluate the total decay--width operator, responsible for the decrease of the norm of the $Q\overline Q$ wave-function and, hence, for the time at which a generic quantum transition occurs. Its diagonal structure in color space, adopting the notation of Eq.~(\ref{eq:lindblad}), reads
\begin{equation}
    \Gamma=\left(\begin{array}{cc}
        \Gamma_s & 0 \\
        0 & \Gamma_o
    \end{array}\right)=\sum_{i=0}^2\int\frac{\,d^3q}{(2\pi)^3}C_{\bm q}^{(i)\dagger} C_{\bm q}^{(i)}\,.
\end{equation}
Employing the definitions of the collapse operators in Eqs.~(\ref{eq:C0-def}),~(\ref{eq:C1-def}) and~(\ref{eq:C2-def}) one gets, for its singlet and octet matrix elements, the expressions 

\begin{equation}
\Gamma_s=\Gamma_{s\to o}^{(0)}=C_F\int\frac{\,d^3q}{(2\pi)^3}L_{\bm{q}}^\dagger L_{\bm{q}}= C_F\,g^2\int\frac{\,d^3q}{(2\pi)^3}\Delta^>(q)\,S^2_{\bm{q}\cdot \hat{\bm{r}}}=C_F \frac{g^2}{\pi^2}\int_0^\infty q^2\,dq\,\Delta^>(q)\left(1-\frac{\sin(q\hat{r})}{q\hat r}\right)\,,
\label{eq:Gamma_s}
\end{equation}
and
\begin{equation}
\Gamma_o=\Gamma_{o\to s}^{(0)}+\Gamma_{o\to o}^{(1)}+\Gamma_{o\to o}^{(2)}\,,
\end{equation}
where
\begin{subequations}
\begin{alignat}{7}
\Gamma_{o\to s}^{(0)}\,
&=&\,
\frac{1}{2N_c}&& 
\int\frac{\,d^3q}{(2\pi)^3}L_{\bm{q}}^\dagger L_{\bm{q}}\,
&&=&&\,
\frac{1}{2N_c}\,g^2&
\int\frac{\,d^3q}{(2\pi)^3}\Delta^>(q)\,S^2_{\bm{q}\cdot \hat{\bm{r}}}\,
&=&&\,
\frac{1}{2N_c}\frac{g^2}{\pi^2}\int_0^\infty q^2\,dq\,\Delta^>(q)\left(1-\frac{\sin(q\hat{r})}{q\hat r}\right)\,,\\
\Gamma_{o\to o}^{(1)}\,
&=&\,
\frac{N_c^2-4}{4N_c}&&
\int\frac{\,d^3q}{(2\pi)^3}L_{\bm{q}}^\dagger L_{\bm{q}}\,
&&=&&\,
\frac{N_c^2-4}{4N_c}\,g^2&
\int\frac{\,d^3q}{(2\pi)^3}\Delta^>(q)\,S^2_{\bm{q}\cdot \hat{\bm{r}}}\,
&=&&\,
\frac{N_c^2-4}{4N_c}\frac{g^2}{\pi^2}\int_0^\infty q^2\,dq\,\Delta^>(q)\left(1-\frac{\sin(q\hat{r})}{q\hat r}\right)\,,\\
\Gamma_{o\to o}^{(2)}\,
&=&\,
\frac{N_c}{4}&&
\int\frac{\,d^3q}{(2\pi)^3}\bar L_{\bm{q}}^\dagger \bar L_{\bm{q}}\,
&&=&&\,
\frac{N_c}{4}\,g^2&
\int\frac{\,d^3q}{(2\pi)^3}\Delta^>(q)\,C^2_{\bm{q}\cdot \hat{\bm{r}}}\,
&=&&\,
\frac{N_c}{4}\frac{g^2}{\pi^2}\int_0^\infty q^2\,dq\,\Delta^>(q)\left(1+\frac{\sin(q\hat{r})}{q\hat r}\right)\,,\label{eq:Gamma_oo+}
\end{alignat}
\label{eq:Gamma_o}    
\end{subequations}
describing parity-flipping $o\to s$, parity-flipping $o\to o$ and parity-conserving $o\to o$ transitions, respectively.

In order to better appreciate their physical meaning it is useful to first consider the collisional width of a unit color charge placed in the hot medium,
\begin{equation}
\overline{\Gamma}\equiv g^2\int\frac{d^3q}{(2\pi)^3}\Delta^>(q)=g^2\frac{1}{2\pi^2}\int q^2dq\, \Delta^>(q)={T\,\left[\frac{g^2}{2\pi^2}\int \tilde q^2d\tilde q\, \widetilde\Delta^>(\tilde q)\right]}\,,
\end{equation}
{where the dimensionless quantities $\tilde q\equiv q/m_D$ and $\widetilde\Delta^>\equiv m_D^2(m_D/T)\,\Delta^>$ have been introduced}.
The corresponding quantity for a quark or a gluon follows from Casimir scaling:
\begin{equation}
\Gamma_Q=C_F\overline \Gamma\,,\quad
\Gamma_g=C_A\overline \Gamma\,,
\end{equation}
with $C_F=(N_c^2-1)/2N_c$ and $C_A=N_c$. The widths in Eqs.~(\ref{eq:Gamma_s}) and~(\ref{eq:Gamma_o}) all display the same factorized structure, with a color factor multiplying the $\hat r-$dependent parity-flipping/conserving widths
\begin{equation}
    \Gamma_\mp(\hat r) = \frac{g^2}{2\pi^2}\int q^2dq\,\Delta^>(q) \left( 1\mp\frac{\sin q\hat r}{q\hat r}\right)=T \left[\frac{g^2}{2\pi^2}\int \tilde q^2d\tilde q\,\widetilde\Delta^>(\tilde q) \left( 1\mp\frac{\sin \tilde q\hat {\tilde r}}{\tilde q\hat{\tilde r}}\right)\right]\,,
\end{equation}
{where, in the last term, the pair separation has been expressed in units of the Debye radius, $\tilde r\equiv r\, m_D\equiv r/r_D$}.
In the numerical implementation of the above setup, what matters are actually the expectation values of the width operators. These are {evaluated using} the normalized radial wave-function of the pair, taken as an angular-momentum eigenstate:
\begin{equation}
\langle\Gamma_\mp(\hat r)\rangle\equiv\int_0^\infty dr\, |u_\ell(r)|^2\,\Gamma_\mp(r)\,.\label{eq:EV-def}
\end{equation}
It is instructive to study the limiting behaviour of the above width operators when they act on a $Q\overline Q$ pair of small/large size $\tilde r$.
One  finds:
\begin{equation}
    \lim_{\tilde r\to\infty}\Gamma_{\mp}(\hat r)=\overline{\Gamma}\,,\quad
    \lim_{\tilde r\to 0}\Gamma_{-}(\hat r)=0\,,\quad
    \lim_{\tilde r\to 0}\Gamma_{+}(\hat r)=2\overline{\Gamma}\,.\label{eq:Gamma_mp-limiting}    
\end{equation}
The width operators associated to the different color transitions can be expressed in terms of 
$\Gamma_\mp$. The width operator acting on a color-singlet state is given by
\begin{equation}
    \Gamma_s(\hat r)=2C_F\Gamma_-(\hat r)\,,\quad{\rm with}\quad \lim_{\tilde r\to\infty}\Gamma_{s}(\hat r)=2C_F\overline{\Gamma}\,,\quad
\lim_{\tilde r\to 0}\Gamma_{s}(\hat r)=0\,,\label{eq:Gamma_s-pm}
\end{equation}
with obvious physical meaning: if the size of the pair is much larger then the {Debye radius} it is seen by the medium as two independent heavy quarks; if it is much smaller, in the color-singlet channel, it is seen as a neutral object and it does not interact (color transparency). On the other hand, in the color-octet channel one has
\begin{equation}
    \Gamma_o(\hat r)=\left(\frac{1}{N_c}+\frac{N_c^2-4}{2N_c}\right)\Gamma_-(\hat r)+\frac{N_c}{2}\Gamma_+(\hat r)\,,\label{eq:Gamma_o-pm}
\end{equation}
with the asymptotic behavior
\begin{equation}
\lim_{\tilde r\to\infty}\Gamma_{o}(\hat r)=2C_F\overline{\Gamma}\,,\quad\lim_{\tilde r\to 0}\Gamma_{o}(\hat r)=N_c\, \overline{\Gamma}\,.\label{eq:octet-limit}    
\end{equation}
For very large separation the quark and antiquark still scatter independently. However, if the pair is very small, it now interacts coherently with the medium as a single color-octet charge. Notice that, in order for the above limit to hold, it is fundamental to include the parity-conserving $o\to o$ transitions described by Eq.~(\ref{eq:Gamma_oo+}).
As a side note, it is also interesting to consider the large-$N_c$ limit of the octet width. One has
\begin{equation}
\lim_{N_c\to\infty}\Gamma_o(\hat r)=\frac{N_c}{2}\left(\Gamma_-(\hat r)+\Gamma_+(\hat r)\right)=\frac{N_c}{2}\,2\,\overline\Gamma=2\Gamma_Q^{N_c\to\infty}\,,\label{eq:largeNC}
\end{equation}
showing that, in the large-$N_c$ limit, the behavior is always the one of two independent color charges in the \mbox{(anti-)fundamental}
 representation, independently of their spatial separation.
\begin{figure}[!htp]
\includegraphics[width=0.99\textwidth]{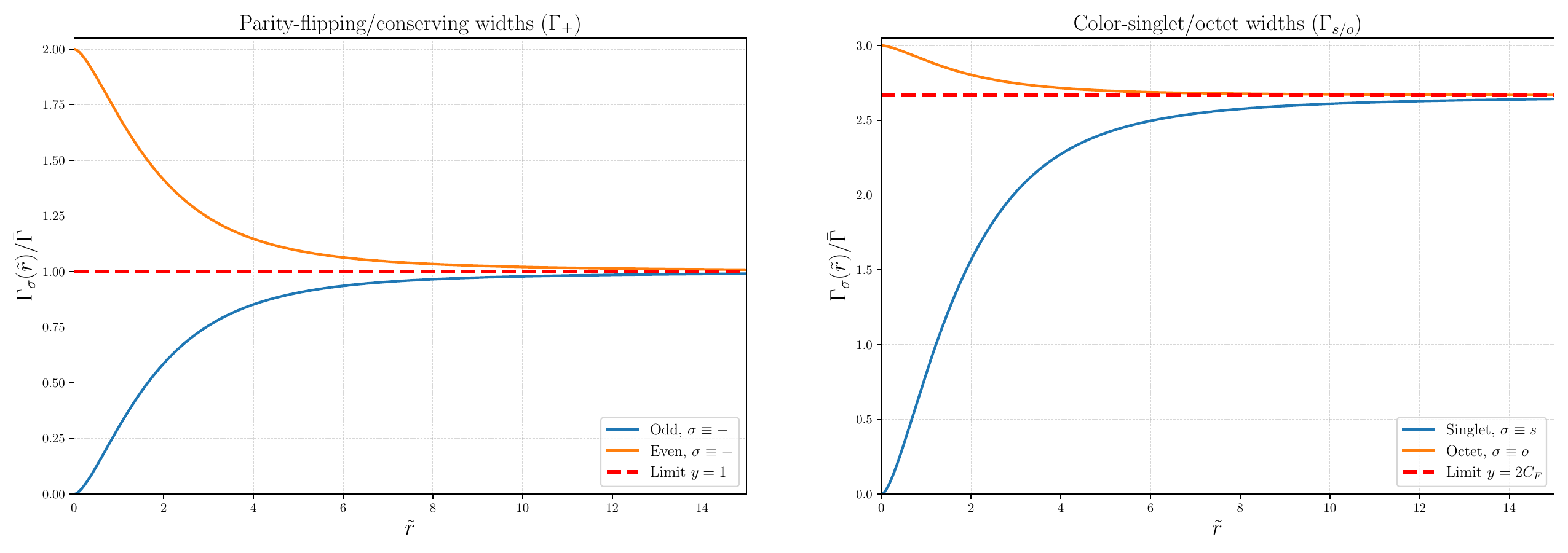}
\caption{HTL results for $\Gamma_\pm$ (left panel) and $\Gamma_{s/o}$ (right panel), normalized to the width of a unit color charge $\overline \Gamma$, plotted as a function of $\tilde r\equiv r\,m_D= r/r_D$. The asymptotic behavior for $\tilde r\to 0$ and $\tilde r\to\infty$ is the expected one based on the medium resolution scale.} \label{fig:Gamma-pm-so}
\end{figure}
So far our treatment has been completely general, valid for any approximation taken for the in-medium gauge-field propagator $\Delta^>(q)$. In particular, all the above limiting behaviors must always hold, being based only on color algebra and on the
medium resolution scale. We now provide explicit expressions for the above decay-width operators within the HTL approximation, taking for $\Delta^>(q)$ {and $\widetilde\Delta^>(\tilde q)$} the expression in Eqs.~(\ref{propagator}) {and~(\ref{eq:prop-adim})}.
For the width of a unit color-charge one gets:
\begin{equation}
 \overline{\Gamma}= g^2\int\frac{d^3q}{(2\pi)^3}\frac{\pi m_D^2T}{q(q^2+m_D^2)^2}={T\,\left[\frac{g^2}{2\pi^2}\int \tilde q^2d\tilde q\, \frac{\pi}{\tilde q\,(\tilde q^2+1)^2}\right]}=\alpha_s T\,,\label{eq:unit-charge}
\end{equation}
{which turns out to depend only on the medium temperature and not on the Debye mass}.
Furthermore, within the same approach, one gets:
\begin{equation}
\Gamma_{\mp}(\hat {r})= \overline{\Gamma} \int_0^\infty dq\frac{2q m_D^2}{(q^2+m_D^2)^2}\left[1\mp\frac{\sin(q\hat{r})}{q\hat{ r}}\right]\,,\label{eq:Gammamp}
\end{equation}
which can be inserted into Eqs.~(\ref{eq:Gamma_s-pm}) and~(\ref{eq:Gamma_o-pm}) to obtain the corresponding HTL approximation for the total width of a singlet/octet state.
{Following Refs.~\cite{Laine:2006ns,Beraudo:2007ky}}, it is enlightening to express $\Gamma_{\mp}(\hat {r})$ {through the dimensionless interference operators
\begin{equation}
\phi_\mp(\hat {\tilde r})\equiv\int_0^\infty\frac{2\tilde q \,d\tilde q}{(\tilde q^2+1)^2}\left[1\mp\frac{\sin(\tilde q\hat{\tilde r})}{\tilde q\hat{\tilde r}}\right]\,.    
\end{equation}} 
The {resulting universal -- temperature independent --} behavior of {$\phi_\mp\equiv\Gamma_\mp/\overline\Gamma$} and {$\phi_{s/o}\equiv\Gamma_{s/o}/\overline\Gamma$} as functions of $\tilde r\equiv r\,m_D= r/r_D$ is displayed in Fig.~\ref{fig:Gamma-pm-so}.

\subsection{Selecting the color/parity channel}
\label{sec:selection-cp}
This part of the algorithm is trivial if the pair is in a color-singlet state, 
since in this case,
as shown in Eq.~(\ref{eq:Gamma_s}),
only parity-flipping $s\to o$ transitions described by the collapse operator {$C_{\bm{q}}^{(0)}$} can occur.

On the contrary, different transitions are possible for a pair in a color-octet state. Given its total width
\begin{equation}
 \langle\Gamma_o(\hat r)\rangle=\left(\frac{1}{N_c}+\frac{N_c^2-4}{2N_c}\right)\langle\Gamma_-(\hat r)\rangle+\frac{N_c}{2}\langle\Gamma_+(\hat r)\rangle\,,   
\end{equation}

one gets the conditional jump probabilities
\begin{equation}
P(o\to s,-|o\to{\rm anything})=\frac{\langle\Gamma_{o\to s}^{(0)}(\hat r)\rangle}{\langle\Gamma_o(\hat r)\rangle}\label{eq:cond-prob-0}
\end{equation}
for a parity-flipping ($-$) $o\to s$ transition described by the collapse operator {$C_{\bm{q}}^{(0)}$}
and 
\begin{equation}
P(o\to o,-|o\to{\rm anything})=\frac{\langle\Gamma_{o\to o}^{(1)}(\hat r)\rangle}{\langle\Gamma_o(\hat r)\rangle}\,,\quad
P(o\to o,+|o\to{\rm anything})=\frac{\langle\Gamma_{o\to o}^{(2)}(\hat r)\rangle}{\langle\Gamma_o(\hat r)\rangle}\label{eq:cond-prob-12}
\end{equation}
for a parity-flipping ($-$) and parity conserving ($+$) $o\to o$ transition described by the collapse operators $C_{\bm q}^{(1)}$ and $C_{\bm q}^{(2)}$, respectively. The corresponding partial widths are given by
\begin{equation}
 \langle\Gamma_{o\to s}^{(0)}(\hat r)\rangle\equiv\frac{1}{N_c}\langle\Gamma_-(\hat r)\rangle\,,\quad
 \langle\Gamma_{o\to o}^{(1)}(\hat r)\rangle\equiv\frac{N_c^2-4}{2N_c}\langle\Gamma_-(\hat r)\rangle\,,\quad
 \langle\Gamma_{o\to o}^{(2)}(\hat r)\rangle\equiv\frac{N_c}{2}\langle\Gamma_+(\hat r)\rangle\,.
\end{equation}
Since the three conditional probabilities in Eqs.~(\ref{eq:cond-prob-0}) and~(\ref{eq:cond-prob-12}) sum up to 1, one can easily select the collapse operator $C_{\bm q }^{(i)}$ involved in the transition of a color-octet pair by extracting a random number $r_2\in[0,1]$.
Note that, by neglecting the parity-conserving $o\to o$ transitions described by $C_{\bm q}^{(2)}$, one would have
\begin{equation}
 P(o\to s,-|o\to{\rm anything})=\frac{\frac{1}{N_c}}{\frac{N_c^2-2}{2N_c}}=\frac{2}{N_c^2-2}\,\quad{\rm and}\quad
 P(o\to s,-|o\to{\rm anything})=\frac{\frac{N_c^2-4}{2N_c}}{\frac{N_c^2-2}{2N_c}}=\frac{N_c^2-4}{N_c^2-2}\,,
\end{equation}
independently of the radial wave-function of the pair. In particular, for $N_c=3$, this would lead to the conditional probabilities $P(o\to s)=2/7$ and $P(o\to o)=5/7$ implemented in QTRAJ 1.0~\cite{Omar:2021kra}. However, as discussed in the previous section, one really needs to include also the parity-conserving $o\to o$ transitions in order to have the correct limiting behavior of a small/large color-octet pair given in Eq.~(\ref{eq:octet-limit}), representing an important conceptual improvement of our setup. This introduces a dependence of the conditional probabilities for the different color-octet transitions
on the radial wave-function of the pair, which complicates a bit their numerical implementation. 

\subsection{Selecting the linear momentum exchange $q$}
\label{sec:selection-q}
\begin{figure}[!htp]
\centering
\includegraphics[width=0.99\textwidth]{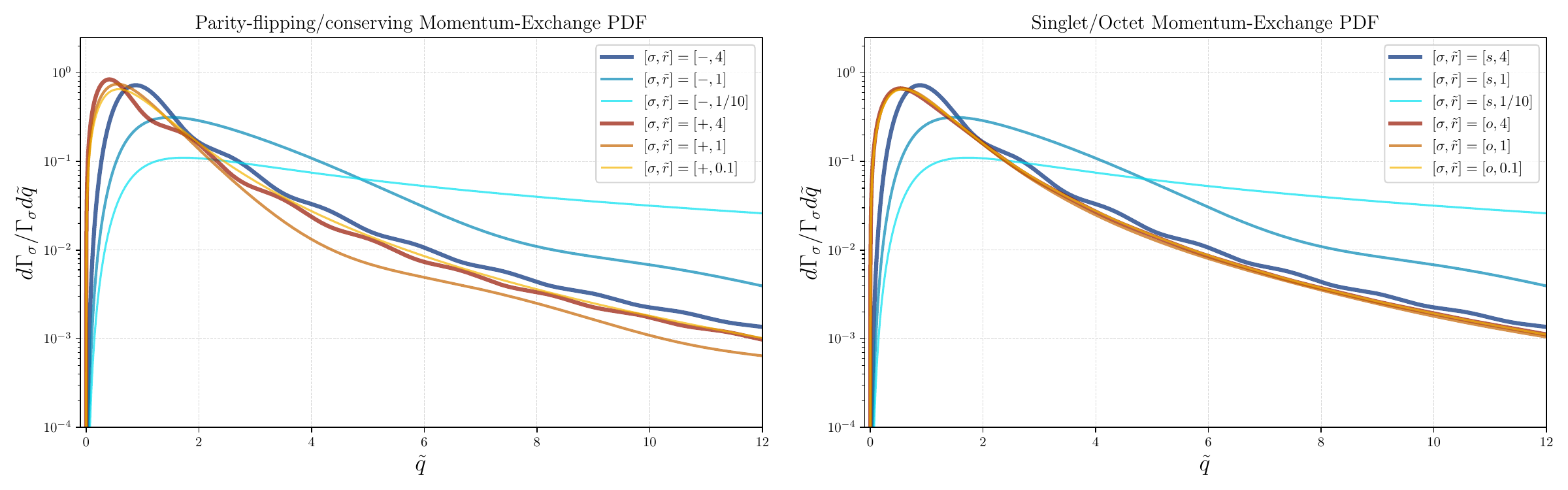}
\caption{
{Momentum-exchange PDFs associated to parity-flipping/conserving (left panel) and color-singlet/octet width-operators (right panel). All distributions are plotted in dimensionless units as functions of $\tilde q\equiv q/m_D$ and normalized to unity. Various values of the $Q\overline Q$ separation  in units of the Debye radius, $\tilde r\equiv r/r_D$ are considered. The octet PDF has a very weak dependence of the pair radius, consistently with the large-$N_c$ result in Eq.~(\ref{eq:largeNC}).}}\label{fig:dGamma/dq}

\end{figure}
Having selected the color-parity channel of the transition, one automatically knows whether the jump is described {by} the width operator $\Gamma_-$ or $\Gamma_+$. These can be used to extract $q \equiv |\bm{q}|$, to be interpreted as the modulus of the momentum exchanged with the medium, according to the equation
\begin{equation}
    \frac{d\langle\Gamma_\mp\rangle}{dq}= \frac{g^2}{2\pi^2}\int_0^\infty dr\,|u_l(r)|^2\,q^2\,\Delta^>(q) \left( 1\mp\frac{\sin q r}{q r}\right)\underset{\rm HTL}{=} \overline{\Gamma}\int_0^\infty dr |u_l(r)|^2
\frac{2 q\, m_D^2}{(q^2+m_D^2)^2}
\left(1\mp\frac{\sin(q r)}{qr}\right)
\,,\label{eq:dGammampdq} 
\end{equation}
where the last equality refers to the HTL approximation. 
{The above, strictly non-negative, expression --}
once normalized {to $\langle\Gamma_\mp\rangle$ --} can be interpreted as {the} probability density for {exchanging the linear momentum} $q$ {in a parity-flipping/conserving transition}. Eq. \eqref{eq:dGammampdq} is well suited to randomly select {such an} exchanged momentum $q$ through an acceptance-rejection method, which is what we actually implemented in the code, {as described in more detail in App.~\ref{app:acc-rej}.}

Eqs.~(\ref{eq:dGammampdq}) and~(\ref{eq:Gammma-accrejrq}) are the building blocks to evaluate the momentum exchange involved in the different color-parity transitions, according to
\begin{equation}
\frac{d\langle\Gamma_{s\to o}^{(0)}\rangle}{dq}=2C_F\frac{d\langle\Gamma_-\rangle}{dq}\,,\quad
    \frac{d\langle\Gamma_{o\to s}^{(0)}\rangle}{dq}=\frac{1}{N_c}\frac{d\langle\Gamma_-\rangle}{dq}\,,\quad
 \frac{d\langle\Gamma_{o\to o}^{(1)}\rangle}{dq}=\frac{N_c^2-4}{2N_c}\frac{d\langle\Gamma_-\rangle}{dq}\,,\quad
 \frac{d\langle\Gamma_{o\to o}^{(2)}\rangle}{dq}=\frac{N_c}{2}\frac{d\langle\Gamma_+\rangle}{dq}\,,
\end{equation}
from which we can define then the chain of conditional probabilities:
\begin{equation}
\frac{d\langle\Gamma_c^{(i)}\rangle/dq}{\langle\Gamma_c^{(i)}\rangle}
    \,\frac{\langle\Gamma_c^{(i)}\rangle}{\langle\Gamma_c\rangle}\,\langle\Gamma_c\rangle\,.
\end{equation}
Here, slightly simplifying the notation of Eqs.~(\ref{eq:Gamma_s}) and~(\ref{eq:Gamma_o}), $c=s/o$ is the initial color of the pair and $i=0,1,2$ refers to the operator involved in the transition, unambiguously setting the possible change of color and parity of the final state.

Numerical results for the momentum-exchange distribution associated to the different possible transitions are displayed in Fig.~\ref{fig:dGamma/dq}, in which the $Q\overline Q$ pair is considered at fixed separation. Notice that the momentum-exchange distribution in parity-flipping transitions described by width operator $\Gamma_-$ shows a strong sensitivity on the pair size, with a long tail extending up to large values of $q/m_D$ if $r\ll r_D$. This happens because a color-singlet $Q\overline Q$ pair is seen by the medium as a neutral object as long as $r\ll r_D$ and only short-wavelength gluons can resolve the two individual color charges. For this reason, transitions of a very localized pair are very rare, but when they occur they can involve the exchange of a very hard momentum $q\gg m_D$\footnote{Actually, as discussed in more detail in the following, the HTL approximation employed in our numerical calculation is not well suited to describe the hard collisions involved in the interaction of very small color dipoles. However, this is not a major issue, since these processes are very rare and our goal is rather to develop an approach suited to describe the regime in which the in-medium $Q\overline Q$ wave-function gets broader, overcoming the limitations of the approach implemented in {QTRAJ} 1.0.}. Finally, it is interesting to note that the momentum-exchange distribution associated to the transition of an octet state (red, orange and yellow curves in the right panel) is essentialy independent of the size of the $Q\overline Q$ pair. This can be understood considering the large-$N_c$ limit of $\Gamma_o$ in Eq.~(\ref{eq:largeNC}), according to which the pair always interacts as two uncorrelated color charges, independently of their separation.

\subsection{Selecting the angular momentum exchange}
\label{sec:selection-t}
\begin{figure}[!htp]
\centering
\includegraphics[width=0.99\textwidth]{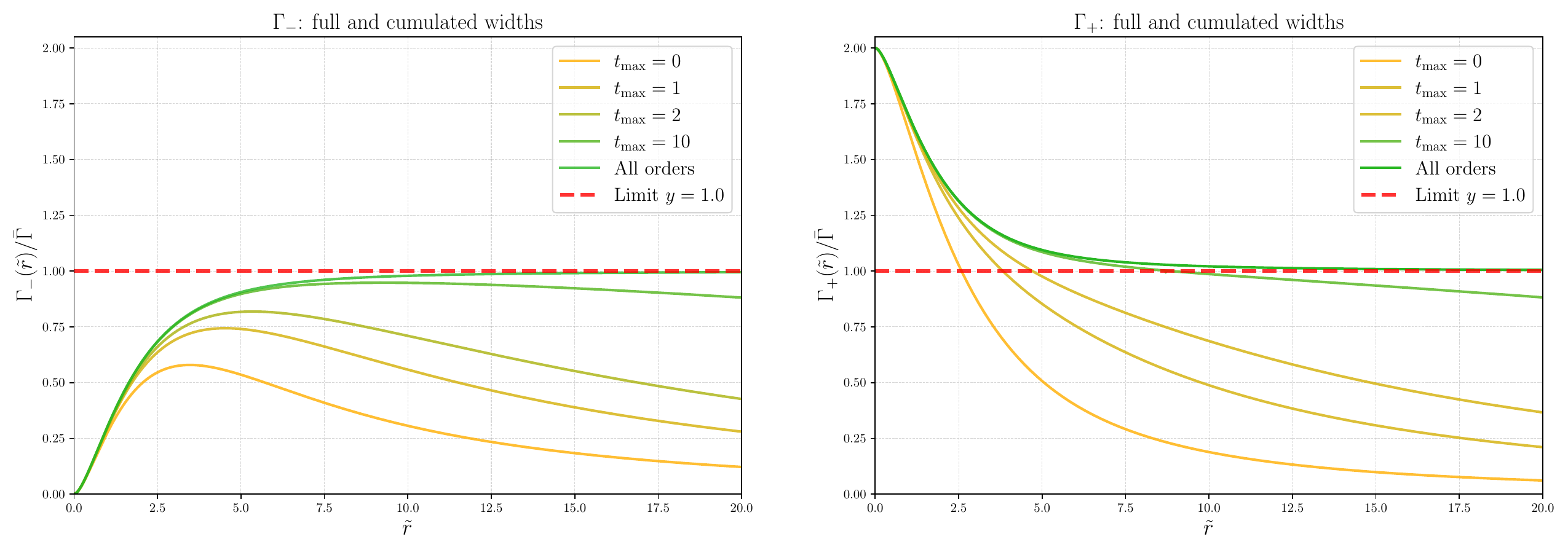}
\caption{Cumulated parity-flipping (left panel) and parity-conserving width arising from different truncations of the partial-wave expansion in Eqs.~(\ref{eq:Gamma-partial}) and~(\ref{eq:Gamma+partial}). }\label{fig:Gamma-sumt-small}. 
\end{figure}
\begin{figure}[!htp]
\centering
\includegraphics[width=0.99\textwidth]{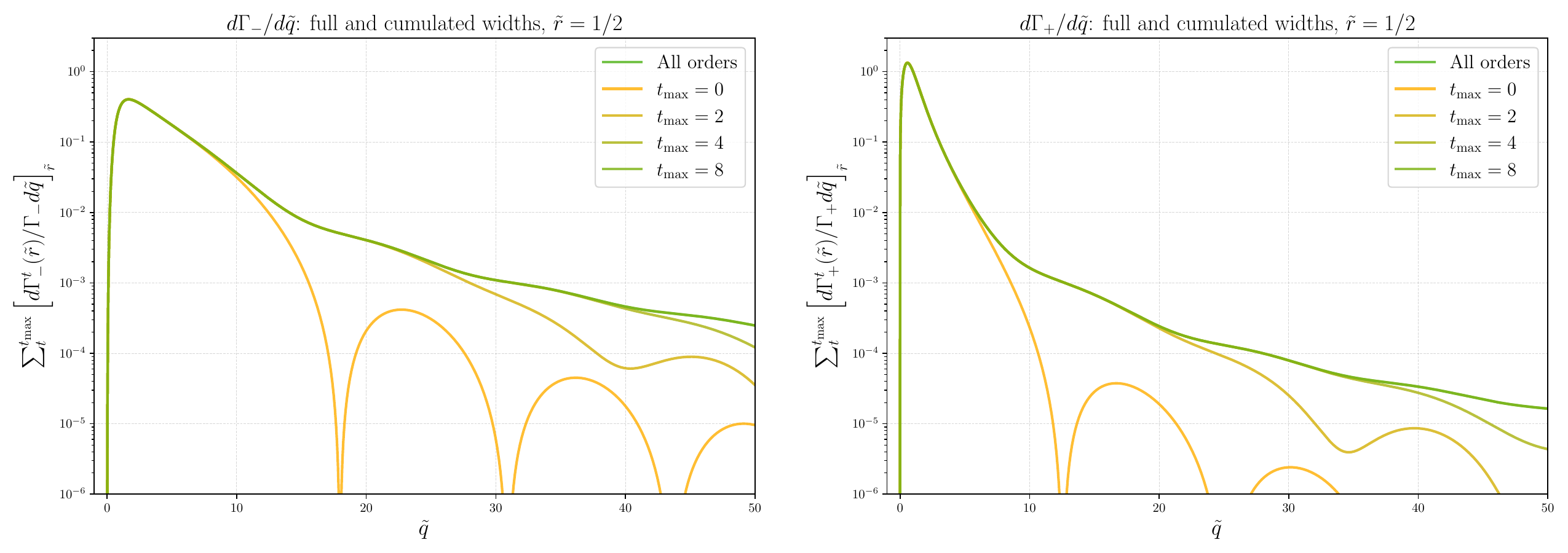}
\caption{Check of the convergence of the expansion of $d\Gamma_\mp/d\tilde q$ over the angular-momentum exchange, $2t+1$ (parity-flipping transitions, left panel) and $2t$ (parity-conserving transitions, right panel). Data refers to a small $Q\overline Q$ pair, with $r=0.5 \,r_D$.}\label{fig:dGamma/dq-sumt-small}. 
\end{figure}
\begin{figure}[!htp]
\centering
\includegraphics[width=0.99\textwidth]{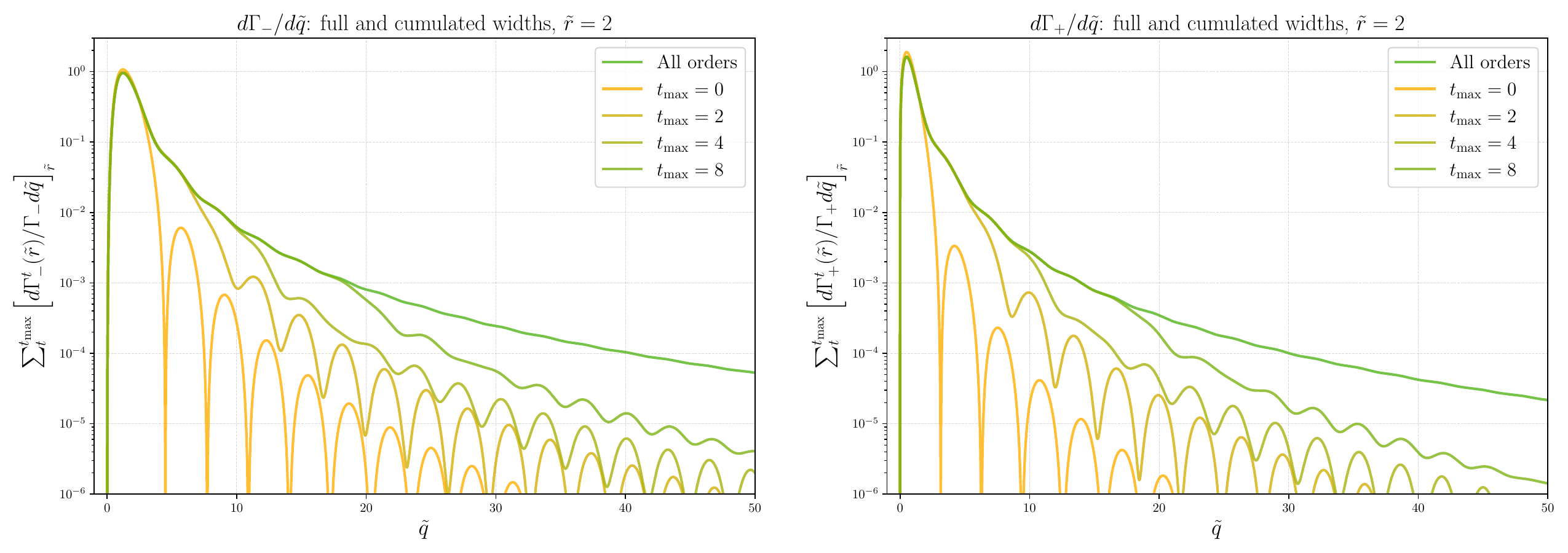}
\caption{The same as in Fig.~\ref{fig:dGamma/dq-sumt-small}, but for a pair with  $r=2\, r_D$. Notice the higher number of harmonics to sum to achieve convergence.}\label{fig:dGamma/dq-sumt-big} 
\end{figure}
In this section we derive the selection rule for the angular momentum exchange in a collision mediated by a virtual gluon carrying linear momentum $q$.
We start from parity-flipping transitions, whose width before performing the angular integration is given by
\begin{equation}
 \Gamma_-(\hat r)=\frac{1}{2}\int\frac{d^3 q}{(2\pi)^3}g^2\Delta^>(q)\,S^2_{\bm{q}\cdot \hat{\bm r}}=
2g^2\int\frac{d^3 q}{(2\pi)^3}\Delta^>(q)\sin^2\!\left(\frac{\bm {q}\!\cdot \hat{\bm r}}{2}\right).   
\end{equation}
By exploiting the expansion in Eq.~(\ref{eq:sin-exp}) and the orthogonality relation for the spherical harmonics,
\begin{equation}
\int d\Omega_{\bm q}
\left[
    \frac{4\pi}{2\ell+1} \sum_{m}Y_{\ell m}^*(\Omega_{\bm q})\, Y_{\ell m}(\Omega_{\bm r})
\right]
\left[
    \frac{4\pi}{2\ell'+1} \sum_{m'} Y_{\ell'm'}^*(\Omega_{\bm q})\, Y_{\ell'm'}(\Omega_{\bm r})\,,
\right] = \frac{4\pi}{2\ell+1}\, \delta_{\ell\ell'}
\end{equation}
after setting $\ell\to \ell_g=2t+1$ for the gluon angular momentum one gets
\begin{equation}
 \Gamma_-(\hat r)=\frac{g^2}{\pi^2}\int_0^\infty q^2dq\, \Delta^>(q)\sum_{t=0}^\infty (4t+3)\left(j_{2t+1}(q\hat r/2)\right)^2\equiv \sum_{t=0}^\infty\Gamma_-^{t}(\hat r)\,.\label{eq:Gamma-partial}  
\end{equation}
Hence, after taking the expectation value of the above operator over the radial wave-function of the pair, one gets
\begin{equation}
\frac{d\langle\Gamma_-\rangle}{dq}=\frac{g^2}{\pi^2}\, q^2 \Delta^>(q)\sum_{t=0}^\infty (4t+3)\langle\left(j_{2t+1}(q\hat r/2)\right)^2\rangle= \frac{g^2}{2\pi^2}\, q^2 \Delta^>(q)\left\langle 1-\frac{\sin(q\hat r)}{q\hat r}\right\rangle \sum_{t=0}^\infty \frac{2(4t+3)\langle\left(j_{2t+1}(q\hat r/2)\right)^2\rangle}{\left\langle 1-\frac{\sin(q\hat r)}{q\hat r}\right\rangle}\,,\label{eq:dGammat-/dq}
\end{equation}
allowing one to identify the conditional probability, for a given $q$, of transferring the angular momentum $2t+1$
\begin{equation}
   \frac{d\langle\Gamma_-^t\rangle/dq}{d\langle\Gamma_-\rangle/dq}= \frac{2(4t+3)\langle\left(j_{2t+1}(q\hat r/2)\right)^2\rangle}{\left\langle 1-\frac{\sin(q\hat r)}{q\hat r}\right\rangle}\,.\label{eq:cond-prob-t}
\end{equation}
The denominator in Eq.~(\ref{eq:cond-prob-t}) plays the role of a normalization factor insuring that all conditional probabilities sum up to 1.

The above results can be easily generalized to parity conserving transitions, for which $\ell_g=2t$. One has
\begin{equation}
 \Gamma_+(\hat r)=\frac{g^2}{\pi^2}\int_0^\infty q^2dq\, \Delta^>(q)\sum_{t=0}^\infty (4t+1)\left(j_{2t}(q\hat r/2)\right)^2\equiv \sum_{t=0}^\infty\Gamma_+^{t}(\hat r)\,, \label{eq:Gamma+partial} 
\end{equation}
entailing 
\begin{equation}
\frac{d\langle\Gamma_+\rangle}{dq}=\frac{g^2}{\pi^2}\, q^2 \Delta^>(q)\sum_{t=0}^\infty (4t+1)\langle\left(j_{2t}(q\hat r/2)\right)^2\rangle= \frac{g^2}{2\pi^2}\, q^2 \Delta^>(q)\left\langle 1+\frac{\sin(q\hat r)}{q\hat r}\right\rangle \sum_{t=0}^\infty \frac{2(4t+1)\langle\left(j_{2t}(q\hat r/2)\right)^2\rangle}{\left\langle 1+\frac{\sin(q\hat r)}{q\hat r}\right\rangle}\,,\label{eq:dGammat+/dq}
\end{equation}
with conditional probability given by
\begin{equation}
   \frac{d\langle\Gamma_+^t\rangle/dq}{d\langle\Gamma_+\rangle/dq}= \frac{2(4t+1)\langle\left(j_{2t}(q\hat r/2)\right)^2\rangle}{\left\langle 1+\frac{\sin(q\hat r)}{q\hat r}\right\rangle}\,.\label{eq:cond-prob-t+}
\end{equation}
In Figs.~\ref{fig:Gamma-sumt-small}, ~\ref{fig:dGamma/dq-sumt-small} and~\ref{fig:dGamma/dq-sumt-big} we show how the truncated series
\begin{equation*}
\sum_{t=0}^{t_{\rm max}}\Gamma_\mp^t(\hat r)\quad{\rm and}\quad    \sum_{t=0}^{t_{\rm max}}\frac{d\Gamma_\mp^t(\hat r)}{dq}\,,
\end{equation*}
plotted in proper dimensionless units, compare with the full result arising from the sum over all possible angular-momentum exchanges. The dipole limit corresponds to selecting $t_{\rm max}=0$. As soon as $r\gsim r_D$ higher-order partial waves must be included into the expansion to correctly reproduce the total width.

\subsection{Selecting the final angular momentum}
\label{sec:selection-lf}
The last conditional probability we have to deal with concerns the extraction of the final orbital angular momentum of the $Q\overline Q$ pair. To derive the result let us consider a $s\to o$ jump, whose outcome will be valid for any parity-flipping transition. Let us write the total width of a singlet state as the following sum/integral over all its differential contributions:
\begin{equation}
\langle \Gamma_{s\to o}\rangle=\sum_{\ell',t}\int\frac{q^2 dq}{(2\pi)^3}\langle | C^{(0)}_{q,t,s\to o,\ell\to \ell'}|^2\rangle\,.
\end{equation}
From Eq.~(\ref{eq:C0-operator}) one gets:
\begin{eqnarray}
\langle \Gamma_{s\to o}\rangle&=&\sum_{\ell',t}\int\frac{q^2 dq}{(2\pi)^3}    4g^2C_F{(4\pi) \Delta^>(q)(2\ell'+1)(4t+3)\delta(\ell,2t+1,\ell')}\,\left|\left(\begin{array}{ccc}
        \ell & 2t+1 & \ell' \\
        0 & 0 & 0
    \end{array}\right)_{\! \! W}\right|^2\left\langle (j_{2t+1}(q\hat r/2))^2\right\rangle\nonumber\\
{}&=& 2C_F\frac{g^2}{\pi^2}\int_0^\infty q^2dq\, \Delta^>(q)\sum_{t=0}^\infty\sum_{\ell'=|\ell-(2t+1)|}^{\ell+2t+1} (2\ell'+1)(4t+3)\left|\left(\begin{array}{ccc}
        \ell & 2t+1 & \ell' \\
        0 & 0 & 0
    \end{array}\right)_{\! \! W}\right|^2  \left\langle (j_{2t+1}(q\hat r/2))^2\right\rangle\nonumber\\
{}&=& 2C_F\frac{g^2}{\pi^2}\int_0^\infty q^2dq\, \Delta^>(q)\sum_{t=0}^\infty(4t+3)\left\langle (j_{2t+1}(q\hat r/2))^2\right\rangle   
\end{eqnarray}
Since $\Gamma_{s\to o}=2C_F\,\Gamma_-$, the conditional probability of a $\ell\to \ell'$ parity-flipping transition is 
\begin{equation}
    \frac{{d\langle\Gamma_-^{t,\ell\to \ell'}\rangle}/{dq}}{{d\langle\Gamma_-^{t}\rangle}/{dq}}=(2\ell'+1)\,\left|\left(\begin{array}{ccc}
        \ell & 2t+1 & \ell' \\
        0 & 0 & 0
    \end{array}\right)_{\! \! W}\right|^2=|\langle \ell,0;2t+1,0|\ell',0\rangle|^2\,,\label{eq:Gammatq-}
\end{equation}
where the properties of the Clebsch-Gordan coefficients ensure that, summing over all possible final states, one has
\begin{equation}
\sum_{\ell'=|\ell-(2t+1)|}^{\ell+2t+1}\frac{{d\langle\Gamma_-^{t,\ell\to \ell'}\rangle}/{dq}}{{d\langle\Gamma_-^{t}\rangle}/{dq}}=\sum_{\ell'=|\ell-(2t+1)|}^{\ell+2t+1}\langle \ell,0;2t+1,0|\ell',0\rangle|^2=1\,.
\end{equation}
{It is instructive to derive the explicit form of Eq.~(\ref{eq:Gammatq-}) for $t=0$, which is useful for a comparison with QTRAJ 1.0, where only dipole transitions with $\Delta \ell=\pm1$ are allowed. One finds
\begin{equation}
    P_{-,\ell\to \ell'}^{t=0}=\delta_{\ell',\ell-1}\frac{\ell}{2\ell+1}+\delta_{\ell',\ell+1}\frac{\ell+1}{2\ell+1}\,,
\end{equation}
in agreement with the selection rule implemented in QTRAJ 1.0 and reported in Eq.~(A8) of Ref.~\cite{Brambilla:2020qwo}.}

An analogous result is obtained for parity-conserving transitions:
\begin{equation}
    \frac{{d\langle\Gamma_+^{t,\ell\to \ell'}\rangle}/{dq}}{{d\langle\Gamma_+^{t}\rangle}/{dq}}=(2\ell'+1)\,\left|\left(\begin{array}{ccc}
        \ell & 2t & \ell' \\
        0 & 0 & 0
    \end{array}\right)_{\! \! W}\right|^2=|\langle \ell,0;2t,0|\ell',0\rangle|^2\,.
\end{equation}
{In this case, truncating the multipole expansion to the leading ($t=0$) term does not induce any change in the orbital angular momentum:
\begin{equation}
      P_{+,\ell\to \ell'}^{t=0}=\delta_{\ell',\ell}\,.  
\end{equation}
}

In actual calculations a critical cutoff $\ell_{\rm max}$ over the pair angular momentum is set, above which possible further transitions can be ignored, since in any case that pair will never contribute to quarkonium production.

\section{The dipole limit}
\label{sec:dipole}
The QTRAJ-INF setup, based on the OGE approximation, has been developed with the purpose of overcoming the limitations of the approach implemented in the 1.0 version of the code, not suited to describe the suppression of excited quarkonium states characterized by a broad wave-function, with $r_Q\gsim r_D$. Before moving to the description of actual phenomenological observables within our new framework, it is of interest to perform a comparison with QTRAJ 1.0 results by focusing on the limit in which the latter was derived, namely the dipole limit, $r_Q\lsim r_D$. First of all, this will serve as a validation of our setup. Secondly, the appearance of possible discrepancies will allow us to identify the role of physical processes not included in QTRAJ 1.0, getting a quantitative estimate of the kinematic domain where they become relevant. As we will see, once we move from a general treatment to the HTL approximation -- very convenient, since, at variance with higher-order approaches~\cite{Escobedo:2010tu}, it provides an analytic expression for the in-medium gluon propagator $\Delta^>(q)$ -- several challenges arise in making the above comparison well-defined. 

For the moment, we keep our discussion fully general. In QTRAJ 1.0 the singlet/octet width operators are expressed in terms of the heavy-quark momentum broadening coefficient, given in the one-gluon-exchange approximation by
\begin{equation}
    \kappa\equiv\frac{1}{3}\left\langle\frac{\Delta\bm{q}^2}{\Delta t}\right\rangle=\frac{1}{3}C_Fg^2\int\frac{d^3q}{(2\pi)^3}\Delta^>(q)\,q^2=\frac{1}{3}C_F\frac{g^2}{2\pi^2}\int_0^\infty q^2dq\,\Delta^>(q)\,q^2\,.\label{eq:kappa-OGE}
\end{equation}
Note that, in order to get a finite result for $\kappa$ within the present framework, the gluon propagator $\Delta^>(q)$ must decay sufficiently fast, so that the integral converges.

Let us know consider the parity-flipping/conserving width operators, whose expression in the small-dipole limit $r\ll r_D$ reads
\begin{equation}
\Gamma_\mp(\hat r)=\frac{g^2}{2\pi^2}\int q^2dq\,\Delta^>(q) \left[ 1\mp\frac{\sin q\hat r}{q\hat r}\right]\underset{r\ll r_D}{\sim}\frac{g^2}{2\pi^2}\int q^2dq\,\Delta^>(q) \left[ 1\mp\left(1-\frac{(q\hat r)^2}{3!}+...\right)\right]\,,\label{eq:Gammapm-exp}
\end{equation}
provided the gluon propagator drops to zero sufficiently fast to make the above expansion meaningful. Hence, as long as the dipole limit holds, one can express the above result in terms of the transport coefficient $\kappa$:
\begin{equation}
    \Gamma_-(\hat r)\underset{r\ll r_D}{\sim}\frac{1}{2C_F}\kappa\, \hat r^2\quad{\rm and}\quad \Gamma_+(\hat r)\underset{r\ll r_D}{\sim}2\overline\Gamma-\frac{1}{2C_F}\kappa \,\hat r^2\,.
\end{equation}
In particular, from Eqs.~(\ref{eq:Gamma_s-pm}) and~(\ref{eq:Gamma_o-pm}) one derives the dipole limit for the parity-flipping singlet/octet width operators,
\begin{equation}
 \Gamma_s(\hat r)\underset{r\ll r_D}{\sim}\kappa\, \hat r^2\quad{\rm and}\quad \Gamma_o^{(0)+(1)}(\hat r)\underset{r\ll r_D}{\sim}\frac{N_c^2-2}{2(N_c^2-1)}\kappa\, \hat r^2\,,\label{eq:QTRAJ_1.0-width}  
\end{equation}
cosistently with Eq.~(2.16) of Ref.~\cite{Brambilla:2020qwo}. Note that Ref.~\cite{Brambilla:2020qwo} does not account for parity-conserving $o\to o$ transitions, described by the jump operator $C_{\bf{q}}^{(2)}$ in our setup.

To summarize, when taking the dipole limit of our formalism one gets width operators displaying a quadratic dependence on the pair size. However, this only holds if they integral involved in the evaluation of $\kappa$ in Eq.~(\ref{eq:kappa-OGE}) is well defined. As we will see, this not the case in the HTL approximation employed in this work. In the absence of a regularization of the integral, $\kappa$ would display a logarithmic ultraviolet (UV) divergence
which destroys the quadratic short-distance
behavior of the width operators, as we are going to investigate in Sec.~\ref{sec:HTLshort}.
Therefore, in order to perform a quantitative comparison with QTRAJ 1.0 results, a physically motivated regularization of the HTL setup is necessary: this issue will be addressed in sec.~\ref{sec:HTLreg}. For a deeper discussion of the shortcoming of the HTL approximation in the dipole limit we refer the reader to Ref.~\cite{Akamatsu:2020ypb} and references therein.
\subsection{Short-distance behavior of the HTL result}\label{sec:HTLshort}
We now study in detail the short-distance behavior of the HTL result for the parity-flipping width, which can be obtained from the decomposition
\begin{equation}
    \Gamma_-(\tilde r)/\overline{\Gamma}\equiv \widehat\Gamma_-^{\rm low}(\tilde r)+\widehat\Gamma_-^{\rm high}(\tilde r)\equiv\int_0^{1/\tilde r}\frac{2\tilde q \,d\tilde q}{(\tilde q^2+1)^2}\left[1-\frac{\sin(\tilde q{\tilde r})}{\tilde q{\tilde r}}\right]+\int_{1/\tilde r}^\infty\frac{2\tilde q \,d\tilde q}{(\tilde q^2+1)^2}\left[1-\frac{\sin(\tilde q{\tilde r})}{\tilde q{\tilde r}}\right]\,.
    \label{eq:Gammahat}
\end{equation}
Clearly, as we are going to prove, when $\tilde r\to 0$ $\widetilde\Gamma_-^{\rm low}(\tilde r)$ gives the major contribution to the integral. The advantage of the above decomposition is that, in evaluating $\widetilde\Gamma_-^{\rm low}(\tilde r)$, one has $\tilde q\tilde r<1$ and one can perform a Taylor expansion of the integrand:
\begin{equation}
\widehat\Gamma_-^{\rm low}(\tilde r)=
\int_0^{1/\tilde r}\frac{2\tilde q \,d\tilde q}{(\tilde q^2+1)^2}\left[ \frac{(\tilde q\tilde r)^2}{3!}+\sum_{n=2}^\infty(-1)^{n+1}\frac{(\tilde q\tilde r)^{2n}}{(2n+1)!}\right]\,.\label{eq:Taylor-lowq}
\end{equation}
The first term in the above expansion is the one providing the leading contribution to the width for $\tilde r\to 0$. One has
\begin{equation}
\frac{\tilde r^2}{3!}\int_0^{1/\tilde r}\frac{2\tilde q \,d\tilde q}{(\tilde q^2+1)^2}\tilde q^2=\frac{\tilde r^2}{3!}\left[ \int_0^{1/\tilde r^2}\frac{dt}{t+1}- \int_0^{1/\tilde r^2}\frac{dt}{(t+1)^2}\right]=\frac{\tilde r^2}{3}\left[\ln(1/\tilde r)-\frac{1}{2}+{\cal O}(r^2)\right]
\end{equation}
The higher-order terms in the Taylor expansion of the integrand in Eq.~(\ref{eq:Taylor-lowq}) provides a subleading correction of order $\tilde r^4\ln(1/g)$, $\tilde r^4$. Instead,
$\widehat\Gamma_-^{\rm high}(\tilde r)$ provide contributions at least of order $\tilde r^4$. Overall, one gets
\begin{equation}
  \widehat\Gamma_-(\tilde r)\underset{\tilde r\to 0}{\sim} \frac{\tilde r^2}{3}\left[\ln(1/\tilde r)+C\right]+{\cal O}(\tilde r^4\ln(1/\tilde r))\,, 
  \label{eq:HTLnear0}
\end{equation}
with the constant $C=\frac{4}{3}-\gamma_E$ derived in Appendix~\ref{App:small-r}. From $\widehat\Gamma_+(\tilde r)=2-\widehat\Gamma_-(\tilde r)$ one gets the analogous asymptotic behavior for the parity-conserving width.
\subsection{Regularized HTL result}\label{sec:HTLreg}
\begin{figure}[!ht]
\begin{center}
\includegraphics[width=0.99\textwidth]{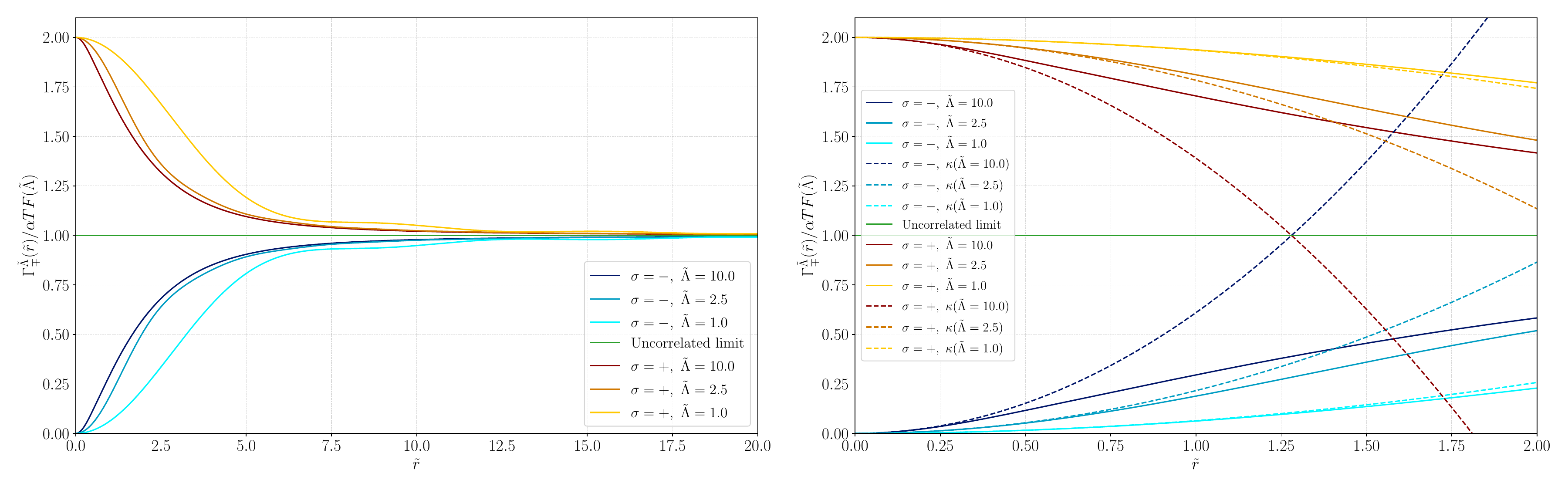}
\end{center}
\caption{Parity-flipping and conserving $Q\overline Q$ decay widths $\Gamma_\pm^\wLambda$ normalized to interaction rate of an isolated unit color-charge $\overline\Gamma^\wLambda$ for different choices of the UV cutoff $\widetilde\Lambda=1,2.5,10$. In the right panel the full result is compared to the dipole limit (dashed curves), with the transport coefficient $\kappa$ set by value of the UV cutoff $\wLambda$.}\label{Fig:Gamma-pm}
\end{figure}
\begin{figure}[!ht]
\begin{center}
\includegraphics[width=0.99\textwidth]{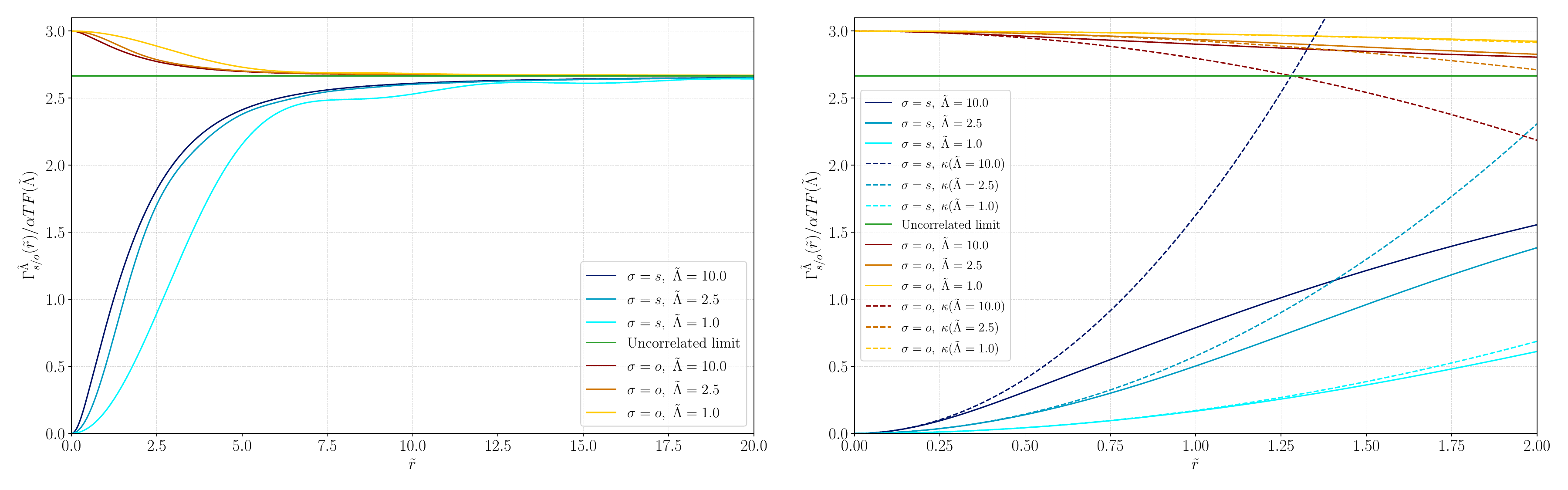}
\end{center}
\caption{The same as in Fig.~\ref{Fig:Gamma-pm}, but for the singlet/octet widths. Notice the asymptotic behavior: for $r/r_D\to 0$ a color-singlet $Q\overline Q$ pair does not interact, while a color-octet interacts as a gluon ($C_A=N_c=3$); for $r/r_D\to\infty$, in both channels, the pair interacts as two independent quarks.}\label{Fig:Gamma-so}
\end{figure}
Before addressing the issue of regulating the HTL result for the short-distance behavior of the $Q\overline Q$ width, let us look in more detail at the origin of the shortcoming of the HTL approximation in this domain. For this purpose it is sufficient to look at the collisional width of a unit color charge in the plasma given in Eq.~(\ref{eq:unit-charge}), since the extension to the case of a $Q\overline Q$ pair simply involves the proper treatment of color factors and interference effects. Evaluating the total width involves the integration over all possible momentum exchanges, extending up to infinity. However, in a collision between a hard plasma particle carrying momentum $k$ and a very heavy quark at rest in the medium the maximum momentum exchange can be $2k$. Since at equilibrium the plasma particles are described by a thermal distribution with energy per particle of order 3$T$ in the massless limit, collisions involving a momentum exchange $q\gg T$ must be strongly suppressed. Let us then introduce an UV cutoff $\widetilde\Lambda$ regulating the integral over the dimensionless momentum exchange $\tilde q\equiv q/m_D$. One gets the HTL regularized width 
\begin{equation}
    \overline\Gamma^{\widetilde\Lambda}\equiv \alpha_s T\int_0^{\widetilde\Lambda}\frac{2\tilde q \,d\tilde q}{(\tilde q^2+1)^2}=\alpha_s T\, F(\widetilde\Lambda)\,,\quad{\rm with}\quad
F(\widetilde\Lambda)\equiv \frac{\widetilde\Lambda^2}{1+\widetilde\Lambda^2}    
    \,.\label{eq:Gamma-single-cutoff}
\end{equation}
In the full HTL theory $F(\widetilde\Lambda)$ quantifies the fraction of the total width due to collisions mediated by gluons carrying momentum $q/m_D< \widetilde\Lambda$. {Notice that $F(1)=0.5$, so that the Debye mass represents the median of the momentum-exchange distribution.} $F(\widetilde\Lambda)$ saturates quite rapidly to unity: one already has $F(2)=0.8$. Hard collisions, with $q\gg T$ and for which the HTL approximation provides a poor description, are very rare; at the same time they significantly contribute to transport processes like the heavy-quark momentum diffusion described the the coefficient $\kappa$ defined in Eq.~(\ref{eq:kappa-OGE}).
Hence, the introduction of an UV cutoff does not significantly affect the interaction rate of color charges in the plasma, but makes all moments of the momentum-exchange distribution finite. In particular, for the HQ momentum-broadening coefficient one gets the regularized result
\begin{equation}
    \kappa^{\wLambda}=\frac{1}{3}\,C_F\,(\alpha_s T)\,m_D^2\left[\ln(\tilde\Lambda^2+1)-\frac{\tilde\Lambda^2}{\tilde\Lambda^2+1}\right]\,,\label{eq:kappa-HTL-cutoff}
\end{equation}
which can be recast into the following form:
\begin{equation}
    \frac{\kappa^{\wLambda}}{m_D^2}=\frac{1}{3}\,C_F\,\overline\Gamma^{\wLambda}\left[\frac{\ln(\tilde\Lambda^2+1)}{F(\tilde\Lambda)}-1\right]\,.
\end{equation}
The introduction of the UV cutoff $\wLambda$ makes the expansion in Eq.~(\ref{eq:Gammapm-exp}) well defined, leading to the asymptotic behavior
\begin{equation}
\Gamma_-^\wLambda(\hat r)\underset{r/r_D\to 0}{\sim} \frac{1}{2C_F}\,\kappa^{\wLambda}\,\hat r^2=\frac{1}{2C_F}\,\frac{\kappa^\wLambda}{m_D^2}\,(\hat r/r_D)^2\,,\qquad
\Gamma_+^\wLambda(\hat r)\underset{r/r_D\to 0}{\sim}2\overline\Gamma^\wLambda-    
\frac{1}{2C_F}\,\kappa^\wLambda\,\hat r^2=2\overline\Gamma^\wLambda-\frac{1}{2C_F}\,\frac{\kappa^\wLambda}{m_D^2}\,(\hat r/r_D)^2
\end{equation}
for the parity-flipping/conserving width operators.
Accordingly, for the dipole limit of the color-singlet/octet widths one gets
\begin{equation}
\Gamma_s^\wLambda(\hat r)\underset{r/r_D\to 0}{\sim}\kappa^\wLambda\,\hat r^2=\frac{\kappa^\wLambda}{m_D^2}\,(\hat r/r_D)^2\label{eq:Gammas-dip}   
\end{equation}
and
\begin{equation}
\Gamma_o^\wLambda(\hat r)\underset{r/r_D\to 0}{\sim}N_c\,\overline\Gamma^\wLambda-\frac{1}{N_c^2-1}\,\kappa^\wLambda\,\hat r^2=N_c\,\overline\Gamma^\wLambda-\frac{1}{N_c^2-1}\,\frac{\kappa^\wLambda}{m_D^2}\,(\hat r/r_D)^2\,,\label{eq:Gammao-dip} 
\end{equation}
The last expression, differently from QTRAJ 1.0, also includes the contribution from parity-conserving transitions described by $\Gamma_+$. By neglecting this kind of jumps described by the operator $C_{\bm q}^{(2)}$ for the octet width one would obtain the result
\begin{equation}
\Gamma_o^{(0)+(1),\wLambda}(\hat r)\underset{r\ll r_D}{\sim}\frac{N_c^2-2}{2(N_c^2-1)}\frac{\kappa^\wLambda}{m_D^2}\, (\hat r/r_D)^2\,,
\end{equation}
suited to a direct comparison with QTRAJ 1.0. A comment is in order concerning the range a validity of the above dipole limit. The quadratic behavior of the width operators arises from the truncation of the Taylor expansion of the oscillating function $\sin(\tilde q \tilde r)/\tilde q \tilde r$. Such a truncated expansion must provide a good approximation of the full function for any $\tilde q$ belonging to the integration domain, entailing that the condition 
\begin{equation}
    \wLambda\,\tilde r\,\lsim\, 1\quad\longrightarrow\quad\tilde r\,\lsim\,1/\wLambda\label{eq:dipole-appr_wLambda}
\end{equation}
must be fullfilled. In Figs.~\ref{Fig:Gamma-pm} and~\ref{Fig:Gamma-so} we compare the dipole limit for $\Gamma_\mp^\wLambda$ and $\Gamma_{s/o}^\wLambda$ to the full result. As one can see, the larger the value of $\wLambda$ the smaller the range of validity of the dipole limit. 
We will examine this effect further in the next section, which is devoted to a systematic comparison of the numerical results obtained with the QTRAJ 1.0 and INF codes, focusing on how deviations appear as the dipole limit breaks down during the in-medium evolution of the $Q\overline Q$ pair.

\subsection{QTRAJ 1.0 vs QTRAJ-INF: deviations from the dipole limit}\label{sec:dipole-numerics}
\begin{figure}[!ht]
\begin{center}
\includegraphics[width=0.48\textwidth]{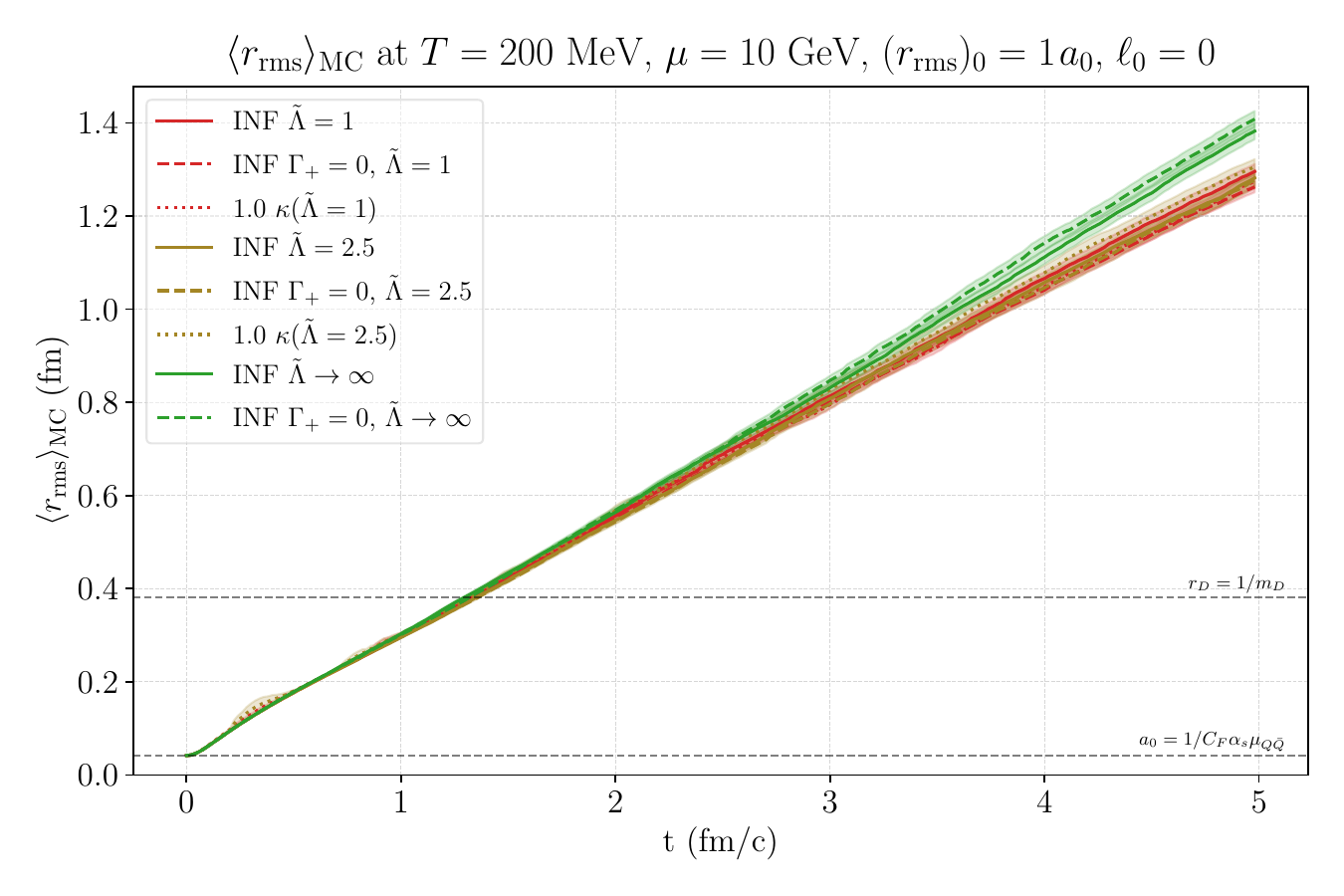}    \includegraphics[width=0.48\textwidth]{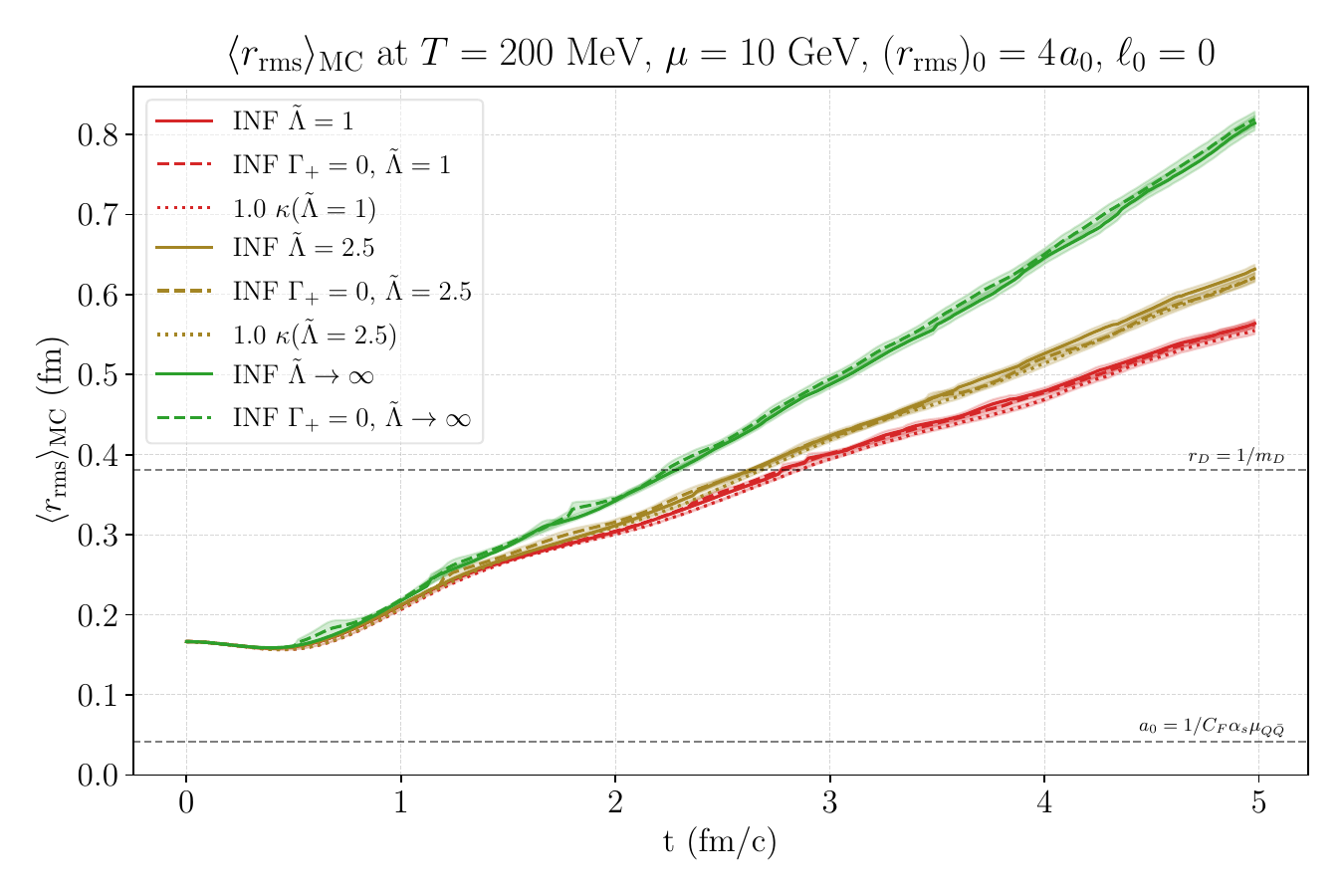}
\end{center}
\caption{Evolution of $\langle r_{\text{rms}}\rangle_{\rm MC}$ starting from $S-$wave Gaussian wave-functions with initial widths 
$(r_{\rm rms})_0=a_0$ (left panel) and $4a_0$ (right panel), where $a_0$ is the Bohr radius  of the corresponding Coulombic bound state. The reduced mass of the pair, $\mu=M_Q/2=10$ GeV, is chosen so as to ensure that the condition $\langle r_{\rm rms}\rangle_{\rm MC} < r_D$ remains satisfied for a sufficiently long time interval. A more localized wave-function causes the pair to spread more rapidly due to the larger uncertainty in its relative momentum. Different colors correspond to different values of the dimensionless momentum cutoff $\tilde\Lambda\equiv\Lambda/m_D$. For each cutoff we compare the results obtained with QTRAJ-INF (continuous curves), QTRAJ-INF with $\Gamma_+=0$ (no parity-conserving transitions, dashed curves) and QTRAJ 1.0 (dotted curves) with $\kappa$ tuned to the value of $\tilde\Lambda$  according to Eq.~(\ref{eq:kappa-HTL-cutoff}).} \label{fig:rave-vs-rD}
\end{figure}

As discussed in the previous sections, the QTRAJ 1.0 code describes quantum transitions with a change in orbital angular momentum, $\Delta \ell=\pm1$, occurring at a rate $\Gamma_{s/o}\propto\kappa r^2$, as shown in Eq.~(\ref{eq:QTRAJ_1.0-width}). Although the code can be used to simulate the entire in-medium evolution of the $Q\overline Q$ pair, these approximations are physically justified only in the strict dipole limit, $r/r_D\ll1$. For larger separations, higher-order terms in the multipole expansion become relevant, and the quadratic growth of the interaction rate with $r$ cannot persist indefinitely. Instead, the rate is expected to eventually saturate at a constant value.
These features are correctly incorporated in version INF of the code presented in this paper. Nevertheless, it is instructive to numerically investigate how the results of QTRAJ 1.0 are recovered in the dipole limit, once a dimensionless cutoff $\tilde\Lambda$ on the linear momentum exchange is set in its INF version. This also provides a non-trivial validation of the numerical implementation of our framework. Conversely, it is interesting to study how the predictions of the two codes begin to deviate as the dipole limit gradually breaks down.

As an initial condition for the Monte Carlo evolution, we first consider a Gaussian radial wave-function of the form
\begin{equation}
u_\ell(r)\sim r^{\ell+1} e^{\displaystyle{-r^2/4\sigma_r^2}}\,.
\end{equation}
In order to study the dipole regime, the initial width of the pair must be chosen such that the condition $\langle r\rangle\ll r_D$ remains satisfied for a sufficiently long time interval. This requires a compromise: $\sigma_r$ must be small enough for the dipole limit to hold initially, but not so small that, due to the uncertainty principle, the evolution of high-momentum modes leads to an excessively rapid broadening of the pair. As a qualitative guide, for a non-interacting pair in the vacuum one gets the quantum expectation value
\begin{equation}
\langle r^2\rangle(t)=(2\ell+3)\left[\sigma_r^2+\frac{1}{4\mu^2\sigma_r^2}t^2\right]\,.\label{eq:Gauss-width}
\end{equation}
Due the absence of interactions, this expression provides an upper bound on the evolution of a singlet pair, while it is expected to provide a reasonable approximation in the color-octet channel, where the potential is only mildly repulsive. Thus, in order to prevent an excessive broadening of the wave-function, in the numerical simulations presented in this section we set the reduced mass of the $Q\overline Q$ pair to $\mu=10$~GeV. In the following, we compare results obtained with three different numerical setups: the full QTRAJ-INF code (continuous curves); a modified version of QTRAJ-INF with $\Gamma_+=0$ (dashed curves), i.e. without parity-conserving $o\to o$ transitions; QTRAJ 1.0 (dotted curves), with $\kappa$ determined from the value of $\tilde\Lambda$ according to Eq.~(\ref{eq:kappa-HTL-cutoff}). In all cases, the same Debye-screened potential is adopted for the real part of the interaction.
Concerning the UV cutoff, we restrict ourselves to relatively small values of $\wLambda$, since larger values would significantly reduce the range of validity of the dipole limit, according to Eq.~(\ref{eq:dipole-appr_wLambda}).

\begin{figure}[!ht]
\begin{center}
\includegraphics[width=0.48\textwidth]{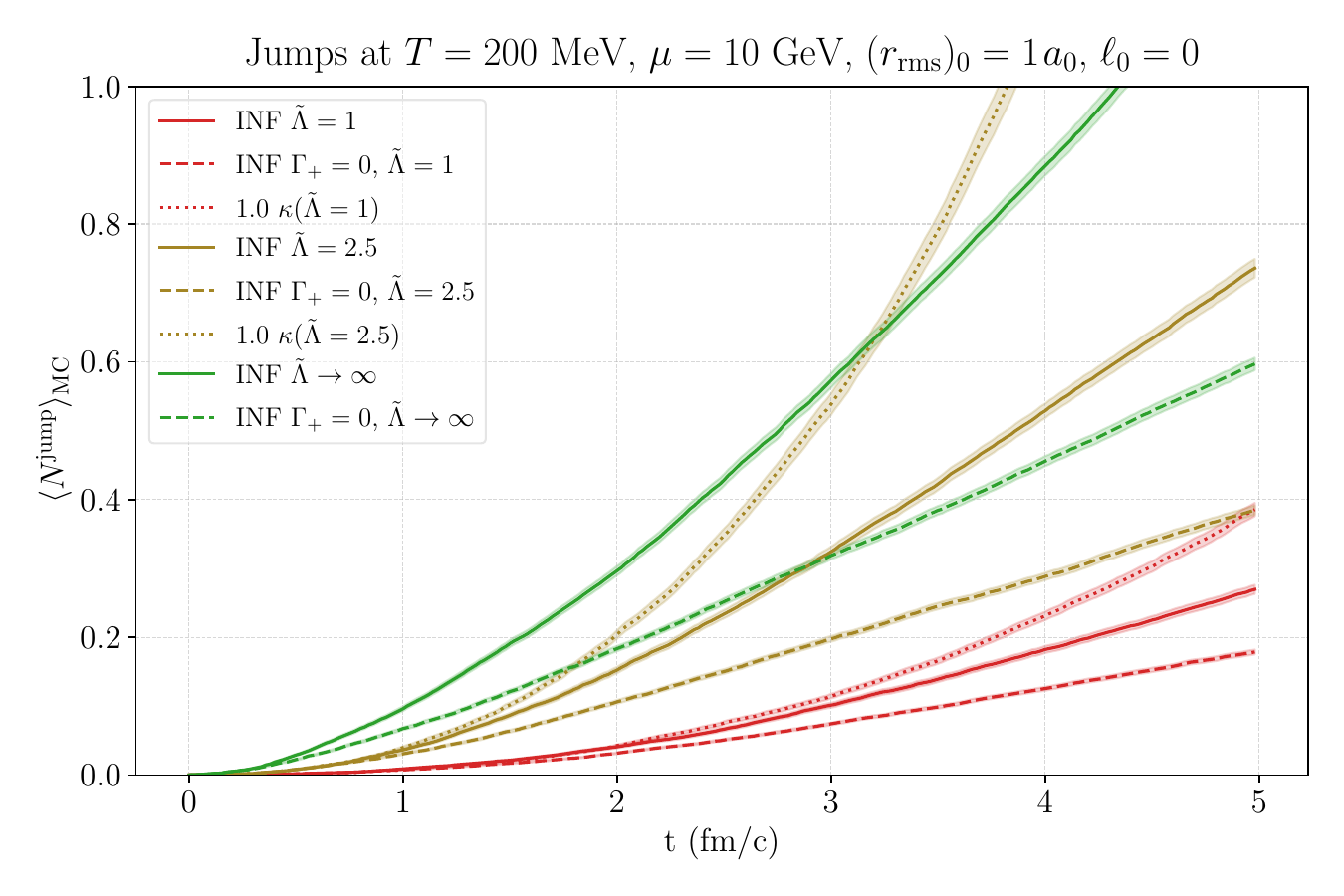}    \includegraphics[width=0.48\textwidth]{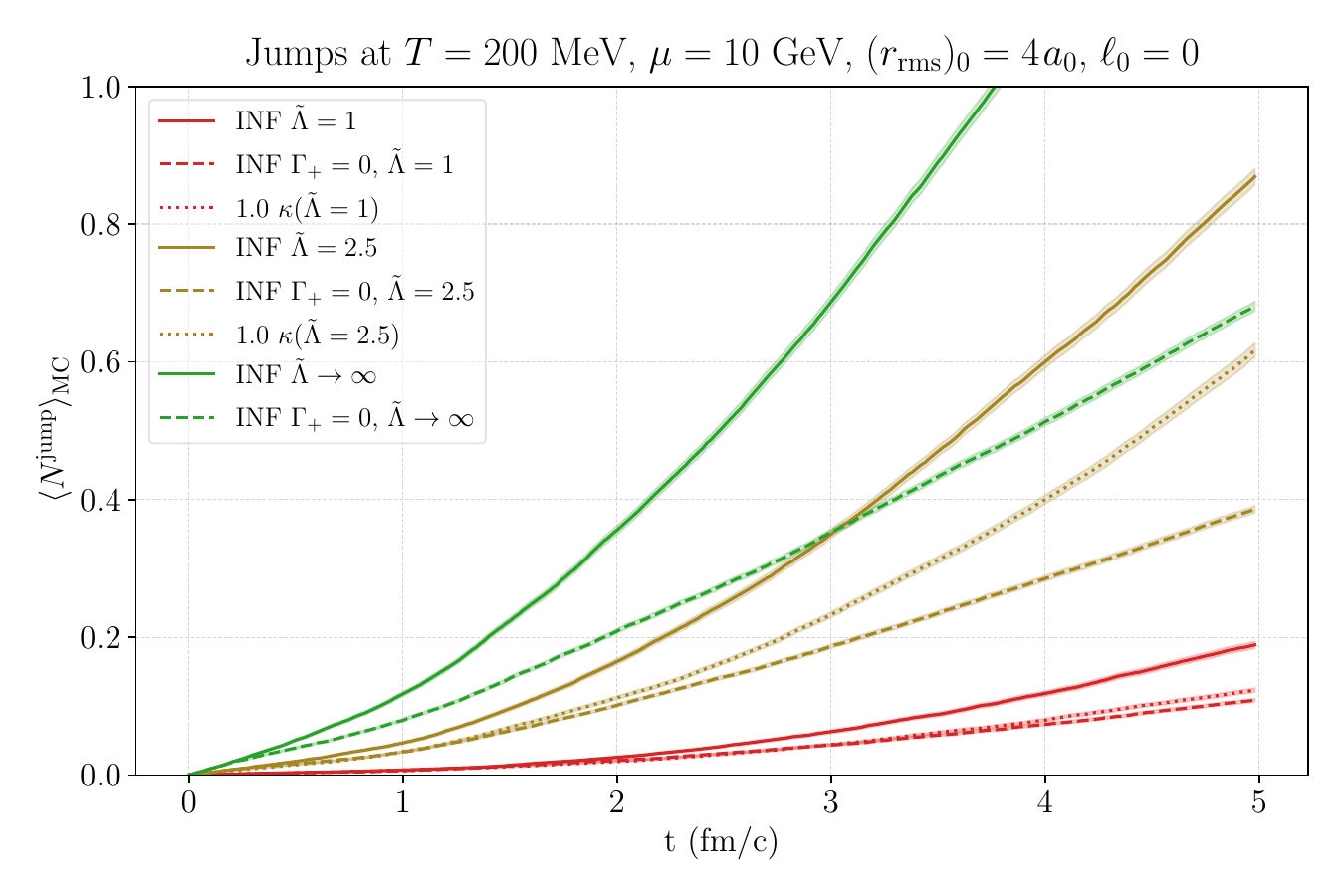}
\end{center}
\caption{Same as in Fig.~\ref{fig:rave-vs-rD}, but for the accumulated number of quantum jumps per trajectory, $\langle N^{\rm jump}\rangle_{\rm MC}$.
Larger values of $\tilde\Lambda$ correspond to larger values of $\kappa^{\tilde\Lambda}$ and therefore to higher interaction rates, as expected from Eqs.~(\ref{eq:kappa-HTL-cutoff}) and~(\ref{eq:Gammas-dip}).
Larger values of $\tilde\Lambda$ also correspond to an earlier departure from the dipole limit and, consequently, to a discrepancy between the QTRAJ-INF and 1.0 results. Setting $\Gamma_+=0$ (i.e. removing parity-conserving $o\to o$ transitions) extends the agreement between the two versions, particularly for broader initial wave-functions (right panel) .}\label{fig:acc-jumps}
\end{figure}

\begin{figure}[!ht]
\begin{center}
\includegraphics[width=0.48\textwidth]{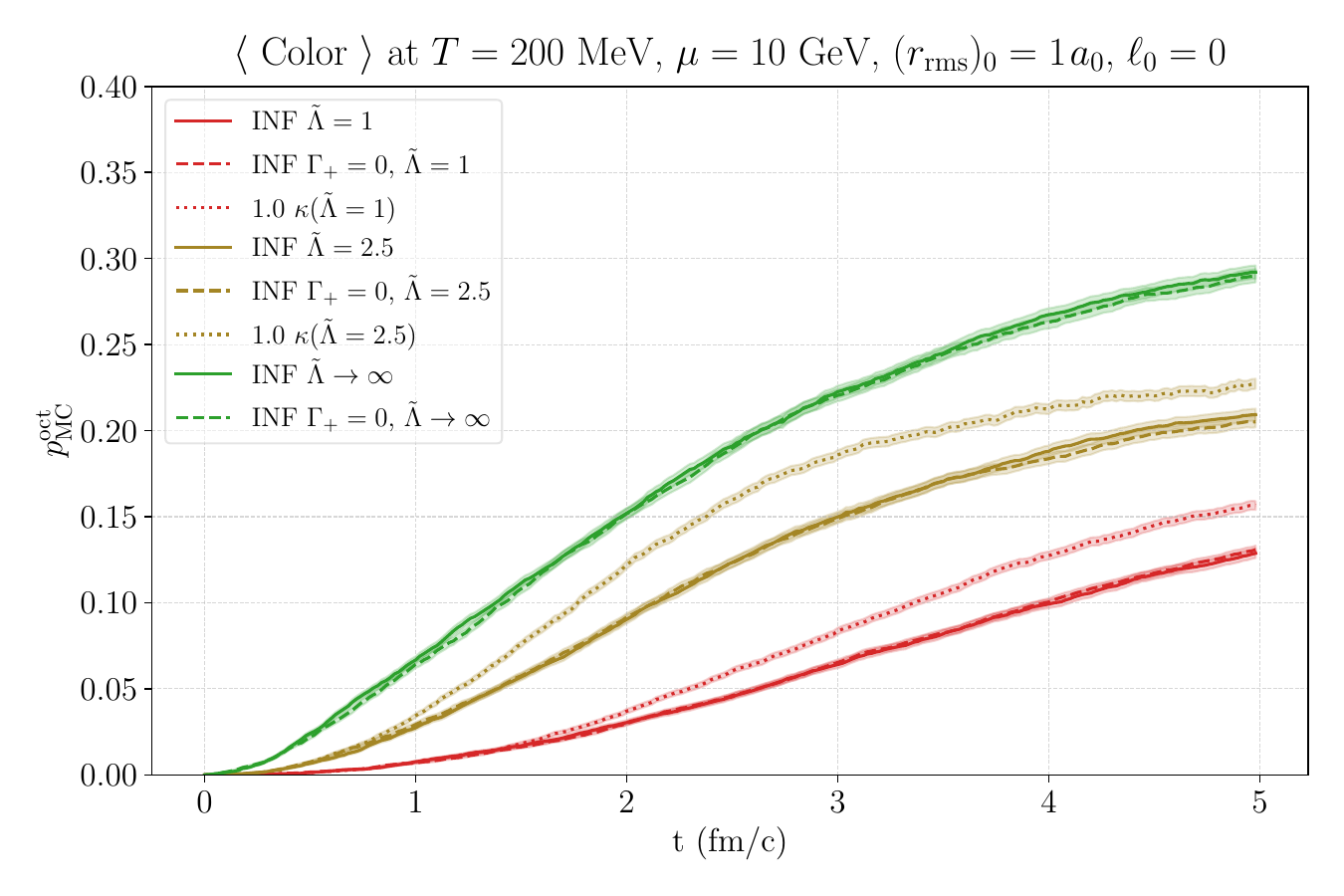}    \includegraphics[width=0.48\textwidth]{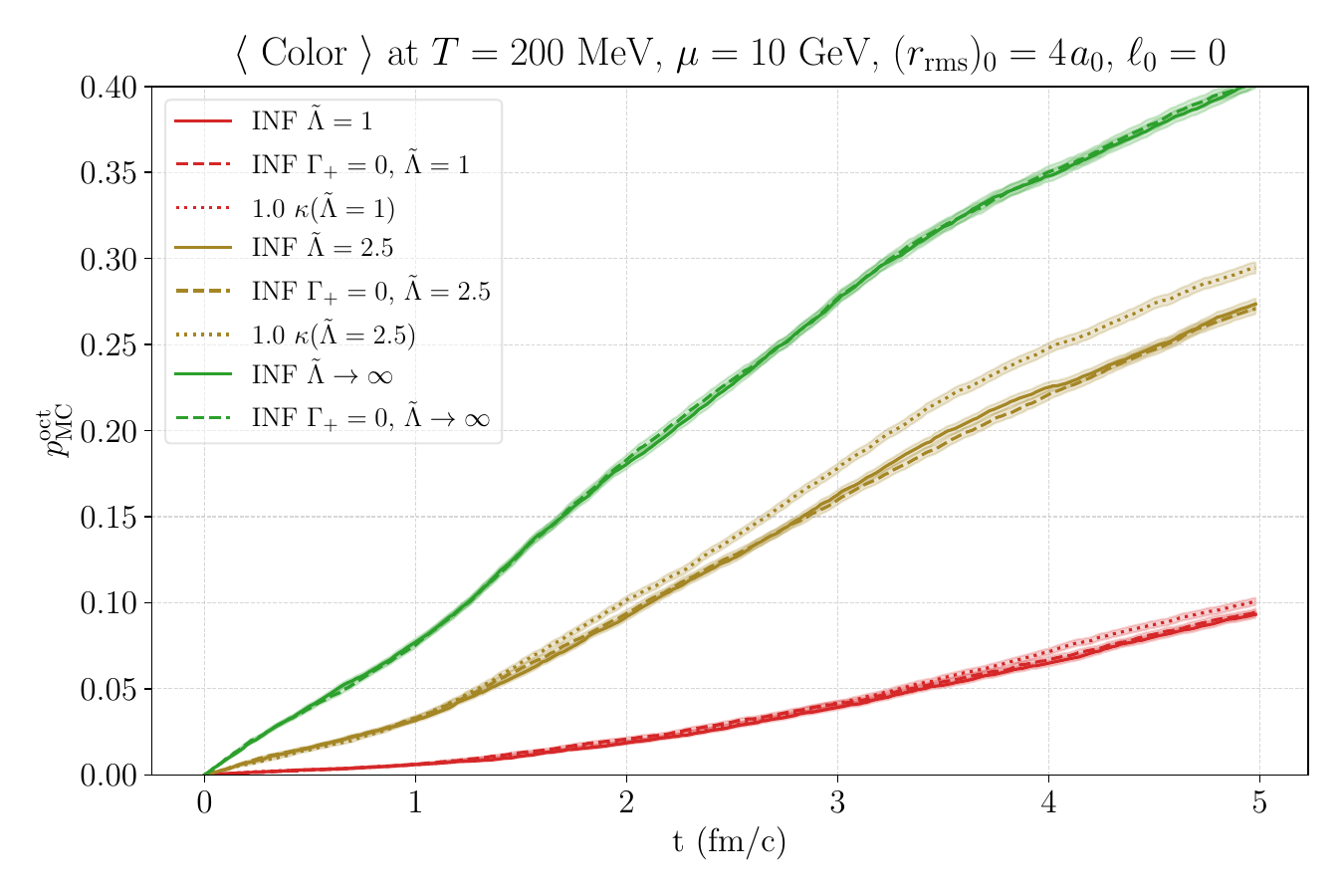}
\end{center}
\caption{Same as in Fig.~\ref{fig:rave-vs-rD}, but for the octet occupation probability, $p_{\rm MC}^{\rm oct}$ . As long as the dipole limit is satisfied (see, in particular, the right panel), versions INF and 1.0 of the QTRAJ code provide identical results for this observable. Parity-conserving $o\to o$ transitions, ignored in QTRAJ 1.0 and responsible for the deviations observed in Fig.~\ref{fig:acc-jumps}, cannot deplete the singlet occupation probability. Larger values of $\tilde\Lambda$ lead to an earlier departure from the dipole regime.
}\label{fig:octet-prob}
\end{figure}

\begin{figure}[!ht]
\begin{center}
\includegraphics[width=0.48\textwidth]{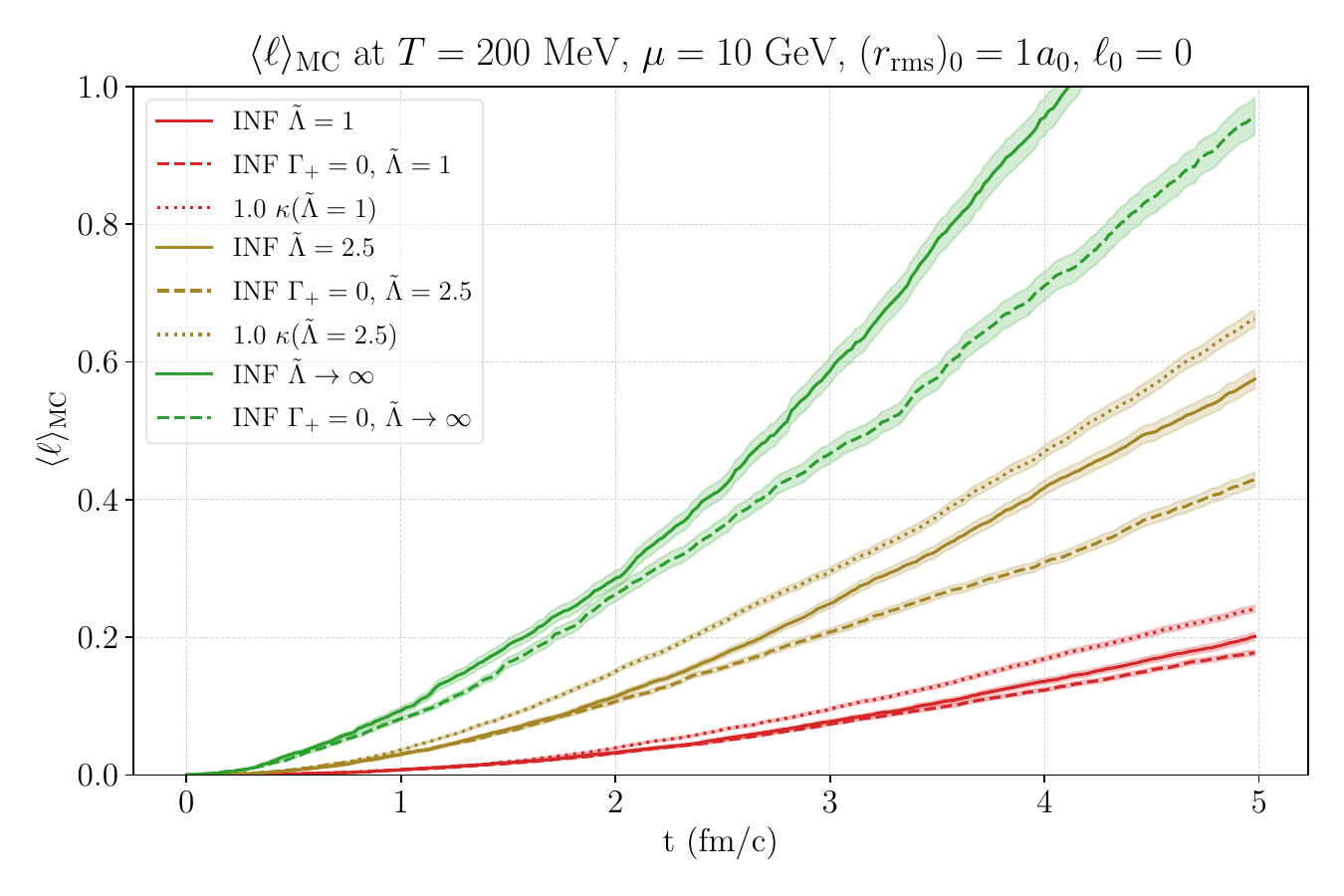}    \includegraphics[width=0.48\textwidth]{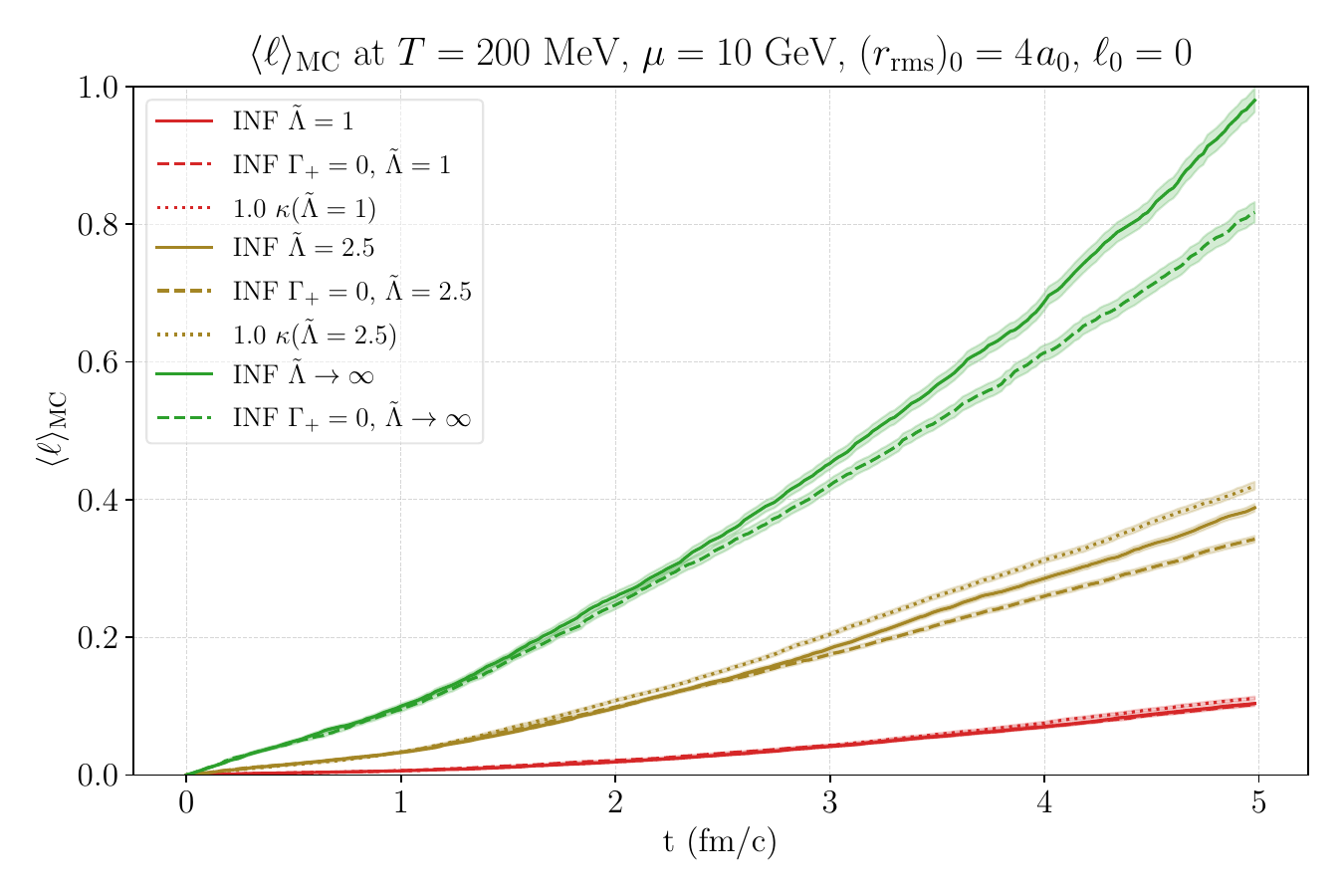}
\end{center}
\caption{
Same as in Fig.~\ref{fig:rave-vs-rD}, but for the expectation value of the orbital angular momentum. As long as the dipole limit holds (see, in particular, the right panel), QTRAJ versions INF and 1.0 yield identical results for this observable, despite the accumulated number of jumps differing significantly when $\Gamma_+\neq 0$. This agreement is consistent with the expectation that, in the dipole limit, parity-conserving transitions are dominated by the $t=0$ term in Eq.~(\ref{eq:Gamma+partial}), corresponding to zero angular-momentum transfer.}\label{fig:l-aver}
\end{figure}

In Figs.~\ref{fig:rave-vs-rD}--\ref{fig:l-aver} we focus on an initial $S$-wave, color-singlet state. In Fig.~(\ref{fig:rave-vs-rD}) we display the time evolution of the
Monte Carlo average of the root-mean-squared radius $r_{\rm rms}\equiv\sqrt{\langle r^2\rangle}$ of the $Q\overline Q$ pair.
For the initial width of the Gaussian wave-function, we consider the values
$r_{\rm rms}(0)=a_0$
(left panel) and $4a_0$ (right panel), where $a_0\equiv 1/(C_F\alpha\mu)$ is the Bohr radius of the corresponding Coulombic bound state. As shown in the figure, a broader initial wave-function allows the condition $\langle r_{\rm rms}\rangle_{\rm MC}\lesssim r_D$ to remain satisfied up to $t\approx 3$ fm/c, whereas a more localized initial state undergoes a more rapid broadening.

Fig.~\ref{fig:acc-jumps} shows the accumulated number of quantum jumps as a function of time. At first sight, the results of QTRAJ-INF (continuous curves) and QTRAJ 1.0 (dotted curves) exhibit an immediate departure, except at very early times. However,
the $\Gamma_+=0$ results (dashed curves)
clearly show that
this discrepancy is entirely due to the presence of parity-conserving $o\to o$ transitions. When the latter are switched off, the predictions of the two codes are in good agreement, within statistical uncertainties. The agreement is particularly evident in the right panel, where, as discussed above, the dipole limit remains valid over a longer time interval.
The rapid increase in the accumulated number of jumps when parity-conserving $o\to o$ transitions are allowed -- even in the dipole regime -- is a consequence of the short-distance behavior of $\Gamma_+$. Unlike $\Gamma_-$, $\Gamma_+$ does not vanish at small pair separations, as shown in Fig.~\ref{Fig:Gamma-pm} and derived in Eq.~(\ref{eq:Gamma_mp-limiting}). Once an $s\to o$ transition has occurred, the $Q\overline{Q}$ pair, even if still of small size, is very likely to undergo further quantum jumps governed by the partial width $\Gamma_+$. Note that, in the dipole limit, parity conserving jumps has no effect. They do not change the angular momentum and they multiply the wave function by a mild function, $j_0\left(\frac{qr}{2}\right)$. In fact, they disappear exactly from the dissipator in this limit.

The above interpretation is confirmed by Fig.~\ref{fig:octet-prob}, where we display the octet occupation probability for the same ensemble of $Q\overline Q$ pairs initially prepared in an $S$-wave, color-singlet state. In this case, as long as the dipole limit remains valid, versions INF and 1.0 of the QTRAJ code yield identical results, since the parity-conserving $o\to o$ transitions included only in QTRAJ-INF do not affect the octet occupation probability. Deviations from the dipole-limit predictions appear earlier for a more localized initial wave-function (left panel) and for larger values of the UV cutoff $\wLambda$ (goldenrod curves).

The same considerations apply to Fig.~\ref{fig:l-aver}, which displays the evolution of the Monte Carlo expectation value of the orbital angular momentum, $\langle \ell\rangle_{\rm MC}$. Also in this case, as long as the dipole limit remains valid, versions INF and 1.0 of the QTRAJ code yield identical results within statistical uncertainties. This is consistent with our expectations, since in the dipole limit the transition widths in Eqs.~(\ref{eq:dGammat-/dq}) and~(\ref{eq:dGammat+/dq}) are dominated by the $t=0$ term of the multipole expansion. 
In the parity-conserving channel, included in QTRAJ-INF but absent in QTRAJ 1.0, this term corresponds to a vanishing exchange of orbital angular momentum and therefore cannot affect the evolution of $\langle \ell\rangle$.

\begin{figure}[!ht]
\begin{center}
\includegraphics[width=0.48\textwidth]{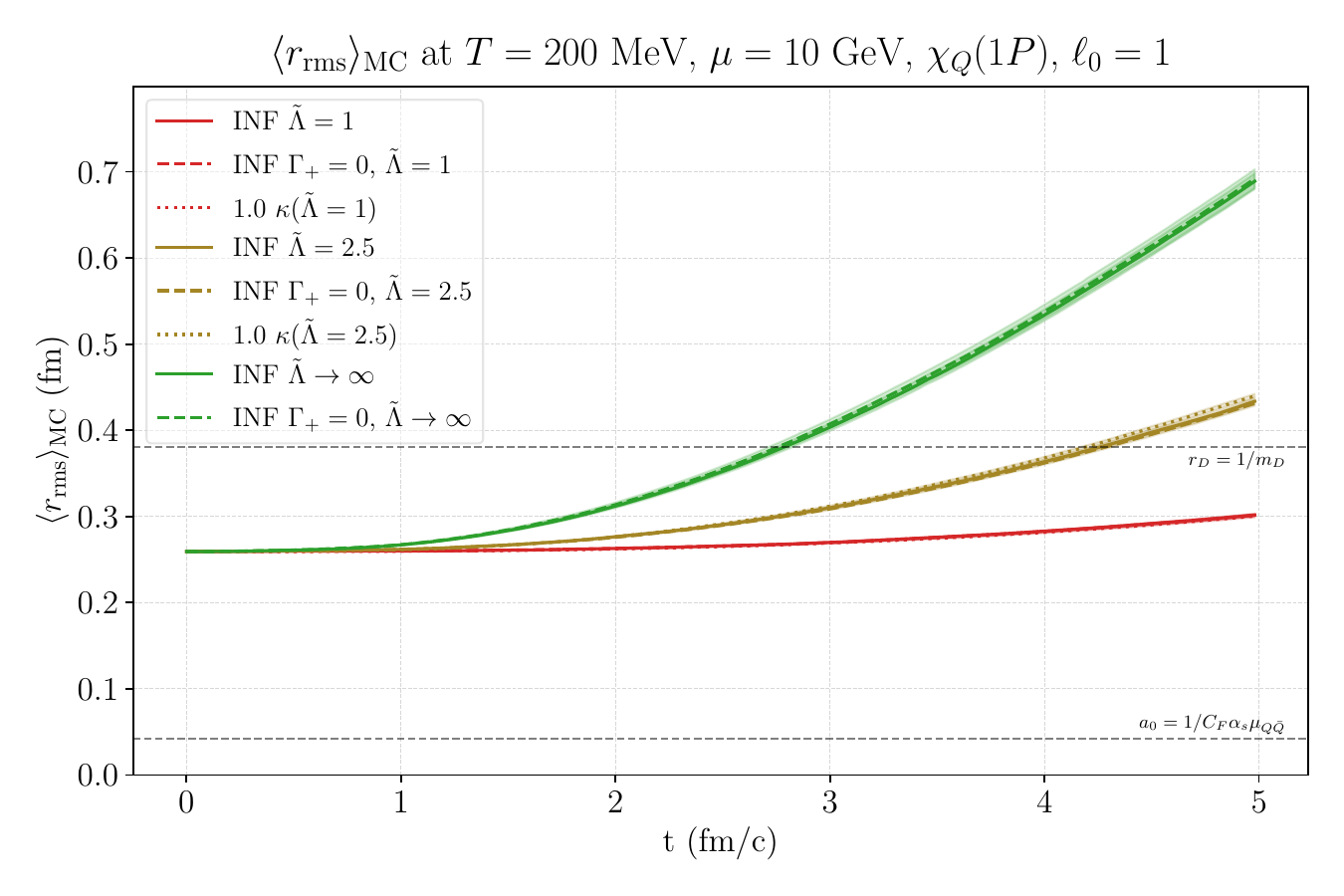}    \includegraphics[width=0.48\textwidth]{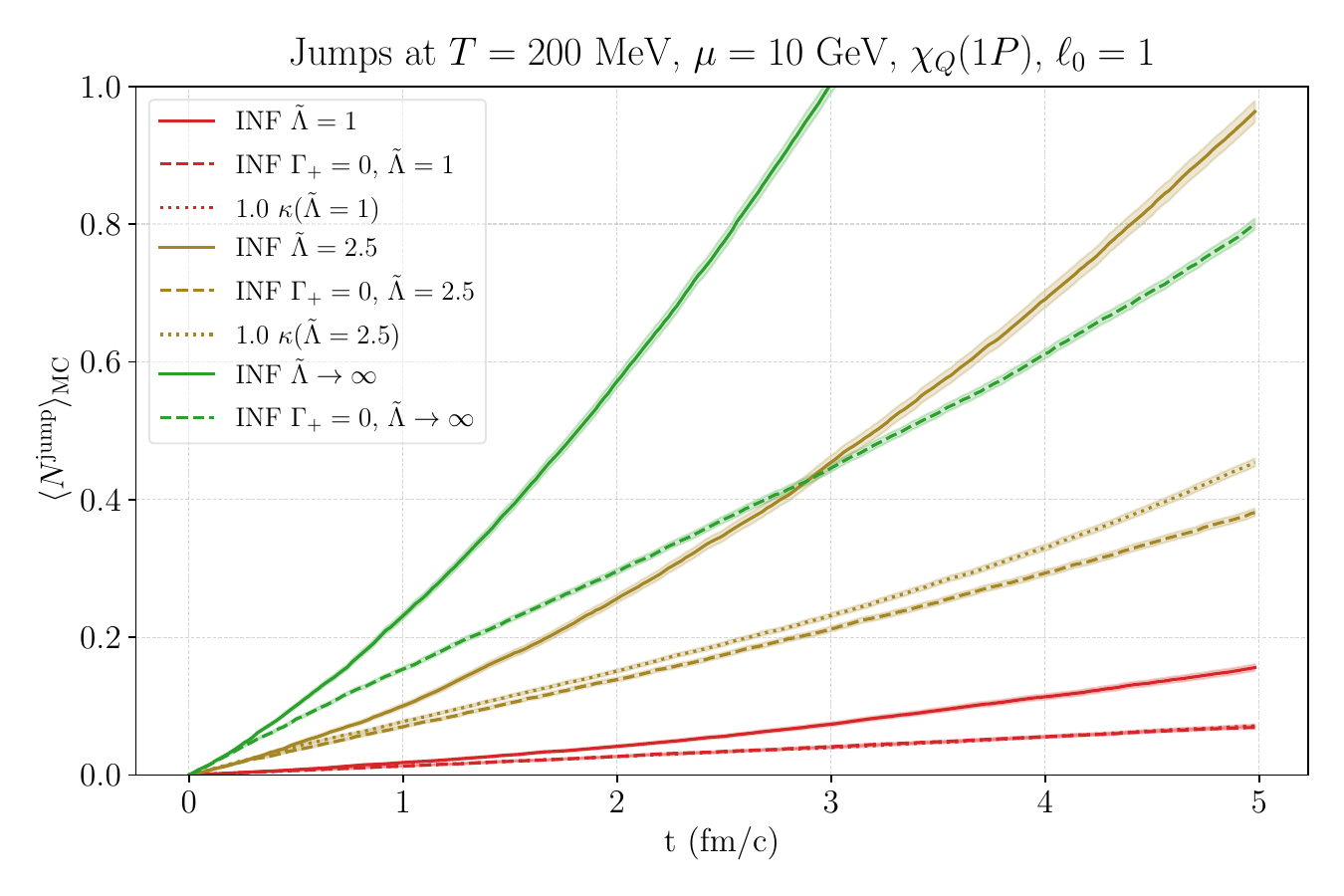}
\end{center}
\caption{In-medium evolution of an initial of color-singlet $Q\overline Q$ pair, taken as a $1P$ eigenstates of a Debye-screened potential with reduced mass $\mu=M_Q/2=10$~GeV. As long as the dipole limit, $\langle r_{\rm rms}\rangle_{\rm MC}<r_D$, remains valid (left panel), the accumulated number of quantum jumps predicted by QTRAJ-INF and QTRAJ 1.0 follows the same evolution once parity-conserving transitions are switched off by setting $\Gamma_+=0$ (right panel, dashed and dotted curves). By contrast, when parity-conserving $o\to o$ transitions are included, they occur with high probability and the pair undergoes a much larger number of quantum jumps (continuous curves).
}\label{fig:Pwave-r+jumps}
\end{figure}

\begin{figure}[!ht]
\begin{center}
\includegraphics[width=0.48\textwidth]{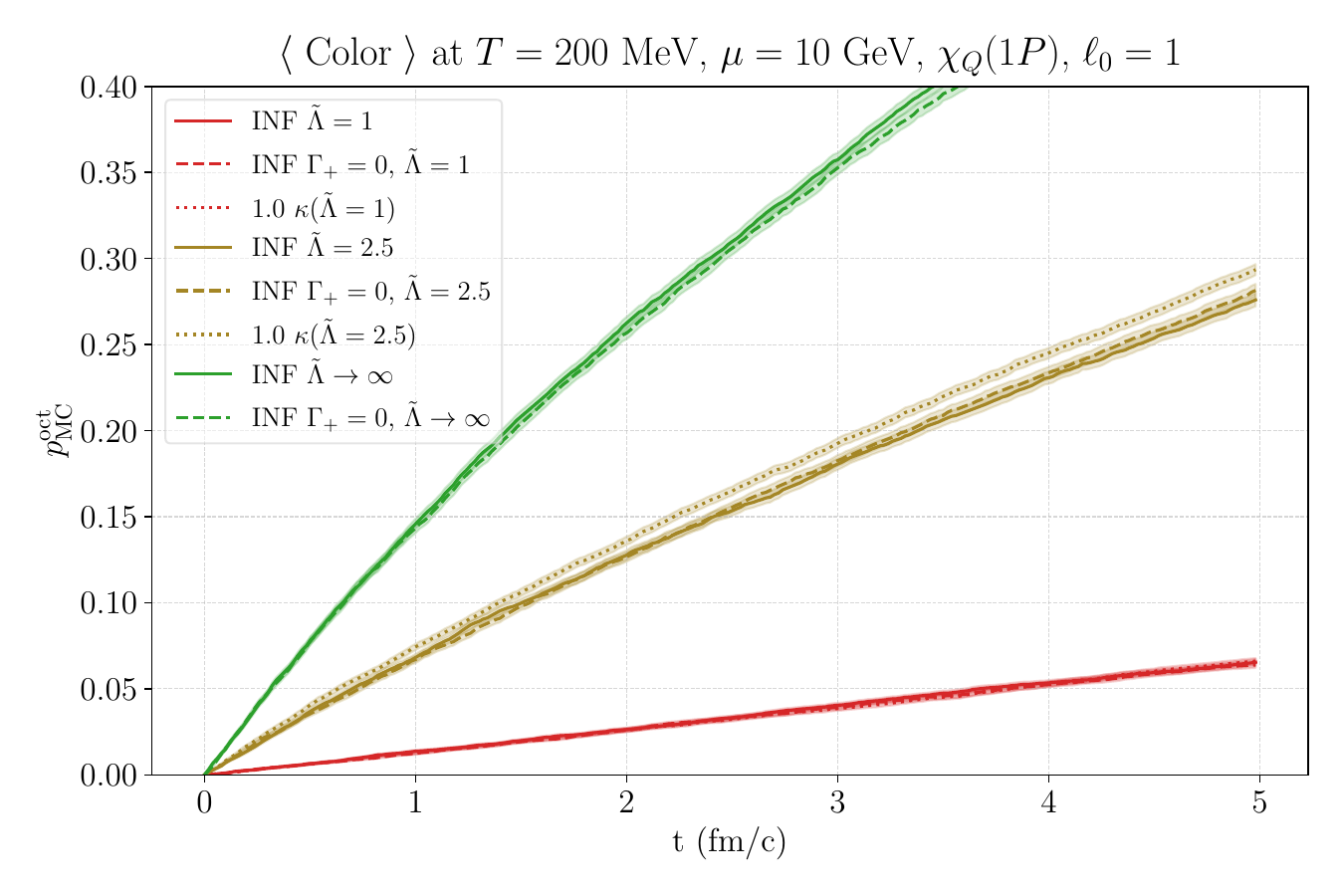}
\includegraphics[width=0.48\textwidth]{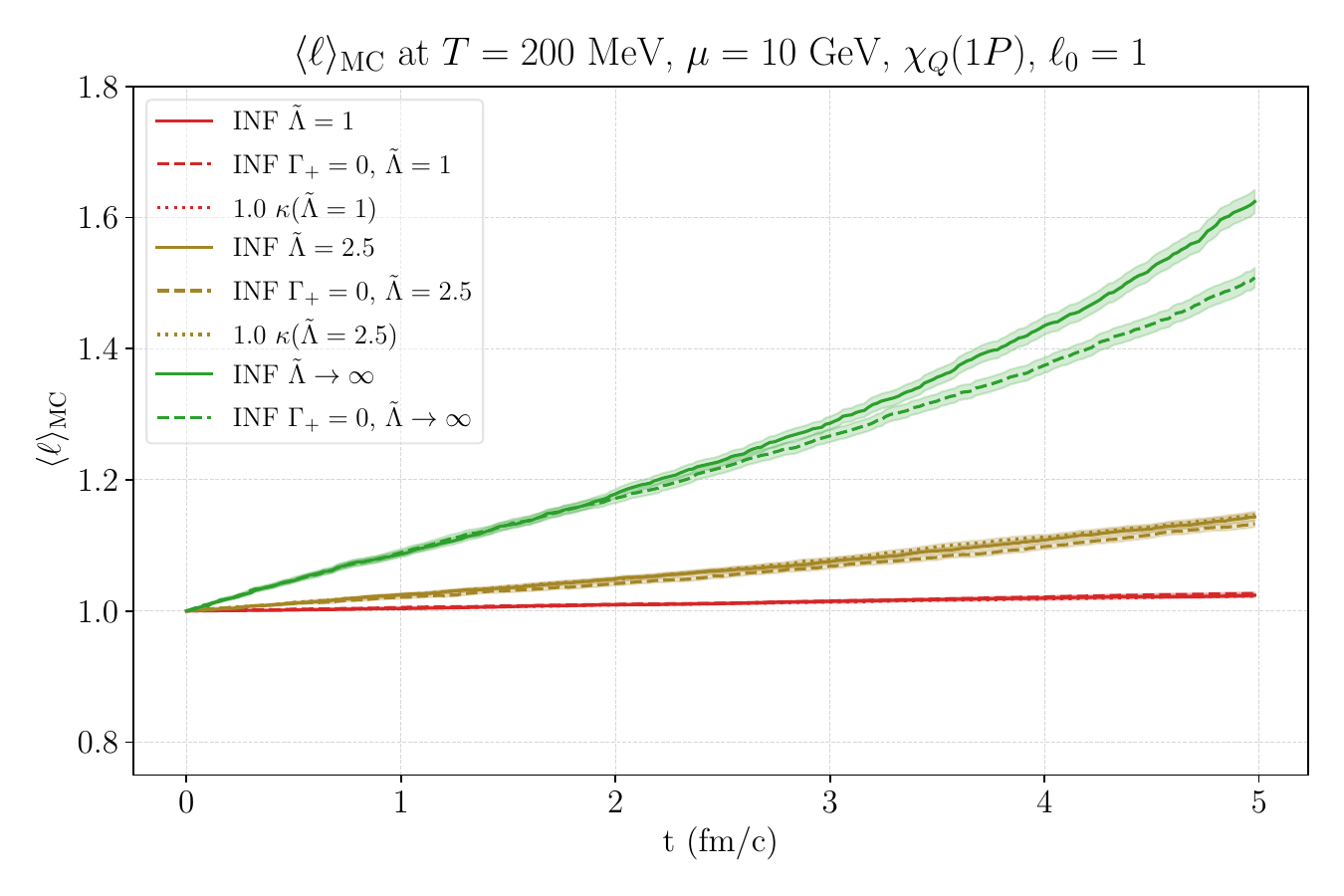}
\end{center}
\caption{Same as in Fig.~\ref{fig:Pwave-r+jumps}, but for the evolution of the octet occupation probability (left panel) and of the expectation value of the orbital angular momentum (right panel). The very good agreement between full QTRAJ-INF and QTRAJ 1.0 results, especially for smaller values of $\wLambda$, reflects the fact that parity-conserving $o\to o$ transitions do not modify the octet occupation probability and, when dominated by the $t=0$ term of the multipole expansion, do not change the orbital angular momentum of the pair.
}\label{fig:Pwave-color+orbital}
\end{figure}
We now address the case of a $P$-wave state as the initial condition. To prevent an excessively rapid broadening of the wave-function, we adopt as initial state the $1P$ eigenfunction of the same color-singlet Debye-screened potential used in QTRAJ for the real part of the $Q\overline Q$ interaction. As can be seen in the left panel of Fig.~\ref{fig:Pwave-r+jumps}, the dipole condition, $\langle r_{\rm rms}\rangle_{\rm MC} \ll r_D$, remains satisfied at least up to $t=5$~fm/c.
The right panel shows that, during this time interval,
once parity-conserving $o\to o$ transitions are switched off by setting $\Gamma_+=0$, -INF (dashed curves) and 1.0 (dotted curves) versions of the QTRAJ code yield identical results for the accumulated number of quantum jumps. As discussed above, allowing these transitions (continuous curves) leads instead to a much larger number of jumps.\\
In Fig.~\ref{fig:Pwave-color+orbital}, starting from the same initial condition, we instead display the octet occupation probability (left panel) and the expectation value of the orbital angular momentum of the pair (right panel). For these observables, the transitions induced by the $\Gamma_+$ width operator play no role and, as long as the dipole limit remains valid, QTRAJ-INF and 1.0 yield results in statistical agreement.

This concludes our analysis of the dipole limit of the HTL-OGE approach. We stress that, once the dimensionless UV cutoff $\wLambda=\Lambda/m_D$ is introduced, QTRAJ results exhibit dipole behavior -- characterized, for instance, by the quadratic growth of the color-singlet width, $\Gamma_s\sim\kappa \hat r^2$ -- only if the inequality in Eq.~(\ref{eq:dipole-appr_wLambda}) is satisfied. Accordingly, throughout the above analysis we have adopted a relatively small value of $\wLambda$, at most of order 2,
to ensure the validity of the dipole limit for a sufficiently long time.
To check how restrictive this condition is, we consider Eq.~(\ref{eq:kappa-HTL-cutoff}) for the HQ momentum broadening transport coefficient $\kappa$. Using for the Debye mass $m_D$ the weak-coupling HTL result in Eq.~(\ref{eq:Debye-HTL}), for an UV cutoff $\wLambda\sim 2$ one gets a ratio $\kappa/T^3\sim 1$, which is significantly smaller than the estimate $\kappa/T^3\,\gsim\, 5$ provided by the most recent lattice-QCD calculations~\cite{Altenkort:2023oms}.
In order to obtain $\kappa/T^3,\gsim,5$, Eq.~(\ref{eq:kappa-HTL-cutoff}) requires a UV cutoff as large as $\wLambda\sim20$. However, such a value further reduces the range over which the width operator of a $Q\overline Q$ pair exhibits dipole-like behavior. Moreover, $\wLambda\sim20$ lies outside the range of validity of the HTL approximation.
To summarize, on the one hand soft collisions with momentum transfer $q\sim m_D$ are sufficient to provide a reliable estimate of the interaction rate of a single color charge in the plasma: a cutoff $\wLambda=2$ already accounts for about 80\% of the full result, see Eq.~(\ref{eq:Gamma-single-cutoff}).
On the other hand, hard collisions, with $q\gg m_D,$ affect both the momentum broadening of a single color charge (they are rare, but they transfer high momenta) and the quantum transitions of a small color-singlet $Q\overline Q$ pair (only short-wavelength gluons are able to resolve the individual color charges). 
Thus, applying the present OGE approximation in the dipole regime requires overcoming the limitations of the HTL approximation.

\section{Numerical results}\label{sec:numerical}
\subsection{Bottomonium production at freeze-out: direct and feed-down contributions}\label{subsec:dir+feed}
At the end of the in-medium evolution, for each trajectory, the probability of \emph{direct} production of a given bottomonium state $|i\rangle$ -- for which, in the present calculation, only the leading-order color-singlet component of its NRQCD Fock-space expansion~\cite{Bodwin:1994jh} is retained -- is given by its squared overlap with the normalized pair wave-function at freeze-out time $t_{\rm FO}$,
\begin{equation}
P_i^{\rm dir}(t_{\rm FO})=\frac{|\langle i|\psi(t_{\rm FO})\rangle|^2}{\langle\psi(t_{\rm FO})|\psi(t_{\rm FO})\rangle}\,.\label{eq:overlap-FO}
\end{equation}
A statistical average over all trajectories involved in the simulation is then required by the QTRAJ approach in order to get results equivalent to a deterministic evolution of the reduced density matrix of the sytem.\\
Of course, for most of the trajectories, the above matrix element identically vanishes, since the pair can find itself in a color octet state or in an orbital angular-momentum channel orthogonal to $|i\rangle$. However, even after performing the above Monte Carlo average, $\langle P_i^{\rm dir}\rangle_{\rm MC}$ 
is not the quantity suitable for direct comparison with experimental data. For each bottomonium state, the feed-down from the strong and radiative decays of all higher-mass states must be included, since these decays occur on time-scales too short to allow their contributions to be experimentally disentangled. For each state $i$ the average production probability relevant for experimental measurements is then given by
\begin{equation}
\langle P_i^{\rm tot}\rangle_{\rm MC}=\langle P_i^{\rm dir}\rangle_\MC +\sum_{i'>i}\widetilde\Gamma_{ii'}\langle P_{i'}^{\rm tot}\rangle_\MC\,,\label{eq:decay-chain}
\end{equation}
where the entries of the vectors $\vec P^{\rm tot/dir}$ are assumed to be ordered in increasing mass ($M_{i+1}>M_i$),\label{eq:states}
\begin{equation}
\left[\Upsilon(1S), \chi_{b0}(1P),\chi_{b1}(1P),\chi_{b2}(1P), \Upsilon(2S), \chi_{b0}(2P),\chi_{b1}(2P), \chi_{b2}(2P), \Upsilon(3S)\right]^T\,,    
\end{equation}
$\widetilde\Gamma_{ii'}\equiv\Gamma_{i'\to i}/\Gamma^{\rm tot}_{i'}$  is the branching ratio of the $i'\to i$ decay and we made it explicit that the $\widetilde\Gamma$ matrix has non-vanishing elements only in its upper triangular part, for which $M_{i'}>M_i$. Notice that, experimentally, bottomonium production is heavy-ion collisions is studied through the detection of the $\Upsilon(nS)\to\mu^+\mu^-$ decays, where the $\Upsilon(nS)$ are $J^P=1^-$ states, with $L=0$ and total spin $S=1$. Accordingly, in the above list, only $S=1$ excited states have been included, since they are the only ones providing a relevant feed-down contribution. Notice that we could have introduced also the $\chi_b(3P)$ among the excited states, which is seen to give a non-negligible contribution to the $\Upsilon(3S)$ production~\cite{LHCb:2014ngh}; however, since no quantitative information on its branching ratios is available from the PDG, we omit it from our matrix, together with all higher excited states. Thus, in the present study, the only contribution to $\Upsilon(3S)$ comes from its direct production.
With this simplification, which we intend to relax in future work, the feed-down matrix obtained using the most recent PDG branching ratios~\cite{ParticleDataGroup:2026mpi} reads:  
\begin{equation}
\widetilde\Gamma=\begin{pmatrix}
0 & 0.0194 & 0.352 & 0.180 & 0.2645 & 0.0038 & 0.1153 & 0.077 & 0.0657\\
0 & 0 & 0 & 0 & 0.038 & 0 & 0 & 0 & 0.0027 \\
0 & 0 & 0 & 0 & 0.069 & 0 & 0.0091 & 0 & 0.001 \\
0 & 0 & 0 & 0 & 0.0715 & 0 & 0 & 0.0051 & 0.01 \\
0 & 0 & 0 & 0 & 0 & 0.0138 & 0.181 & 0.089 & 0.106 \\
0 & 0 & 0 & 0 & 0 & 0 & 0 & 0 & 0.059 \\
0 & 0 & 0 & 0 & 0 & 0 & 0 & 0 & 0.126 \\
0 & 0 & 0 & 0 & 0 & 0 & 0 & 0 & 0.131 \\
0 & 0 & 0 & 0 & 0 & 0 & 0 & 0 & 0
\end{pmatrix}\,.\label{eq:feed-down_matrix}
\end{equation}
Getting the \emph{total} production probability of a given bottomonium state requires a matrix inversion. In fact,
\begin{equation}
(\mathbb{I}-\widetilde\Gamma)_{ii'}\langle P_{i'}^{\rm tot}\rangle_\MC=  \langle P_{i}^{\rm dir}\rangle_\MC\qquad\Longrightarrow\quad
\langle P_{i}^{\rm tot}\rangle_\MC=[(\mathbb{I}-\widetilde\Gamma)^{-1}]_{ii'}\langle P_{i'}^{\rm dir}\rangle_\MC\,.
\end{equation}
Expanding the geometric series one gest:
\begin{equation}
\langle\vec P^{\rm tot}\rangle=\langle\vec P^{\rm dir}\rangle+ \widetilde\Gamma\langle\vec P^{\rm dir}\rangle+\widetilde\Gamma^2\langle\vec P^{\rm dir}\rangle+...,
\end{equation}
showing that sequential feed-down processes like $3\to 2+X\to 1 + Y + X$ are correctly included. 

From Eq.~(\ref{eq:feed-down_matrix}) one easily gets
\begin{equation}
(\mathbb{I}-\widetilde\Gamma)^{-1}=
\begin{pmatrix}
1 & 0.0194 & 0.3520 & 0.1800 & 0.3024 & 0.0080 & 0.1732 & 0.1048 & 0.1360\\
0 & 1 & 0 & 0 & 0.0380 & 0.0005 & 0.0069 & 0.0034 & 0.0081\\
0 & 0 & 1 & 0 & 0.0690 & 0.0010 & 0.0216 & 0.0061 & 0.0119\\
0 & 0 & 0 & 1 & 0.0715 & 0.0010 & 0.0129 & 0.0115 & 0.0208\\
0 & 0 & 0 & 0 & 1 & 0.0138 & 0.1810 & 0.0890 & 0.1413\\
0 & 0 & 0 & 0 & 0 & 1 & 0 & 0 & 0.0590\\
0 & 0 & 0 & 0 & 0 & 0 & 1 & 0 & 0.1260\\
0 & 0 & 0 & 0 & 0 & 0 & 0 & 1 & 0.1310\\
0 & 0 & 0 & 0 & 0 & 0 & 0 & 0 & 1
\end{pmatrix}
\label{eq:inverse-feed-down}    
\end{equation}
which, due to the triangular structure of the $\widetilde\Gamma$ matrix, trivially follows from
\begin{equation}
(\mathbb{I}-\widetilde\Gamma)^{-1}
= \mathbb{I}+\widetilde\Gamma+\widetilde\Gamma^2+...+\widetilde\Gamma^8\,.  
\end{equation}
Truncating the above expansion to linear order in $\widetilde\Gamma$ one gets
\begin{equation}
(\mathbb{I}-\widetilde\Gamma)^{-1}
\approx  \mathbb{I}+\widetilde\Gamma=\begin{pmatrix}
1 & 0.0194 & 0.352 & 0.180 & 0.2645 & 0.0038 & 0.1153 & 0.077 & 0.0657\\
0 & 1 & 0 & 0 & 0.038 & 0 & 0 & 0 & 0.0027\\
0 & 0 & 1 & 0 & 0.069 & 0 & 0.0091 & 0 & 0.001\\
0 & 0 & 0 & 1 & 0.0715 & 0 & 0 & 0.0051 & 0.01\\
0 & 0 & 0 & 0 & 1 & 0.0138 & 0.181 & 0.089 & 0.106\\
0 & 0 & 0 & 0 & 0 & 1 & 0 & 0 & 0.059\\
0 & 0 & 0 & 0 & 0 & 0 & 1 & 0 & 0.126\\
0 & 0 & 0 & 0 & 0 & 0 & 0 & 1 & 0.131\\
0 & 0 & 0 & 0 & 0 & 0 & 0 & 0 & 1
\end{pmatrix}\,,    
\end{equation}
which, modulo a different ordering of the states and the inclusion of the radiative decays of the $\Upsilon(2S)$ and $\Upsilon(3S)$ states, coincides with the matrix $F$ employed in~\cite{Brambilla:2020qwo}, where only single-step decay processes have been included.

Notice that, although in our approach the states $\chi_{b_0}(nP)$, $\chi_{b_1}(nP)$ and $\chi_{b_2}(nP)$ -- corresponding to the different possible values of the total angular momentum $\vec J=\vec L + \vec S$ -- are characterized by the same spatial wave-function, they contribute differently, through their decays, to $\Upsilon(nS)$ production. For this reason, we treat them as different particles.
Once the probability for the direct formation of a generic $\chi_b(nP)$ state at freeze-out has been calculated, we select the specific angular-momentum channel with a probability given by its degeneracy: $1/9$ for $\chi_{b_0}(nP)$, $1/3$ for $\chi_{b_1}(nP)$ and $5/9$ for $\chi_{b_2}(nP)$.

\subsection{The initial reduced density matrix}\label{subsec:initial}
At leading order in the NRQCD Fock-state expansion, each physical quarkonium state can be identified with the corresponding color-singlet $Q\overline Q$ eigenstate of a non-relativistic Hamiltonian.
Within this setup, it is important to choose an initial wave-function for the $Q\overline Q$ pair -- or, if different primordial production mechanisms contribute to the final observables, a statistical ensemble of wave-functions -- such that, in the absence of medium effects, it correctly reproduces the relative yields of the different bottomonium states observed in proton--proton collisions.
Experimental information at the LHC is mainly available for $\Upsilon(nS)$ states, through their di-muon decay $\Upsilon(nS)\to\mu^+\mu^-$~\cite{CMS:2010wld,LHCb:2013itw}, and for $\chi_{b_j}(nP)$ states, through their radiative decays $\chi_{b_j}(nP)\to \Upsilon(mS)\,\gamma$~\cite{LHCb:2012qym,LHCb:2014ngh,CMS:2014bsd,ATLAS:2011icy}.\\
Thus, within our framework, for the reduced density matrix of the $Q\overline Q$ pair at time $t=0^+$, immediately after its production, we can adopt the following ansatz:
\begin{equation}    \rho_Q(0^+)=\sum_{c=s,o}\sum_{\ell}p_{c,\ell}\,|\psi_{c,\ell}^{\rm hard}(0^+)\rangle\langle\psi_{c,\ell}^{\rm hard}(0^+)|\,.\label{eq:init-dens-matrix}
\end{equation}
Accordingly, the probability that in the absence of a medium the initial state collapses into a given color-singlet eigenstate of the Cornell Hamiltonian is given by the matrix element
\begin{equation}
\langle n\,^{2S+1}L_J|\rho_Q(0^+)|n\,^{2S+1}L_J\rangle=p_{s,L}\,|\langle n\,^{2S+1}L_J|\psi_{s,L}^{\rm hard}(0^+)\rangle|^2\,,\label{eq:no-medium}
\end{equation}
where the squared overlap $|\langle n\,^{2S+1}L_J|\psi_{s,L}^{\rm hard}(0^+)\rangle|^2$ does not evolve in time, as follows from expanding $|\psi_{s,L}^{\rm hard}(0^+)\rangle$ in the orthonormal basis formed by the eigenstates of the Cornell Hamiltonian
\begin{equation}
    H_{\rm Cornell}=-\frac{\vec\nabla^2}{m_Q}-C_F\frac{\alpha_s^{\rm Cornell}}{r}+\sigma\,r\,,\label{eq:Cornell-Hamilt}
\end{equation}
where the values $m_Q=4.733$ GeV, $\sigma=0.207$ GeV$^2$, and $\alpha_s^{\rm Cornell}=0.356$, as determined from a fit to the bottomonium spectrum, are taken from Ref.~\cite{Mateu:2018zym}.

The orthonormality of the spherical harmonics allows us to focus on the radial dynamics, getting
\begin{equation}
\langle n\,^{2S+1}L_J|\rho_s(0^+)|n\,^{2S+1}L_J\rangle=p_{s,L}\, |\langle R_{n,L}^{\rm Cornell}|R_L^{\rm hard}(0^+)\rangle|^2\,,   
\end{equation}
where, after setting $u_L(r)\equiv r\,R_L(r)$, one has 
\begin{equation}
 \langle R_{n,L}^{\rm Cornell}|R_L^{\rm hard}\rangle=\int r^2 dr\, R_{n,L}^{\rm Cornell\,*}(r)R_L^{\rm hard}(r)= \int dr\, u_{n,L}^{\rm Cornell\,*}(r)u_L^{\rm hard}(r)\,.  
\end{equation}
As done in Sec.~\ref{sec:dipole-numerics}, for the initial pair wave-function arising from the hard production we take a Gaussian of the form
\begin{equation}
u_L^{\rm hard}(r)\sim r^{L+1}e^{-r^2/4\sigma_r^2}\quad\longrightarrow\quad\langle r^2\rangle=(2L+3)\sigma_r^2\,.\label{eq:initial-Gauss}    
\end{equation}

\begin{figure}[!ht]
\begin{center}
\includegraphics[width=0.48\textwidth]{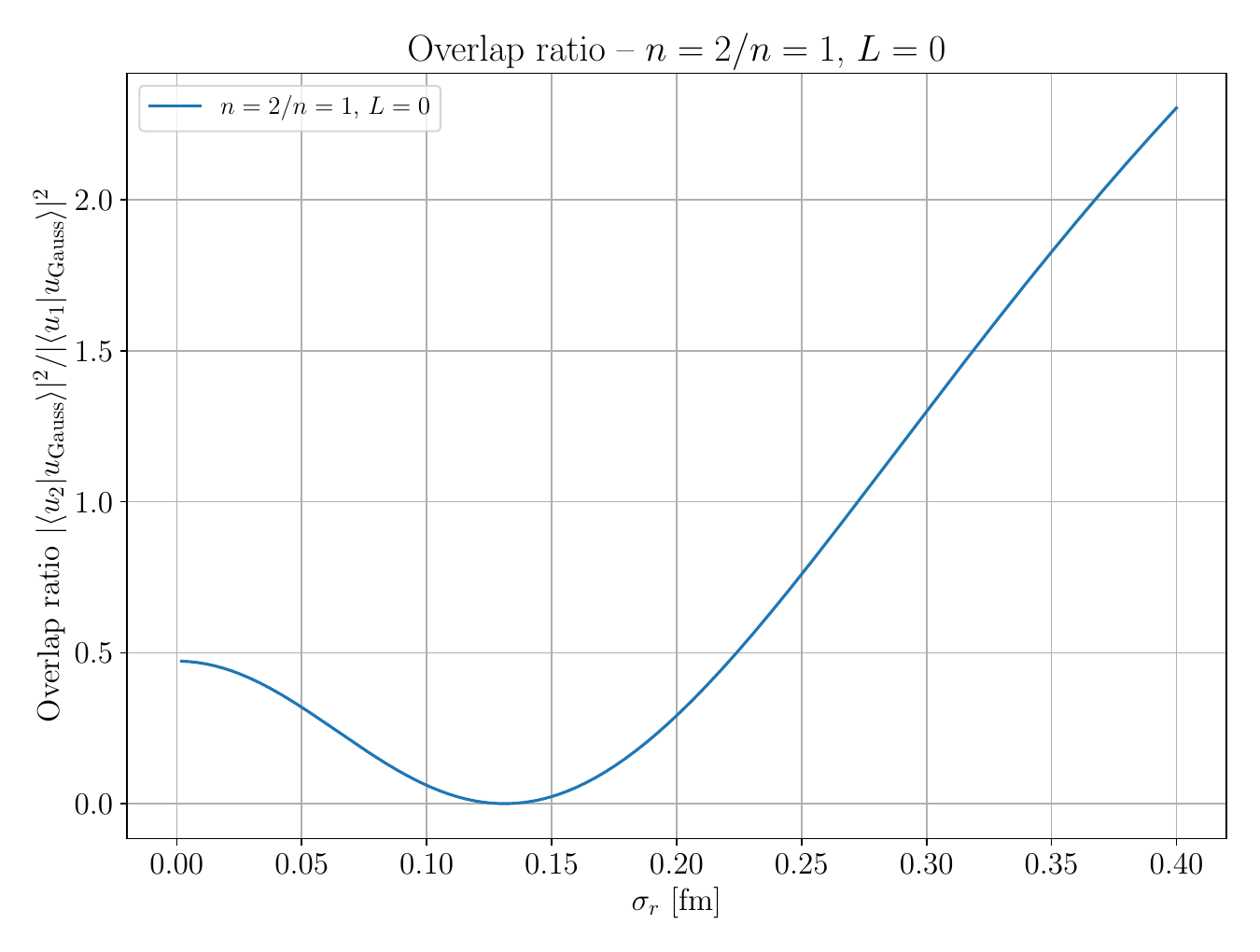}    \includegraphics[width=0.48\textwidth]{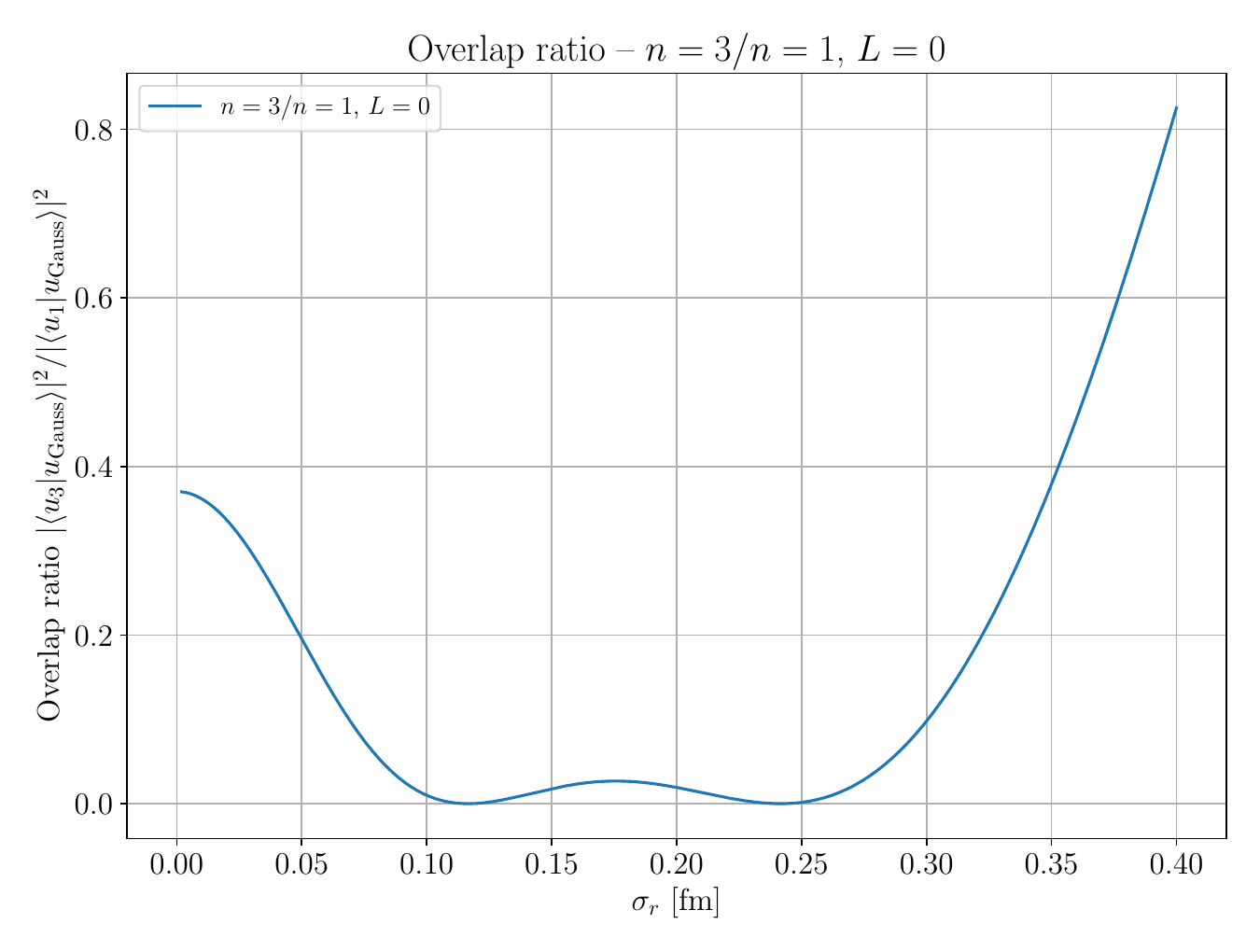}
\end{center}
\caption{Ratio of the direct production yields $Y^{\rm dir}(2S)/Y^{\rm dir}(1S)$ (left panel) and $Y^{\rm dir}(3S)/Y^{\rm dir}(1S)$ (right panel) predicted by the Gaussian ansatz in Eq.~(\ref{eq:initial-Gauss}) for the initial $Q\overline Q$ wave-function -- taken in a $L=0$, color-singlet state -- plotted as a function of the width, $\sigma_r$.}\label{fig:overlap-ratio}
\end{figure}
In setting the value of $\sigma_r$, one has to verify that this leads to a reasonable estimate of the direct production of the different bottomonium states in the considered angular-momentum channel, according to
\begin{equation}
  p_{s,L} |\langle R_{n,L}^{\rm Cornell}|R_L^{\rm hard}(0^+)\rangle|^2=\frac{f^{\rm dir}(n\,^{2S+1}L_J)\sigma^{\rm exp}(n\,^{2S+1}L_J;|y|<y_{\rm cut})}{\sigma^{b\bar b}(|y_b|,|y_{\bar b}|<y_{\rm cut})}\,,\label{eq:squared-overlap_new} 
\end{equation}
where $\sigma^{\rm exp}(n\,^{2S+1}L_J;|y|<y_{\rm cut})$ is the measured production cross-section of the $n\,^{2S+1}L_J$ state within the experimental acceptance, $f^{\rm dir}(n\,^{2S+1}L_J)$ is its fraction of direct production, not coming from strong or radiative decays, and $\sigma^{b\bar b}(|y_b|,|y_{\bar b}|<y_{\rm cut})$ is the $b\overline b$ cross-section within the same rapidity interval.
By taking the ratio of the above quantity for different bottomonium states a lot of systematic uncertainties cancel, albeit at the cost of obtaining weaker constraints on the initial wave-function:
\begin{equation}
    \frac{|\langle R_{n_1,L}^{\rm Cornell}|R_L^{\rm hard}(0^+)\rangle|^2}{|\langle R_{n_2,L}^{\rm Cornell}|R_L^{\rm hard}(0^+)\rangle|^2}=\frac{f^{\rm dir}(n_1\,^{2S+1}L_J)\sigma^{\rm exp}(n_1\,^{2S+1}L_J;|y|<y_{\rm cut})}{f^{\rm dir}(n_2\,^{2S+1}L_J)\sigma^{\rm exp}(n_2\,^{2S+1}L_J;|y|<y_{\rm cut})}\equiv\frac{Y^{\rm dir}(n_1\,^{2S+1}L_J)}{Y^{\rm dir}(n_2\,^{2S+1}L_J)},.
\end{equation}
Results for the direct-yield ratios $Y^{\rm dir}(2S)/Y^{\rm dir}(1S)$ and $Y^{\rm dir}(3S)/Y^{\rm dir}(1S)$, obtained using a Gaussian $S$-wave initial wave-function, are shown in Fig.~\ref{fig:overlap-ratio} as a function of its width.
In the following, we will assess the sensitivity of our numerical predictions to the width of the initial Gaussian wave-function by varying it around the reference value given by the heavy-quark Compton wavelength, $\sigma_r \approx 1/m_b \approx 0.04$~fm, corresponding to an rms radius of $r_{\rm rms} \approx 0.07$~fm. We have to check whether this choice is consistent with the experimental constraints provided by bottomonium production in $pp$ collisions.
In this regard, the most comprehensive information is available for $S$-wave states.
Experimental results for their production cross sections in $pp$ collisions at $\sqrt{s}=7$ TeV for $|y|<2$ are given in Ref.~\cite{CMS:2010wld}. Exploiting the PDG branching ratios for the $\Upsilon(nS)\to\mu^+\mu^-$ decays one gets:
\begin{subequations}
\begin{align}
&\sigma(pp\to \Upsilon(1S)X)\,{\cal B}(\Upsilon(1S)\to\mu^+\mu^-)=7.37\pm0.82\;{\rm nb}\quad\longrightarrow \quad\sigma^{\rm exp}(pp\to \Upsilon(1S)X)=297\pm33 \; {\rm nb}\label{eq:1S-tot}\\
&\sigma(pp\to \Upsilon(2S)X)\,{\cal B}(\Upsilon(2S)\to\mu^+\mu^-)=1.90\pm 0.23\;{\rm nb}\quad\longrightarrow\quad\sigma^{\rm exp}(pp\to \Upsilon(2S)X)=98.4\pm14.7 \; {\rm nb}\label{eq:2S-tot}\\
&\sigma(pp\to \Upsilon(3S)X)\,{\cal B}(\Upsilon(3S)\to\mu^+\mu^-)=1.02\pm0.13\;{\rm nb}\quad\longrightarrow
\quad\sigma^{\rm exp}(pp\to \Upsilon(3S)X)=46.8\pm7.5 \; {\rm nb}\label{eq:3S-tot}
\end{align}\label{eq:nS-tot}
\end{subequations}
In order to get the direct-yield ratios with respect to the ground state
\begin{equation}
 \frac{ |\langle nS|\psi^{\rm hard}_{L=0}(0^+)\rangle|^2}{ |\langle 1S|\psi^{\rm hard}_{L=0}(0^+)\rangle|^2}=\frac{f^{\rm dir}(nS)\sigma^{\rm exp}(pp\to \Upsilon(nS)X)}{f^{\rm dir}(1S)\sigma^{\rm exp}(pp\to \Upsilon(1S)X)}\,.   
\end{equation}
one needs to estimate the fraction of direct production of the different $S-$wave states. 
 
This is far from trivial, as it requires combining data from different experiments performed with different collision systems ($p\overline p$ at Fermilab and $pp$ at the LHC) and covering different kinematic ranges. To our knowledge, no dedicated experimental analysis addressing this issue has been carried out so far. Nevertheless, by combining the results reported by LHCb~\cite{LHCb:2012qym,LHCb:2014ngh} and CDF~\cite{CDF:1999fhr}, one can derive the estimate
$f^{\rm dir}(1S)\approx f^{\rm dir}(2S)\approx 0.5$,
although it is affected by large systematic uncertainties.
Finally, consistently with our truncated feed-down matrix in Eq.~(\ref{eq:feed-down_matrix}) in which the contribution of the radiative decay $\chi_b(3P)\to \Upsilon(3S)\,\gamma$ is neglected, we have to set $f^{\rm dir}(3S)=1$.
Hence, from the experimental cross-sections in Eq.~(\ref{eq:nS-tot}), one gets
\begin{equation}
 \frac{ |\langle 2S|\psi(0^+)\rangle|^2}{ |\langle 1S|\psi(0^+)\rangle|^2}\,\lsim\, 0.4\,;\qquad  
 \frac{ |\langle 3S|\psi(0^+)\rangle|^2}{ |\langle 1S|\psi(0^+)\rangle|^2}\approx 0.3\,,
\end{equation}
although the result for the $3S/1S$ ratio is probably an overestimate, since it has been obtained by neglecting any contribution to $\Upsilon(3S)$ production from the decays of higher-mass states.
In Fig.~\ref{fig:overlap-ratio} we plot the above ratios as a function of the width $\sigma_r$ of the initial $Q\overline Q$ wave-function. {For the reference value $\sigma_r\approx0.04$~fm adopted in the numerical simulations presented below, the predicted ratios are consistent with the above estimates.}. Note that $\sigma_r$ is much smaller than any other length scale appearing in the Lindblad equation. This justifies using a Dirac delta at $r=0$ as initial condition, as was done in previous studies \cite{Brambilla:2022ynh}.

\subsection{The background medium}
\begin{table}[h]
\centering
\begin{tabular}{c|c|c|c|c}
\hline
Centrality & $s_0$ (fm$^{-3}$) & $T_0$ (MeV) & $\langle b\rangle$ (fm) & $\langle N_{\rm part}\rangle$ \\
\hline
$0-10\%$ & $271.06$ & 499 & 3.34 & 347.12 \\
$10-20\%$ & $233.36$ & 477 & 6.11 & 245.33 \\
$20-30\%$ & $194.04$ & 450 & 7.92 & 177.00\\
$30-40\%$ & 153.33 & 418 & 9.37 & 113.55\\
$40-50\%$ & 112.55 & 380 & 10.63 & 71.63\\
$50-60\%$ & 74.19 & 334 & 11.76 & 41.59\\
$60-70\%$ & 42.06 & 283 & 12.78 & 21.58\\
$70-80\%$ & 19.65 & 231 & 13.73 & 9.78\\
$80-90\%$ & 7.24 & 185 & 14.63 & 4.03\\
$90-100\%$ & 1.12 & 135 & 15.74 & 2.00\\
\hline
\end{tabular}
\caption{Fireball initial conditions for the centrality classes explored in our study}
\label{tab:Bjorken-Glauber-table}
\end{table}
As a simplified model for the environment we take a Quark-Gluon Plasma undergoing an unviscid 0+1D boost-invariant longitudinal expansion, \`a la Bjorken~\cite{Bjorken:1982qr}, for which -- due to the absence of dissipation -- the evolution of the entropy density obeys the equation, written in terms of the longitudinal proper time $\tau\equiv\sqrt{t^2-z^2}$,
\begin{equation}
    s\,\tau=s_0\,\tau_0\,.
\end{equation}
In the following we set $\tau_0=0.5$ fm/c. Concerning $s_0$, we take it from an average over the transverse plane of the initial entropy deposition predicted by the optical Glauber model employed in Ref.~\cite{Beraudo:2021ont}. The latter includes a dominant, $(1-a_h)=0.85$, soft contribution arising from the participant nucleons and a small, $a_h=0.15$, hard contribution from the binary nucleon-nucleon collisions. In performing an average over the transverse plane the initial entropy deposition is weighted by the local density of binary collisions, since initially the $Q\overline Q$ pairs are distributed according to $n_{\rm coll}(x,y)$. Thus one has
\begin{equation}
    s_0=\frac{\int dx\,dy\, s(x,y;\tau_0)n_{\rm coll}(x,y)}{\int dx\,dy\,n_{\rm coll}(x,y)}\,.
\end{equation}
Our estimates for $s_0$ in Pb-Pb collisions at $\sqrt{s_{\rm NN}}=5.02$~TeV for different centrality classes are reported in Table~\ref{tab:Bjorken-Glauber-table}. 

\subsection{In-medium evolution}
In the following, we assume that the initial spatial wave-function of the $Q\overline Q$ pair at $t\!=\!0^+$ is given by the Gaussian form in Eq.~(\ref{eq:initial-Gauss}). The pair then undergoes a deterministic evolution until $t=\tau_0$, when a thermalized QGP is formed and medium effects on the pair dynamics set in. In the color-singlet channel, this initial stage of the dynamics is assumed to be governed by the Cornell Hamiltonian in Eq.~(\ref{eq:Cornell-Hamilt}). By contrast, if the pair is produced in a color-octet state, its repulsive interaction is suppressed by a factor of $\mathcal{O}(1/N_c^2)$ with respect to the color-singlet channel; therefore, for the sake of simplicity, we let it evolve as a non-interacting system. Starting from $t\!=\!\tau_0$ -- in the following set to $\tau_0=0.5$~fm/c -- the subsequent in-medium stochastic dynamics of the pair is described using the Quantum Trajectories method illustrated in Sec.~\ref{sec:QTmethod}, until decoupling occurs at $t=\tau_{\rm FO}$, when the temperature reaches the value $T_{\rm FO}\!=\!155$~MeV. For each trajectory, the production probability of each bottomonium state is then evaluated according to the procedure described in Sec.~\ref{subsec:dir+feed}.
The assumption of a common quarkonium decoupling temperature in all centrality classes leads --  for a conformal plasma undergoing a Bjoken longitudinal expansion -- to the following estimate for the time at which the process occurs,
\begin{equation}
    \tau_{\rm FO}=\left(\frac{T_0}{T_{\rm FO}}\right)^3\,\tau_0\,,
\end{equation}
which has a strong dependence on the initial temperature $T_0$ and hence, according to Table~\ref{tab:Bjorken-Glauber-table}, on centrality. In the following, we will focus on quarkonium production around mid-rapidity, where $z/t\approx 0$; accordingly, we can set $t_0=\tau_0$ and $t_{\rm FO}=\tau_{\rm FO}$.

In our model, the main control parameter of the interaction of the pair with the medium is the dimensionless cutoff $\widetilde\Lambda\equiv \Lambda/m_D$ on the maximum linear momentum exchange during a quantum jump. In our numerical simulations different scenarios are explored: $\widetilde\Lambda\!\to\!\infty$, corresponding to the short distance behavior $\Gamma_-(\hat r)\!\sim\! \hat r^2\,\ln(1/\hat r)$ of the parity-flipping width operator derived in Eq.~(\ref{eq:HTLnear0}); $\widetilde\Lambda = 17.43$, corresponding to the momentum broadening coefficient $\kappa/T^3\approx 5$ suggested by the most recent lattice-QCD calculations~\cite{Altenkort:2023oms}; $\widetilde\Lambda = 2.60$, corresponding to $\kappa/T^3\approx 2$, close to the value employed in Ref.~\cite{Brambilla:2020qwo}.  

Being interested in the production of $\Upsilon(nS)$ states, we start by considering as an initial condition a color-singlet $S$-wave pair. Then, for each scenario (coupling with the medium, centrality class, initial rms radius) -- starting from $t=\tau_0$ -- tens of thousands of independent quantum trajectories are generated. However, as discussed in Secs.~\ref{subsec:dir+feed} and~\ref{subsec:initial}, a significant fraction of the experimentally observed $\Upsilon$ yield originates from the feed-down decays of excited states. Furthermore, our system, the $Q\overline Q$ pair, can exchange color with its surrounding environment, the QGP. Hence, even a pair initially produced in a color-octet state can, in principle, evolve into a bound bottomonium state at freeze-out.
Therefore, in the final part of this section, we extend our analysis to different initial color configurations ($c=s,o$) and orbital angular momenta ($L=0,1$) for the pair, weighting the contribution of each initial condition with the probability $p_{c,L}$, consistently with Eq.~(\ref{eq:init-dens-matrix}).
We can eventually address the evaluation of the nuclear modification factor for a generic bottomonium state, $i$. Properly accounting for feed-down contributions from excited states and for the different initial conditions, we obtain
\begin{equation}
R_{AA}^i=\frac{[(\mathds{I}-\widetilde\Gamma)^{-1}]_{ii'}\langle P_{i'}^{\rm dir}(t_{\rm FO})\rangle_{\rm MC}}{[(\mathds{I}-\widetilde\Gamma)^{-1}]_{ii'}\,P_{i'}^{\rm dir}|_{\rm pp}}\,.\label{eq:RAA-def}
\end{equation}
In the above equation, the Monte Carlo average of the direct production probability is defined as
\begin{equation}
\langle P_{i'}^{\rm dir}(t_{\rm FO})\rangle_{\rm MC}\equiv\sum_{c,\ell}p_{c,\ell}\langle P_{i'}^{\rm dir}(t_{\rm FO})\rangle_{\rm MC}^{(c,\ell)}\,,
\end{equation}
where, on the RHS, the average runs over all Monte Carlo trajectories initiated by a $b\overline b$ pair produced at time $t=0^+$ with color $c$ and orbital angular momentum $\ell$, and -- for each trajectory -- $P_{i'}^{\rm dir}(t_{\rm FO})$ is defined in Eq.~(\ref{eq:overlap-FO}).
Concerning the direct production probability in proton-proton collisions appearing in the denominator of Eq.~\eqref{eq:RAA-def}, consistently with Eq.~(\ref{eq:no-medium}) and the leading order NRQCD approximation, one has
\begin{equation}
P_{i'}^{\rm dir}\big|_{\rm pp}=\sum_{c,\ell} p_{c,\ell}\,
\left|\langle i'|\psi_{c,\ell}^{\rm hard}(0^+)\rangle\right|^2=p_{s,L'}\,\left|\langle i'|\psi_{s,L'}^{\rm hard}(0^+)\rangle\right|^2\,,\label{eq:pp-bench}
\end{equation}
where only color-singlet initial states with orbital angular momentum $L'$ matching that of the state $|i'\rangle$ contribute to the sum. 
Eqs.~\eqref{eq:RAA-def} and~\eqref{eq:pp-bench} ensure that the nuclear modification factor approaches unity in the most peripheral collisions.

As anticipated, we start our simulations by taking a $b\overline b$ pair in an $S$-wave state as an initial condition. The width $\sigma_r$ of its Gaussian wave packet in Eq.~\eqref{eq:initial-Gauss} is fixed
such that the corresponding root-mean-square radius, $r_{\rm rms}\equiv\sqrt{\langle r^2\rangle}$, is equal to $0.07$~fm.
We then vary $\sigma_r$ by $\pm 50\%$ to assess the sensitivity of the final results to the initial width of the pair, which inevitably represents a source of systematic uncertainty. We do not explore narrower wave packets because their very rapid broadening, driven by the uncertainty principle, would require a prohibitively large spatial box to simulate their evolution while avoiding reflection effects at the boundaries. This would result in a substantial waste of computational resources to study pairs with a negligible probability of evolving into a bound bottomonium state and which, in any case, lie in a kinematic regime outside the range of applicability of our effective description.
\begin{figure}[!ht]
\begin{center}
\includegraphics[width=0.48\textwidth]
{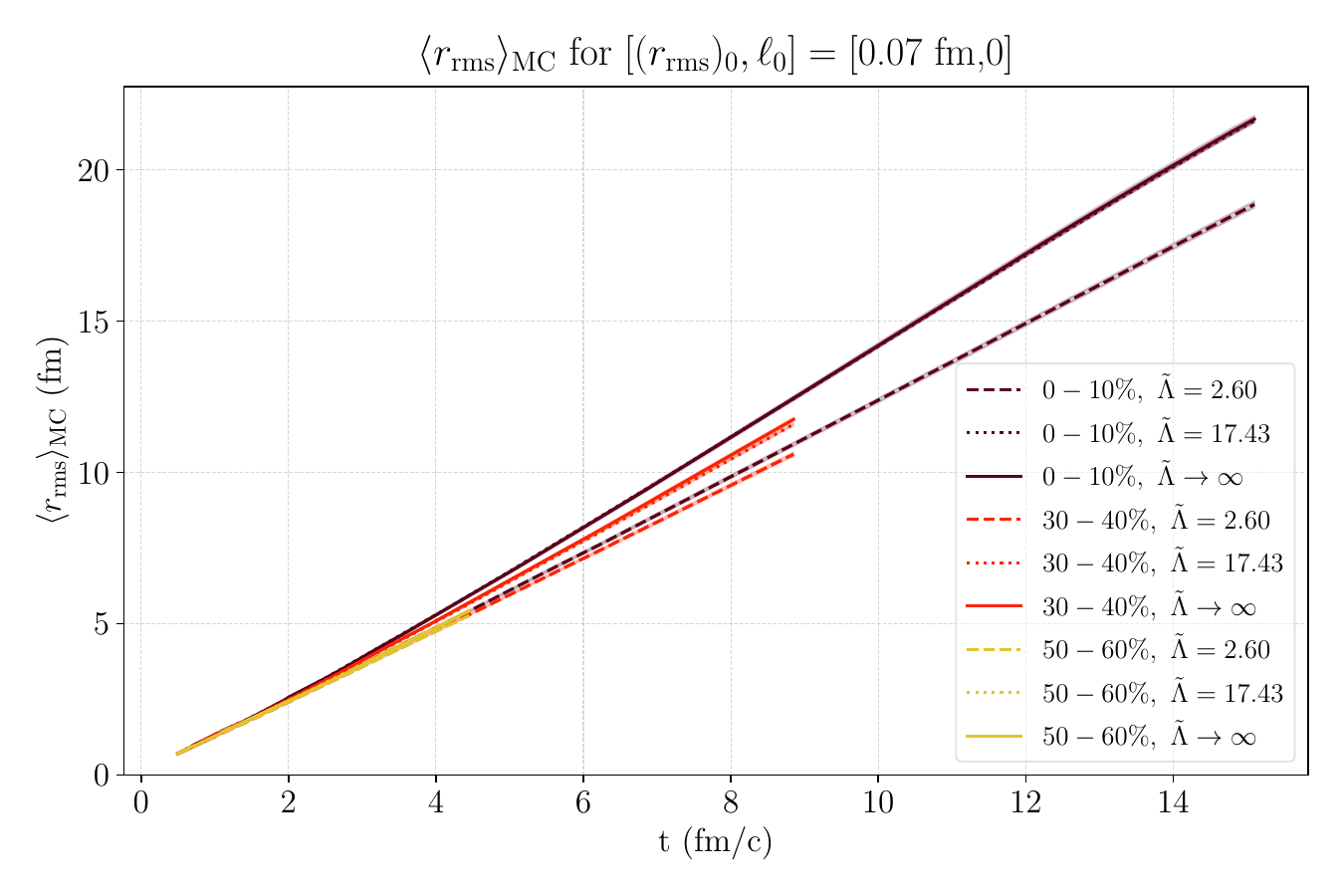}
\includegraphics[width=0.48\textwidth]
{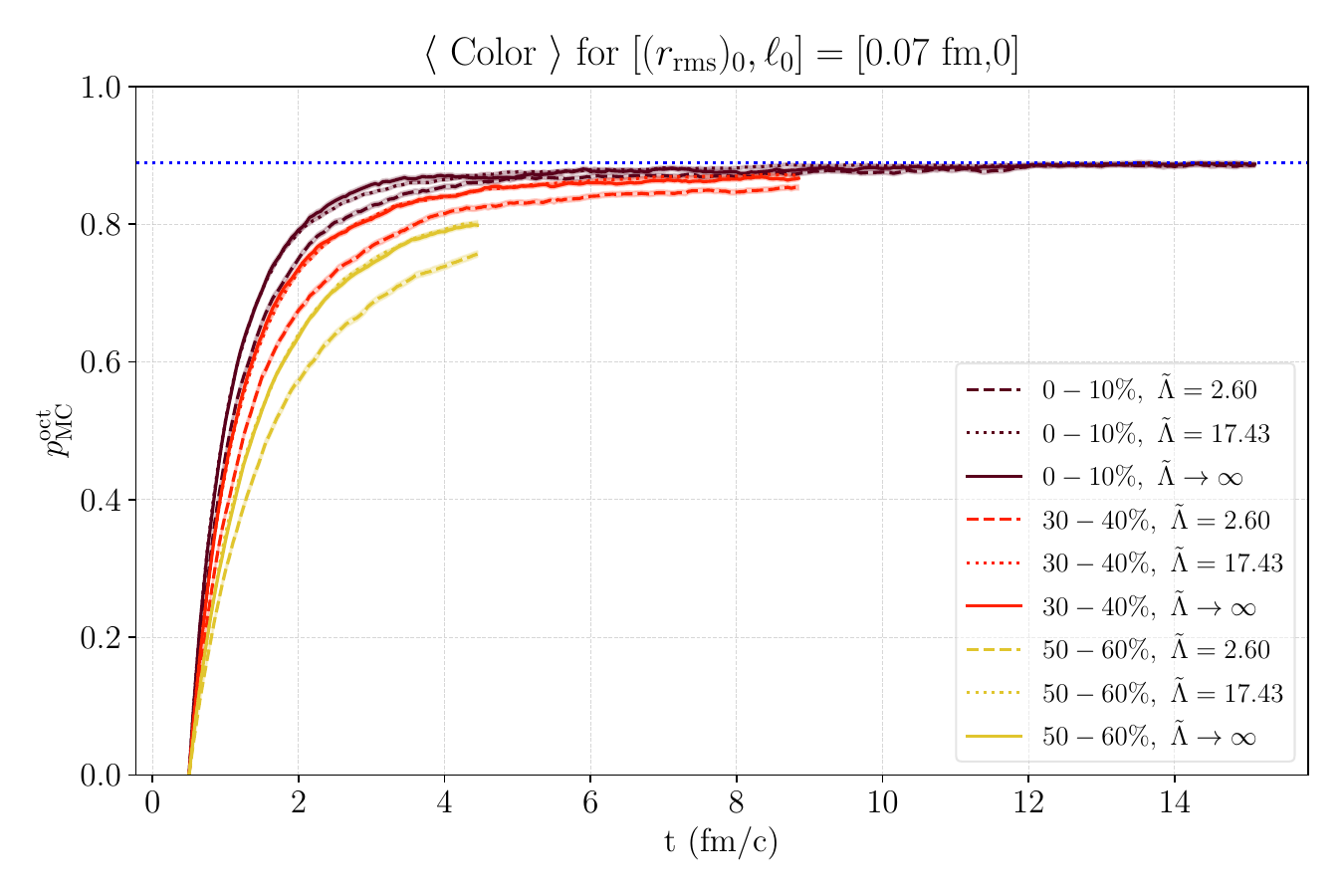}
\end{center}
\caption{Evolution of the root-mean-square radius (left panel) and the octet occupation probability (right panel) for a $b\overline b$ pair in Pb--Pb collisions starting from an initially color-singlet $S$-wave state  with $(r_{\rm rms})_0=0.07$~fm . Different colors correspond to different centrality classes, from central (0--10\%) to peripheral (50--60\%) collisions. Results obtained with different values of the dimensionless UV cutoff -- $\widetilde\Lambda=2.60$, $\widetilde\Lambda=17.43$ and $\widetilde\Lambda\to\infty$ -- are compared.
One can see that the octet occupation probability approaches the equilibrium value $p_{\rm eq}^{\rm oct}=8/9$, corresponding to the maximum-entropy state.}\label{fig:r2-and-po}
\end{figure}
We start by considering the evolution of two simple quantities, the root-mean-square radius, $r_{\rm rms}$, and the octet occupation probability, displaying their Monte Carlo averages over our statistical ensemble of independent quantum trajectories at each time step. Our results for different centrality classes (0--10\%, 30--40\% and 50--60\%) and values of the UV cutoff $\wLambda$ (2.60, 17.43 and $\infty$) are displayed in the left and right panels of Fig.~\ref{fig:r2-and-po}, respectively.
More central collisions correspond to a higher initial temperature, $T_0$, of the fireball and, consequently, to a higher rate of quantum jumps and a stronger screening of the $Q\overline Q$ interaction, which is attractive in the initial color-singlet channel. This leads to a faster spatial broadening of the pair (left panel) and to an increase in the octet occupation probability (right panel). In the most central collisions -- where the in-medium propagation lasts long enough -- the latter has time to saturate at its equilibrium value, $p_{\rm eq}^{\rm oct}=8/9$, corresponding to maximal color entropy\footnote{
This is consistent with the approximation $T\gg\Delta E$ adopted in the derivation of our framework, whereby the energy differences between states connected by a quantum jump are assumed to be negligible compared with the temperature.}.
The UV cutoff $\wLambda$ strongly affects the width operators associated with single and correlated color charges in the plasma, as can be seen, for instance, from Eqs.~\eqref{eq:Gamma-single-cutoff},~\eqref{eq:Gammas-dip}, and~\eqref{eq:Gammao-dip}. The faster spatial broadening of the $b\overline b$ pairs and the increase in their octet occupation probability observed for larger values of $\wLambda$ by comparing dashed, dotted and continuous curves can be attributed to the correspondingly higher rate of quantum jumps. As one can see, the choice $\wLambda=17.43$ leads to results very close to
to those obtained in the infinite-cutoff limit.

\begin{figure}[!ht]
\begin{center}
\includegraphics[width=0.48\textwidth]{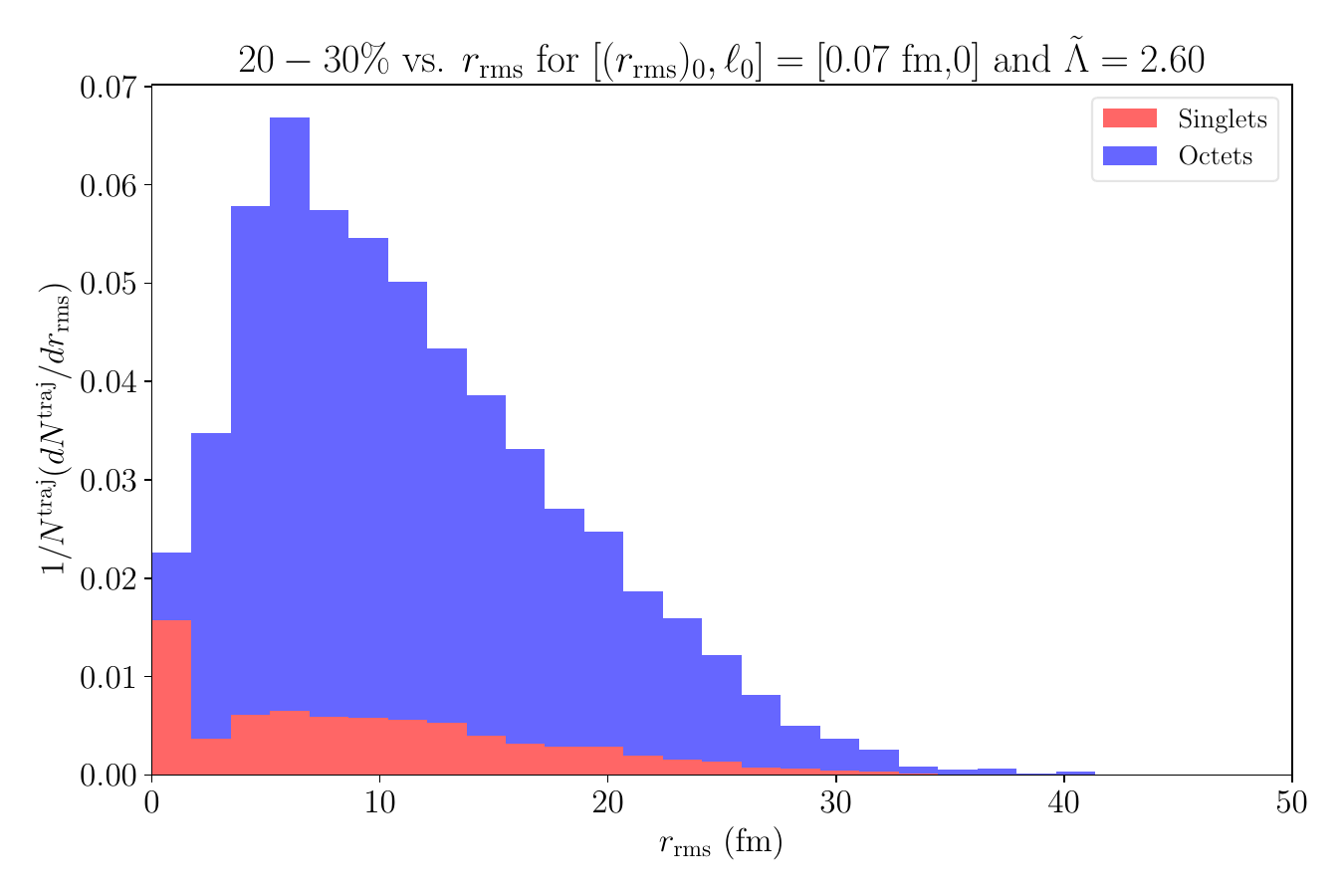}
\includegraphics[width=0.48\textwidth]{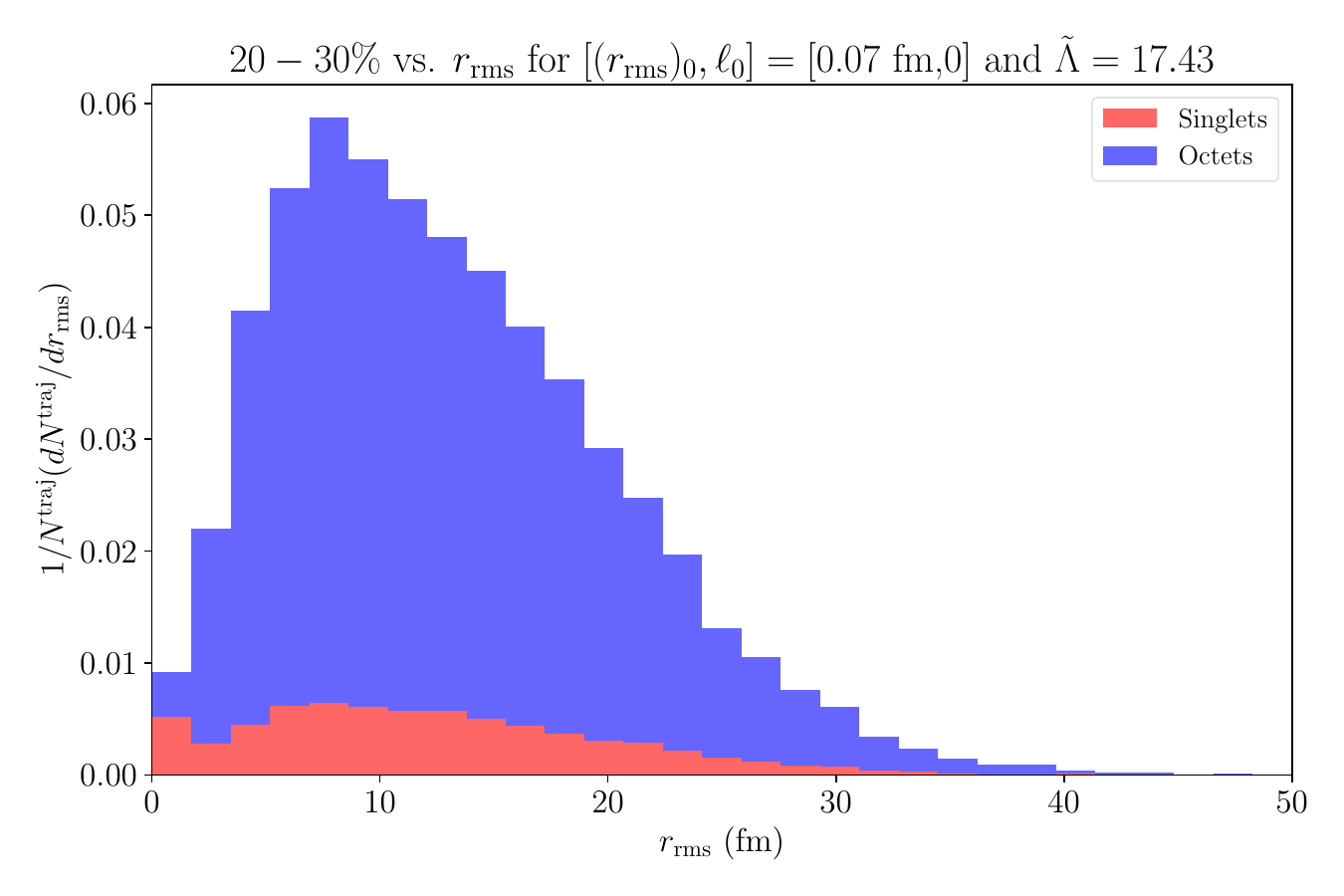}
\end{center}
\caption{Root-mean-square radius distribution at freeze-out of a $b\overline{b}$ pair in semi-central (20--30\% centrality class) Pb--Pb collisions, starting from a color-singlet $S$-wave initial condition with $(r_{\rm rms})_0=0.07$~fm. Results with two different choices of the dimensionless UV cutoff,  $\wLambda=2.60$ (left panel) and $\wLambda=17.43$ (right panel), are compared. The separate contributions from quantum trajectories corresponding to a final color-singlet and color-octet state are displayed in different colors, red (singlet) and blue (octet). Pairs with the smallest rms radii are predominantly in a color-singlet state. A larger value of $\wLambda$, due to the corresponding higher rate of quantum transitions, leads to a broader $r_{\rm rms}$-distribution and to a reduced probability of finding a narrow color-singlet $b\overline b$ pair in the final state.}\label{fig:r_rms-distr}
\end{figure}
In Fig.~\ref{fig:r_rms-distr} we take a closer look at the in-medium spatial broadening of the $b\overline b$ pairs by displaying not the mere Monte Carlo average of the root-mean-square radius, but its full statistical distribution at freeze-out. The results shown in Fig.~\ref{fig:r_rms-distr} refer to semi-central Pb--Pb collisions (20--30\% centrality class) for two different values of the UV cutoff, $\wLambda=2.60$ (left panel) and $\wLambda=17.43$ (right panel). Each quantum trajectory contributes one entry to the histogram bin corresponding to the root-mean-square radius of its wave-function at freeze-out. The different colors indicate the separate contributions from color-singlet (red) and color-octet (blue) states at freeze-out.
As one can see, the $r_{\rm rms}$ distribution extends up to very large radii, with most of the wave-functions undergoing substantial spatial broadening. This effect is more pronounced for the larger UV cutoff (right panel), owing to the higher rate of quantum jumps mediated by hard momentum exchanges. In both panels, the color-singlet contibution to the distribution exhibits a peak in the lowest $r_{\rm rms}$ bin. The trajectories populating this bin correspond to those pairs that have managed to remain in a color-singlet configuration for all, or almost all, of the time spent traversing the fireball. In this channel, the attractive $Q\overline Q$ interaction keeps the pairs well localized in space. As one can see, the contribution of these small-size pairs to the $r_{\rm rms}$ distribution is larger for the smaller UV cutoff, corresponding to a lower rate of singlet-to-octet quantum transitions.

\begin{figure}[!ht]
\begin{center}
\includegraphics[width=0.48\textwidth]{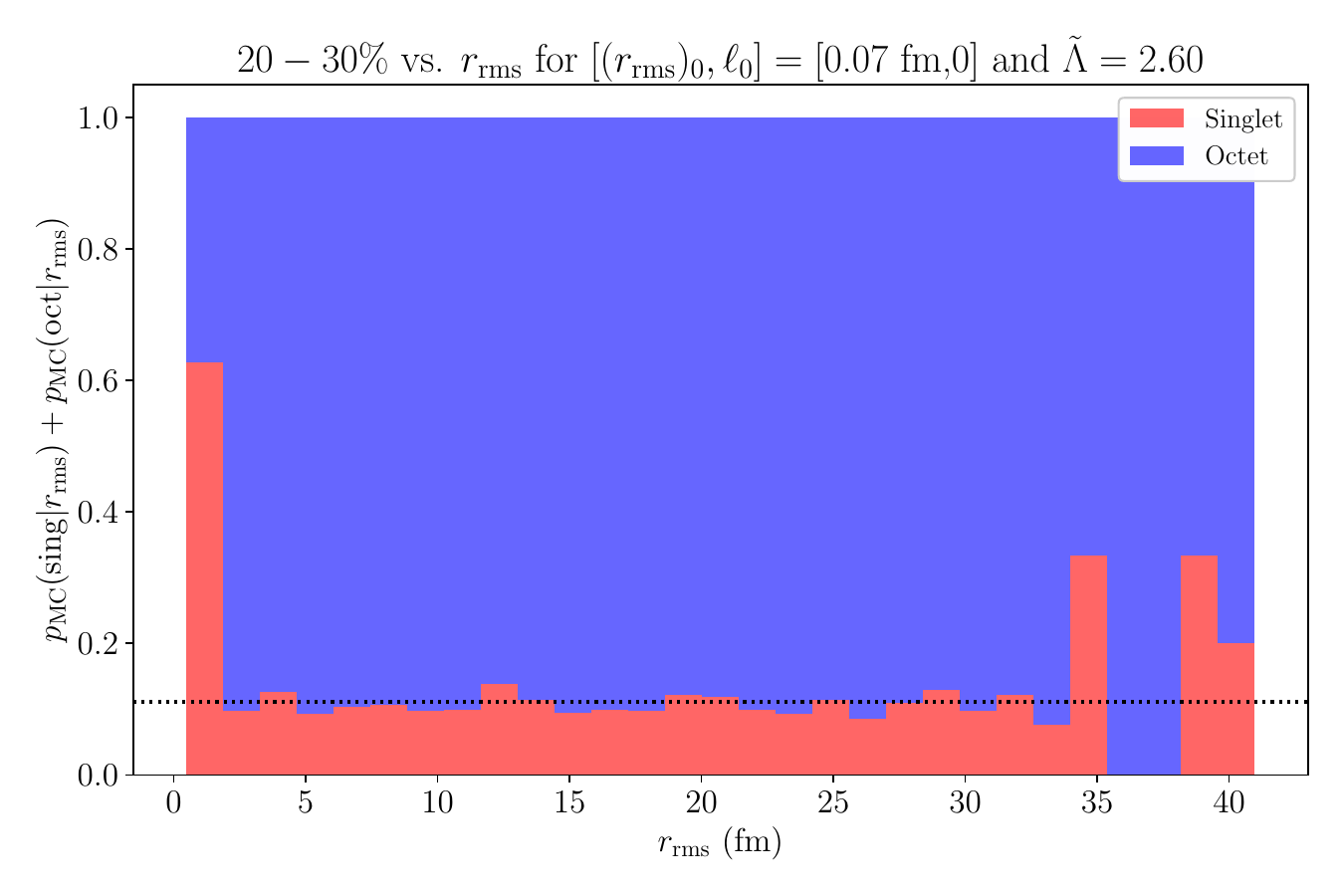} \includegraphics[width=0.48\textwidth]{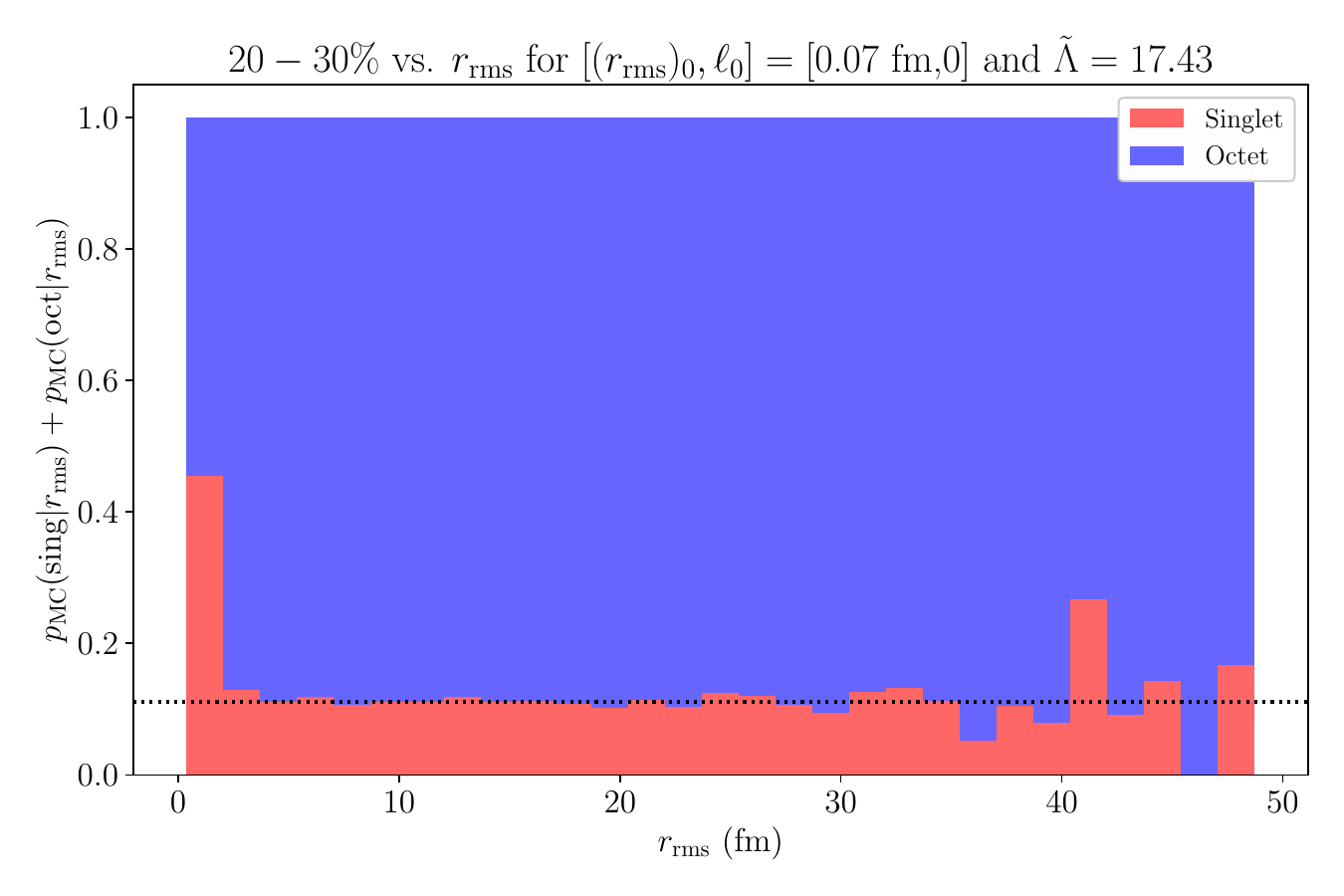}
\end{center}
\caption{Conditional color-singlet (red) and color-octet (blue) probabilities, $p_{\rm MC}(\rm{sing}|r_{\rm rms})$ and $p_{\rm MC}(\rm{oct}|r_{\rm rms})$, at freeze-out in the different $r_{\rm rms}$-bins. Results refer to semi-central (20--30\% centrality class) Pb--Pb collisions, with the same initial condition for the $b\overline b$ pair as in Fig.~\ref{fig:r_rms-distr}, for $\wLambda=2.60$ (left panel) and $\wLambda=17.43$ (right panel). The dotted horizontal line indicates the equilibrium value $p_{\rm eq}^{\rm sing}=1/9$. }
\label{fig:color-vs-r2_hyst}
\end{figure}
In Fig.~\ref{fig:color-vs-r2_hyst}, corresponding to the same centrality class and initial condition as Fig.~\ref{fig:r_rms-distr}, we take a closer look at the process of color randomization. To this end, in the two panels, corresponding to the UV cutoffs $\wLambda=2.60$ (left) and $\wLambda=17.43$ (right), we display, for each $r_{\rm rms}$ bin, the conditional color-singlet (red bars) and color-octet (blue bars) probabilities,
$p_{\rm MC}(\rm{sing}|r_{\rm rms})$ and $p_{\rm MC}(\rm{oct}|r_{\rm rms})$. As one can see, for both values of $\wLambda$, the lowest $r_{\rm rms}$ bin is characterized by a dominant contribution from color-singlet states.
In all other bins, modulo statistical fluctuations, the color appears to be almost completely randomized.

\begin{figure}[!ht]
\begin{center}
\includegraphics[width=0.48\textwidth]{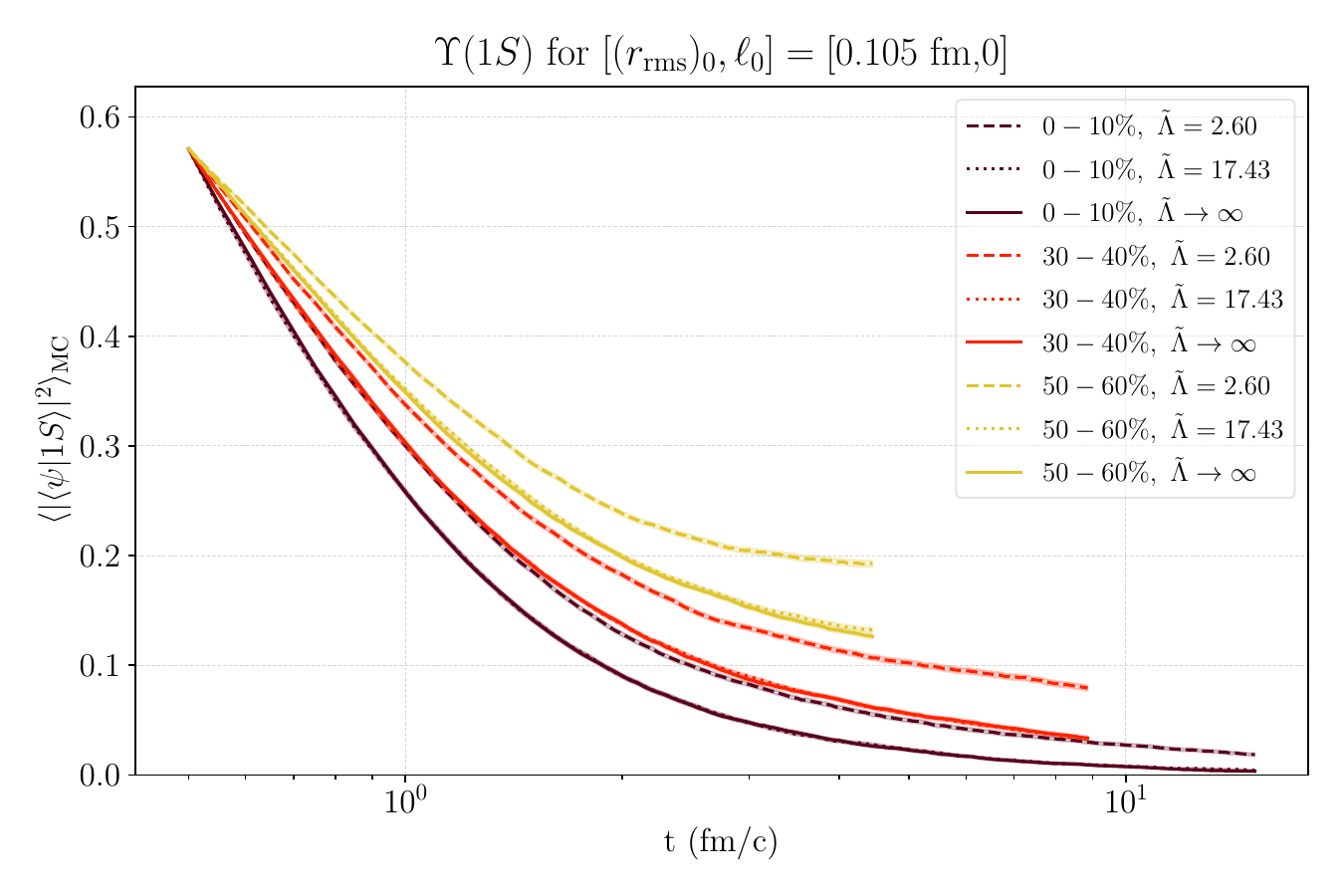} 
\includegraphics[width=0.48\textwidth]{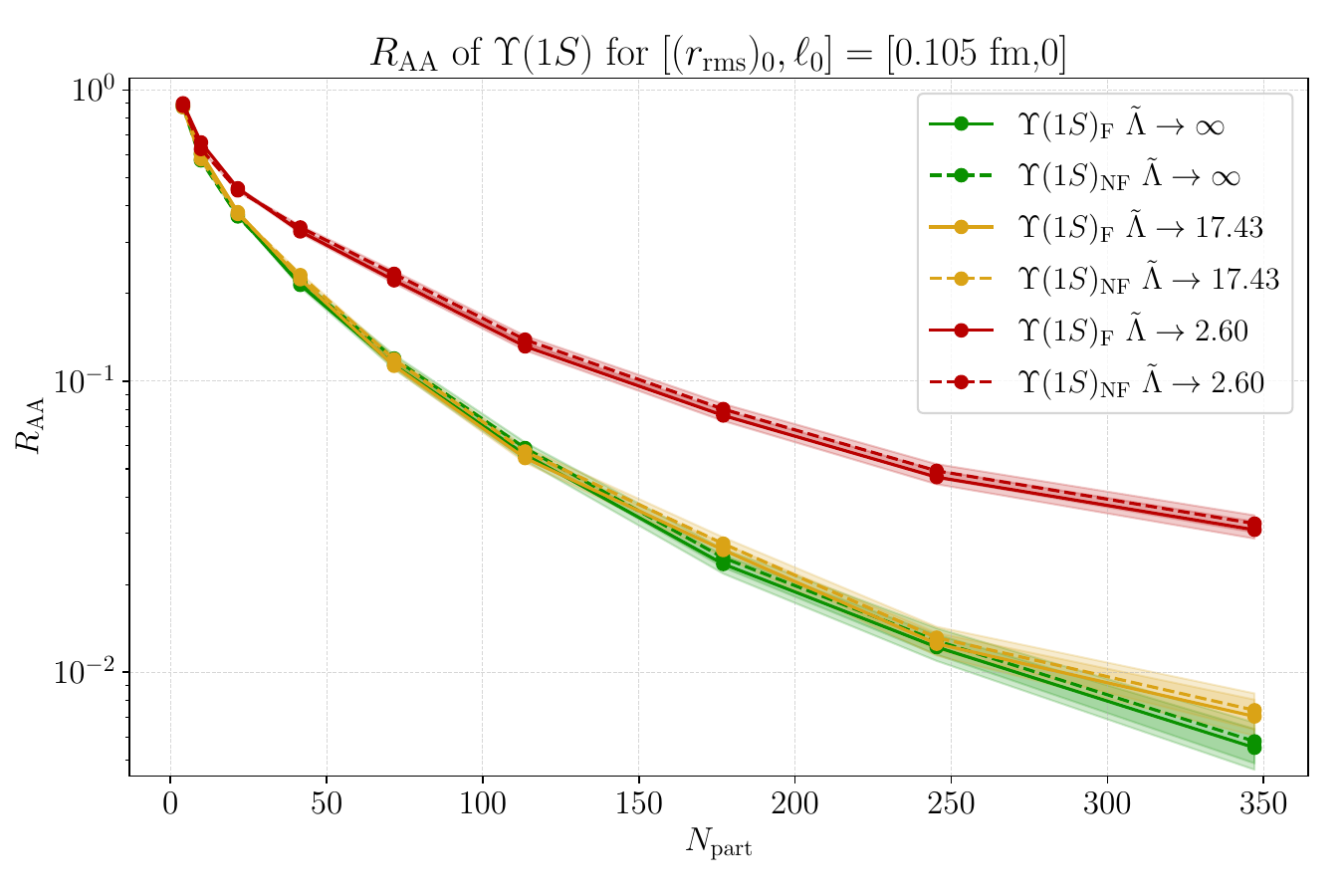}   
\end{center}
\begin{center}
\includegraphics[width=0.48\textwidth]{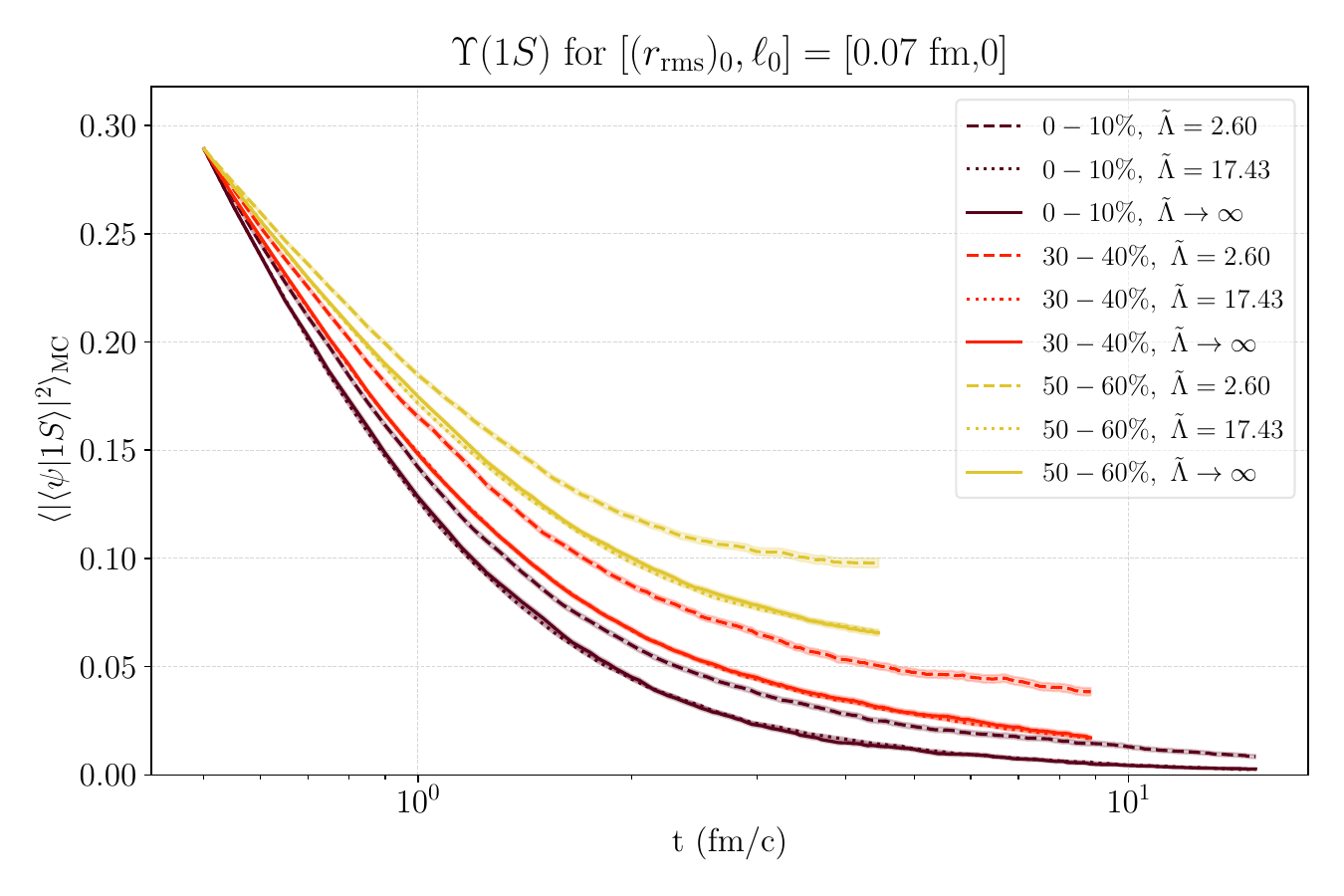} 
\includegraphics[width=0.48\textwidth]{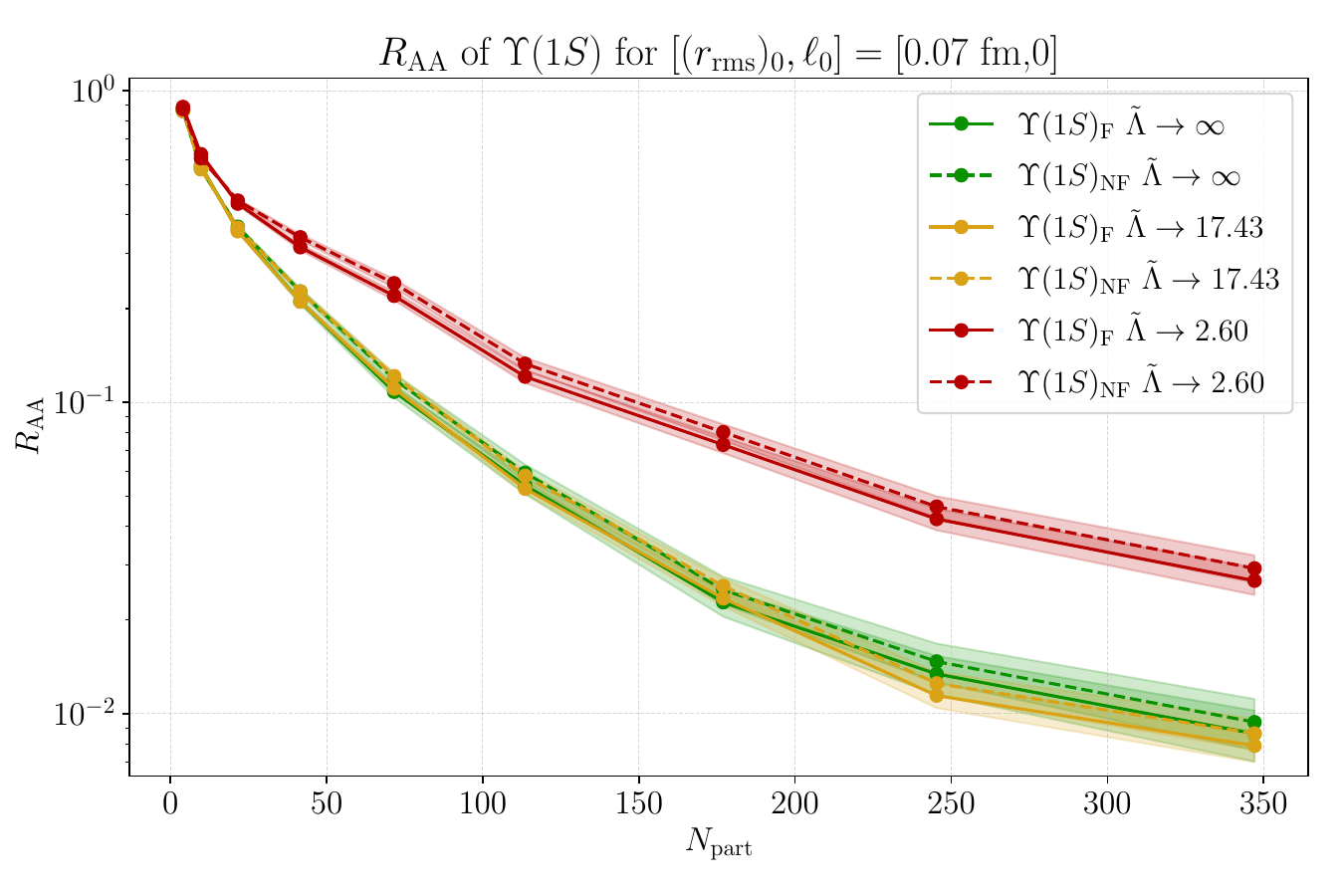}   
\end{center}
\begin{center}
\includegraphics[width=0.48\textwidth]{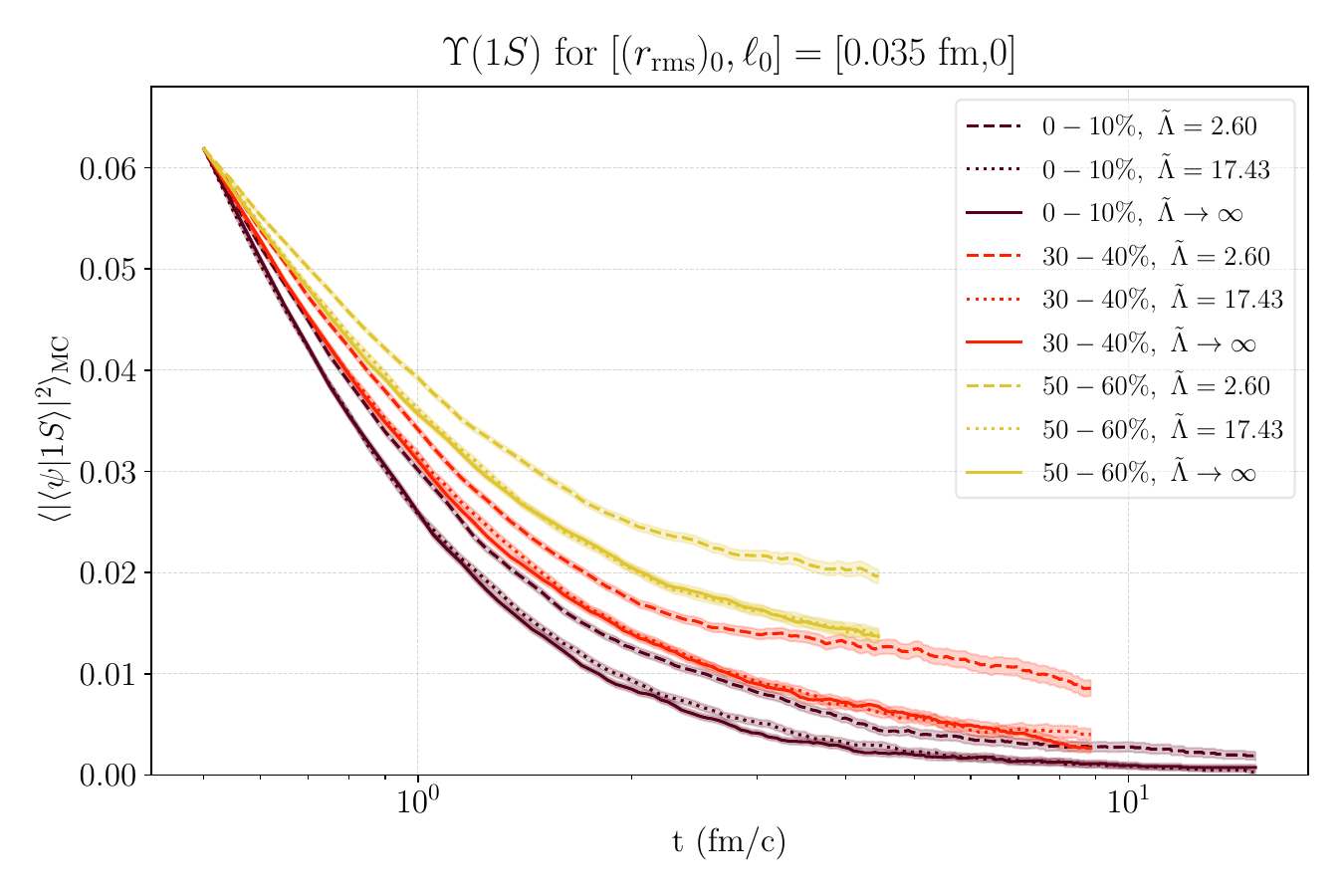} 
\includegraphics[width=0.48\textwidth]{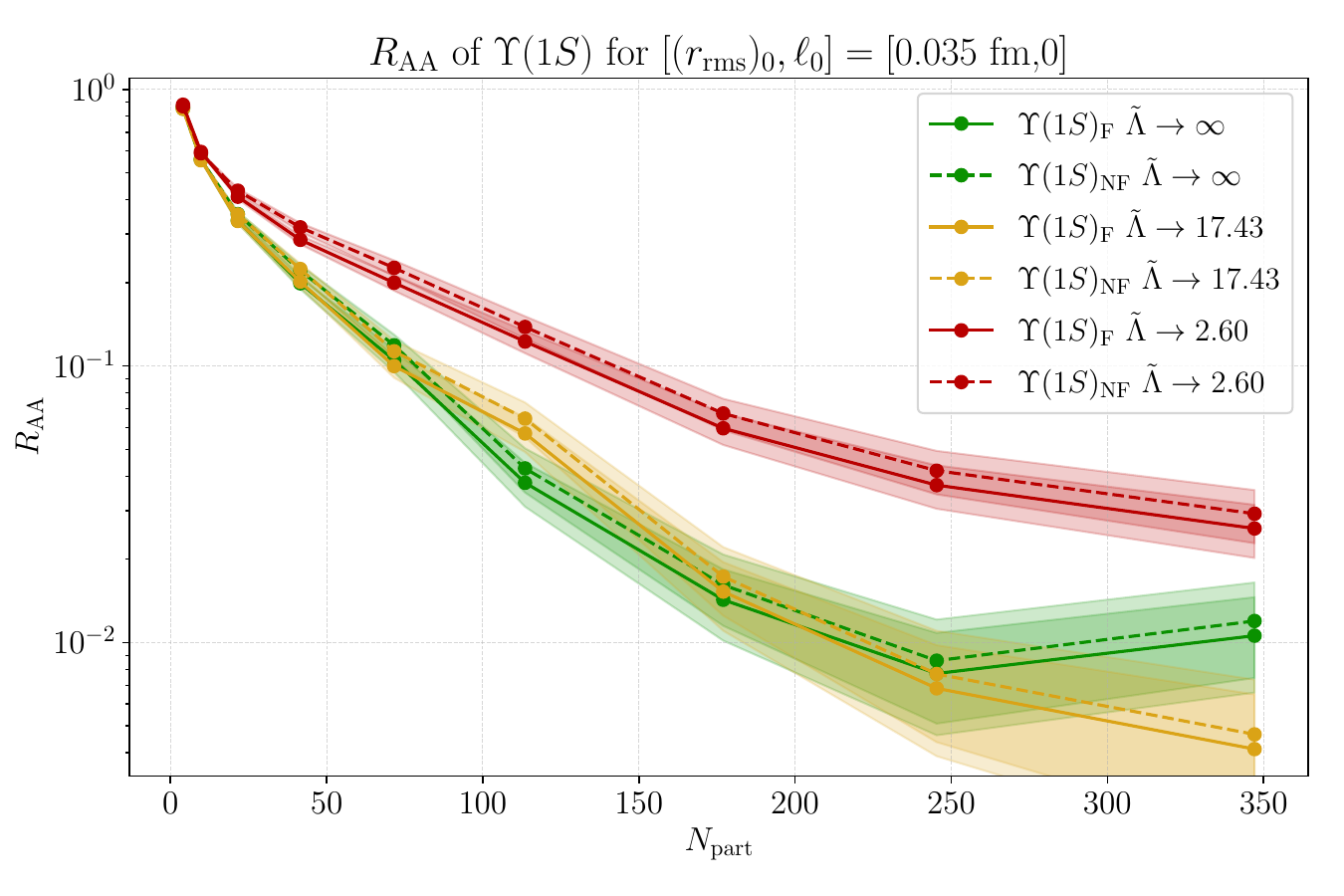}    
\end{center}
\caption{Left panels: 
MC-averaged squared overlap, $\langle|\langle 1S|\psi\rangle|^2\rangle_{\rm MC}$, between the normalized in-medium $b\overline b$ wave-function and the $|1S\rangle$ eigenstate of the in-vacuum Cornell Hamiltonian. Its temporal evolution until the freeze-out temperature $T_{\rm FO}$  is shown for different centrality classes and different choices of the UV cutoff $\wLambda$.
Right panel: nuclear modification factor for $\Upsilon(1S)$ production in Pb--Pb collisions plotted as a function of the number of participant nucleons.
Results corresponding to different values of the UV cutoff $\wLambda$, with (F, continuous curves) and without (NF, dashed curves) inclusion of the decay of higher-mass states, are displayed in different colors.
In all figures, the same color-singlet $S$-wave initial condition as in Fig.~\ref{fig:r2-and-po} is employed; different rows correspond to different values of the initial $b\overline b$ wave-function width, $\sigma_r$.}\label{fig:1S-sq-over}
\end{figure}
We now move a step forward toward phenomenology. Accordingly, starting from the same $S$-wave initial condition employed so far, in Fig.~\ref{fig:1S-sq-over} we address $\Upsilon(1S)$ production. We first consider, in the left panels, the evolution up to freeze-out of the MC-averaged squared overlap, $\langle|\langle 1S|\psi\rangle|^2\rangle_{\rm MC}$, between the in-medium $b\overline b$ wave-function (properly normalized to unity) and the $|1S\rangle$ eigenstate of the in-vacuum Cornell Hamiltonian. Results for different centrality classes and values of the UV cutoff $\wLambda$ are compared.
Regarding the initial width of the Gaussian wave packet, the different rows in the figure assess the sensitivity of our numerical results to this parameter, which is varied over the range $(r_{\rm rms})_0 = (0.07 \pm 0.035)$~fm. 
As one can see, the central value $(r_{\rm rms})_0=0.07$~fm employed in our simulations results in a relatively strong initial overlap, $|\langle 1S|\psi(t_0)\rangle|^2\approx 0.3$, larger than suggested by bottomonium measurements in proton-proton collisions. For this reason, to assess the possible systematic uncertainties in our results, we also explore a smaller value of the initial width. As discussed at the beginning of this section, however, this comes at the cost of doubling the size of the spatial box used in the numerical simulations.

At each time step shown in the figure, going from more peripheral to more central collisions, the higher temperature leads to stronger screening of the $Q\overline Q$ interaction and to a higher rate of quantum jumps. Both mechanisms contribute to the quenching of the overlap, through the spatial broadening of the $b\overline b$ pair and its more frequent transitions to color-octet states. A similar enhancement of the transition rate, and hence a quenching of the overlap, is also obtained by increasing the value of $\wLambda$, as can be seen by comparing the dashed ($\wLambda=2.60$), dotted ($\wLambda=17.43$), and continuous ($\wLambda\to\infty$) lines.

In the right panel, we display the corresponding results for the nuclear modification factor, $R_{AA}$, of $\Upsilon(1S)$ production, plotted as a function of the number of participant nucleons.
We find that, starting from a color-singlet $S$-wave Gaussian wave packet, all choices of its initial width lead to a strong suppression of $\Upsilon(1S)$ production, significantly stronger than that observed experimentally.
This may be due to the form of the real part of the potential employed in the calculation, which lacks any remnant of the string interaction, as well as to the purely longitudinal expansion of the fireball, which neglects transverse expansion and consequently leads to a slower cooling of the medium.
{Moreover, assuming a common initial temperature for the medium, averaged over the entire transverse plane, may fail to properly capture the interplay between quark–antiquark pairs produced in the core and in the corona regions of the fireball.} We also observe that including the feed-down contribution from strong and radiative decays does not significantly affect the result.
As already observed for the mean-squared radius of the pair and the octet occupation probability, also the suppression of the $\Upsilon(1S)$ ground state is found to be comparable for the two UV cutoff choices, $\wLambda=17.43$ and $\wLambda\to\infty$.
On the other hand, $\wLambda=2.60$ leads to a milder suppression of $\Upsilon(1S)$ production,
the latter, however, still being stronger than that observed in the experimental data.

\begin{figure}[!ht]
\begin{center}
\includegraphics[width=0.48\textwidth]{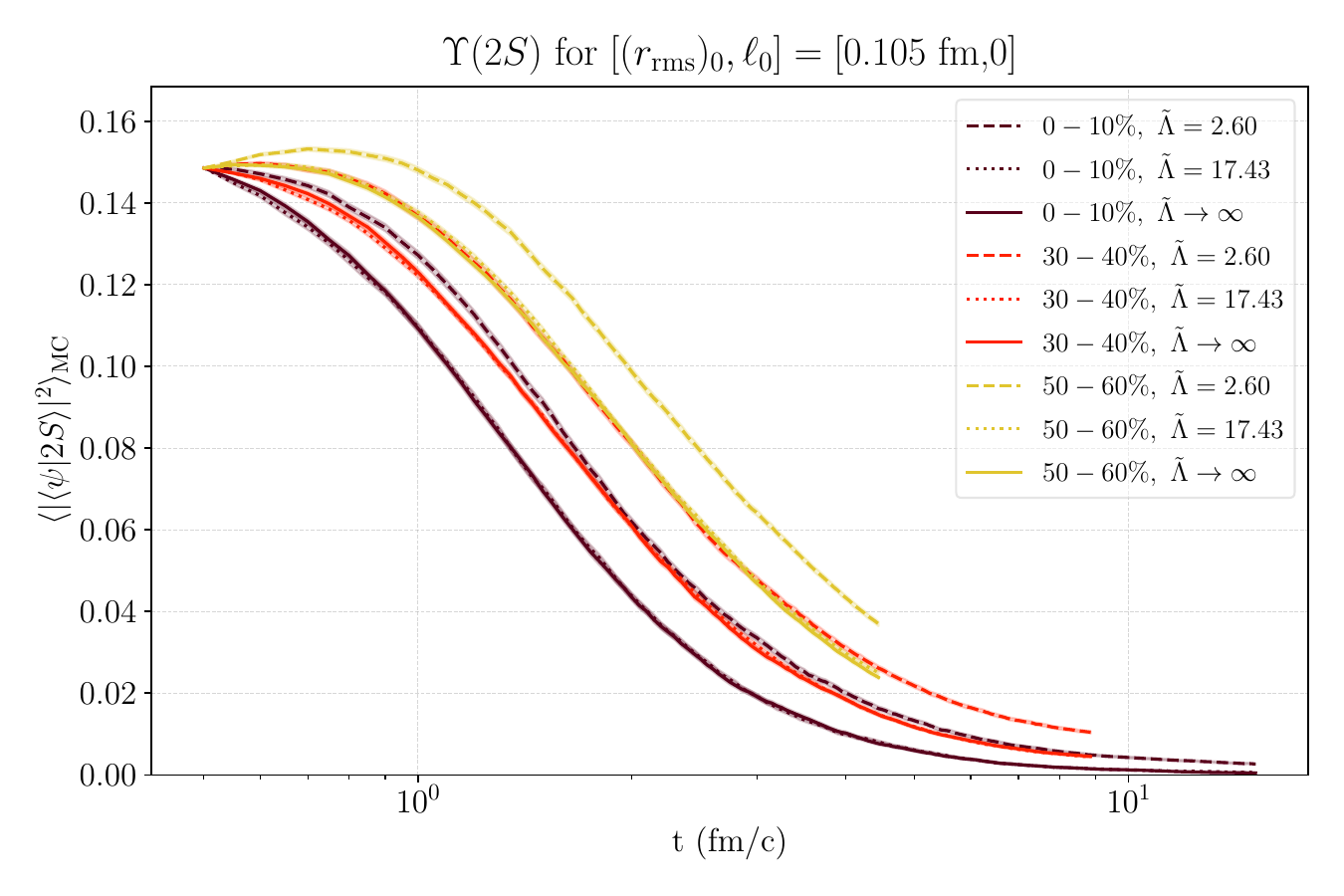} 
\includegraphics[width=0.48\textwidth]{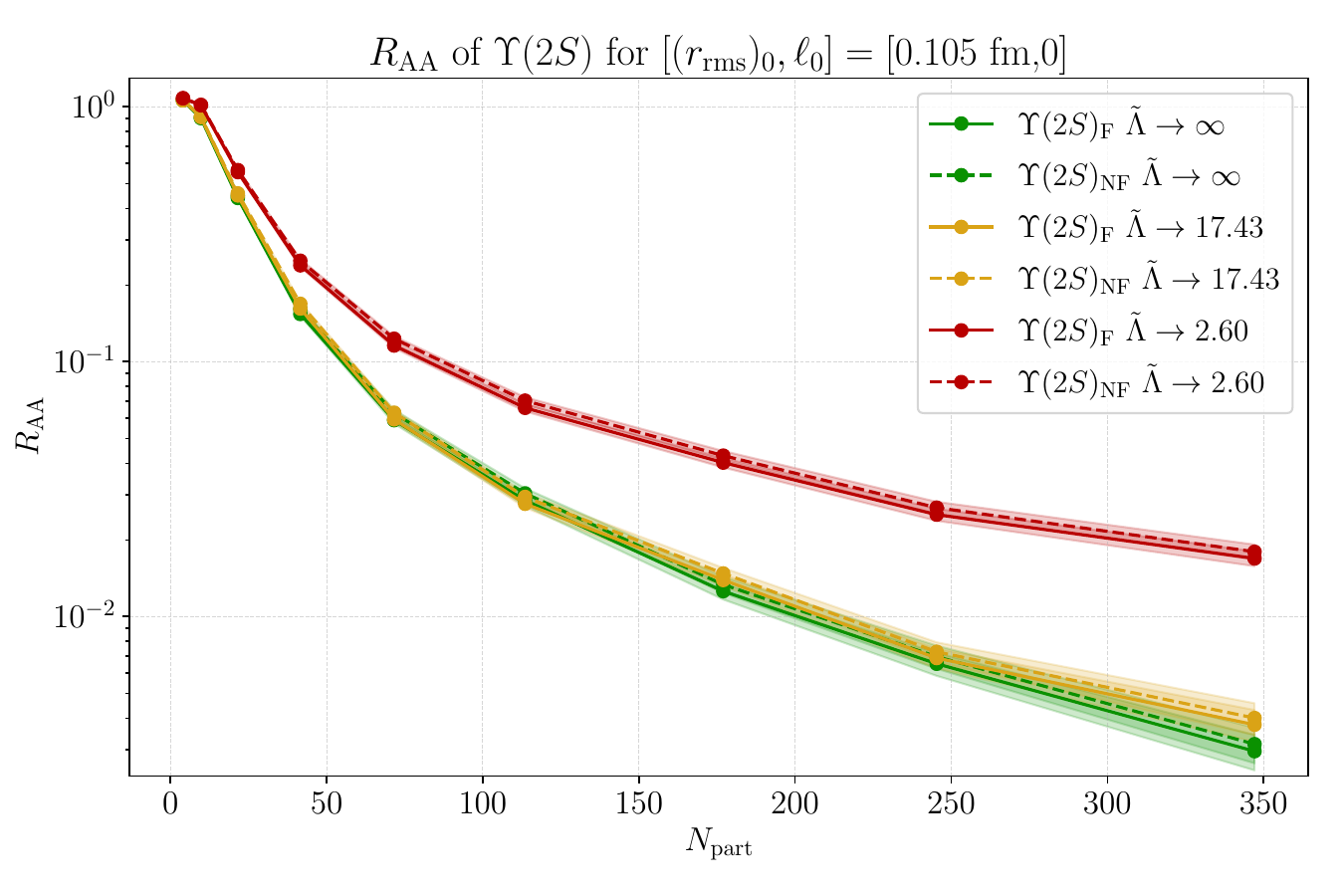}   
\end{center}
\begin{center}
\includegraphics[width=0.48\textwidth]{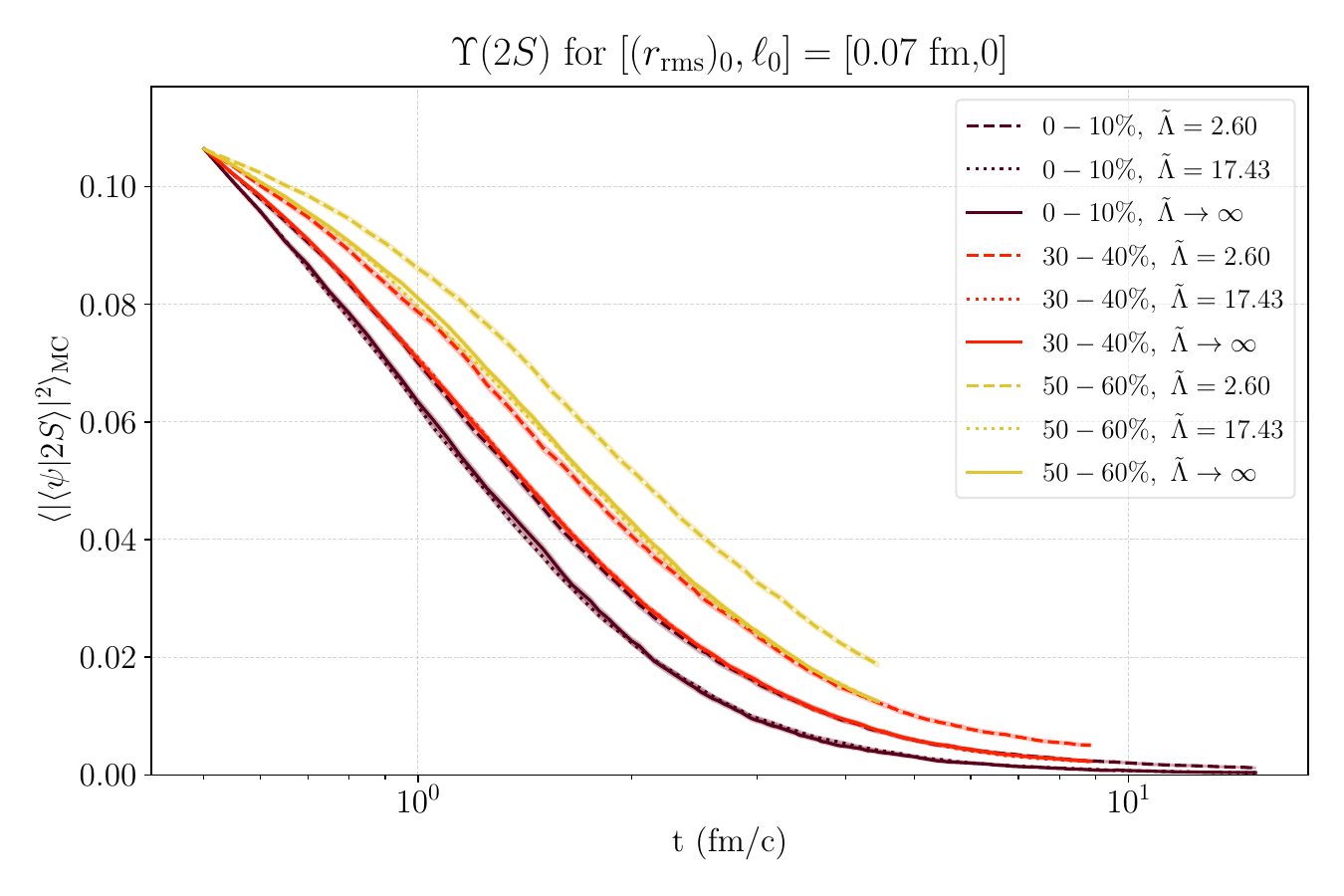} 
\includegraphics[width=0.48\textwidth]{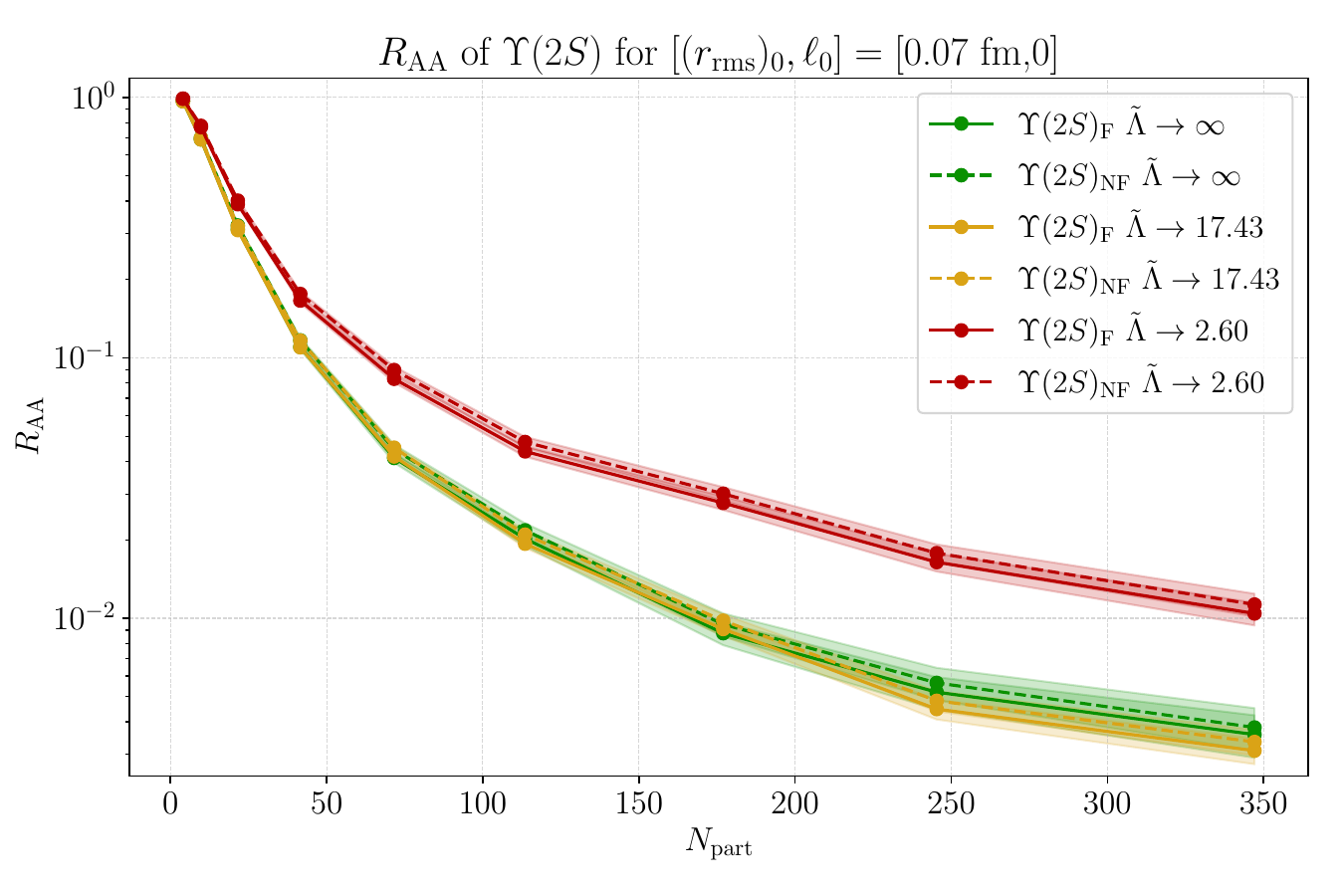}   
\end{center}
\begin{center}
\includegraphics[width=0.48\textwidth]{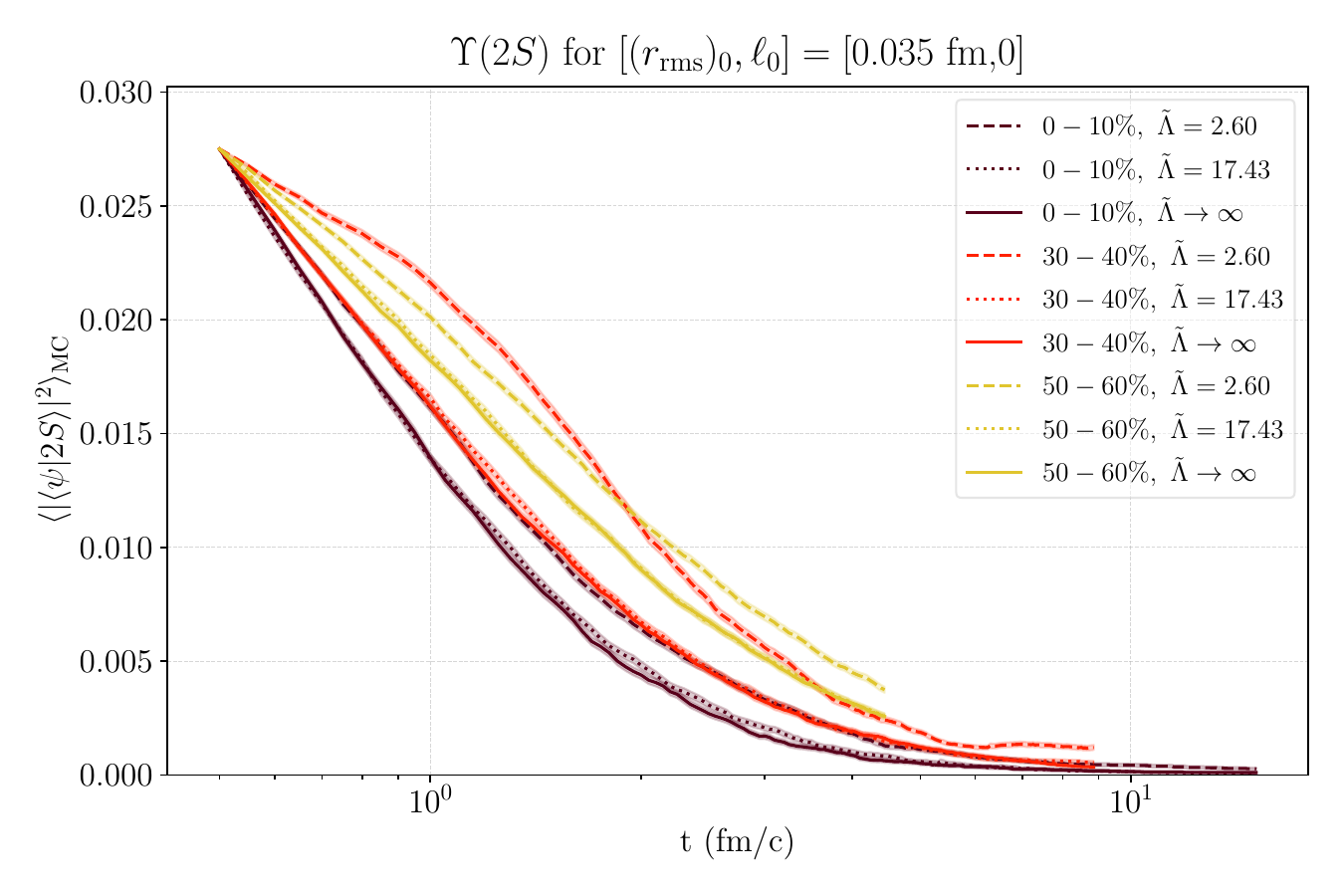} 
\includegraphics[width=0.48\textwidth]{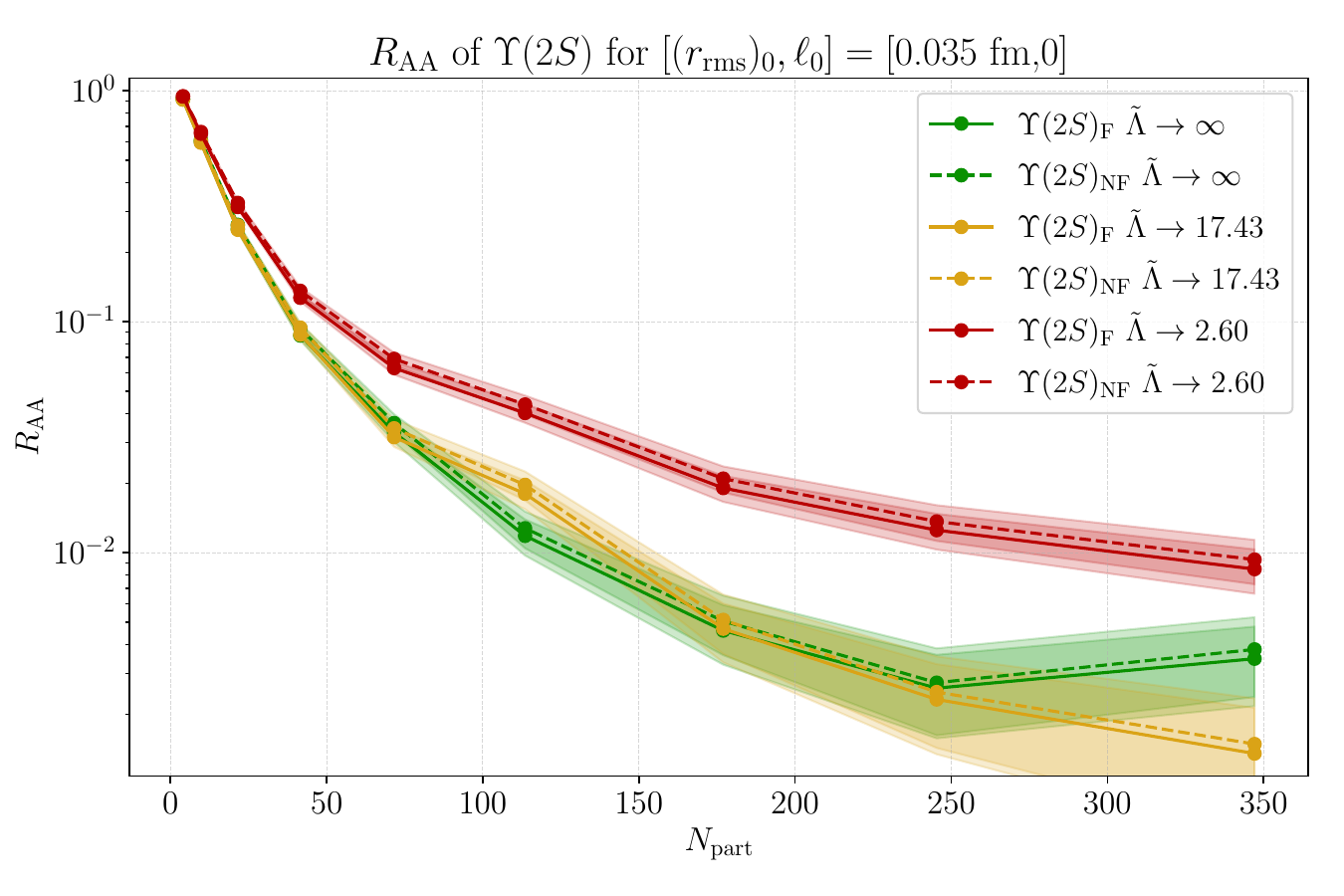}   
\end{center}
\caption{Same as Fig.~\ref{fig:1S-sq-over}, but for $\Upsilon(2S)$. }\label{fig:2S-sq-over}
\end{figure}

\begin{figure}[!ht]
\begin{center}
\includegraphics[width=0.48\textwidth]{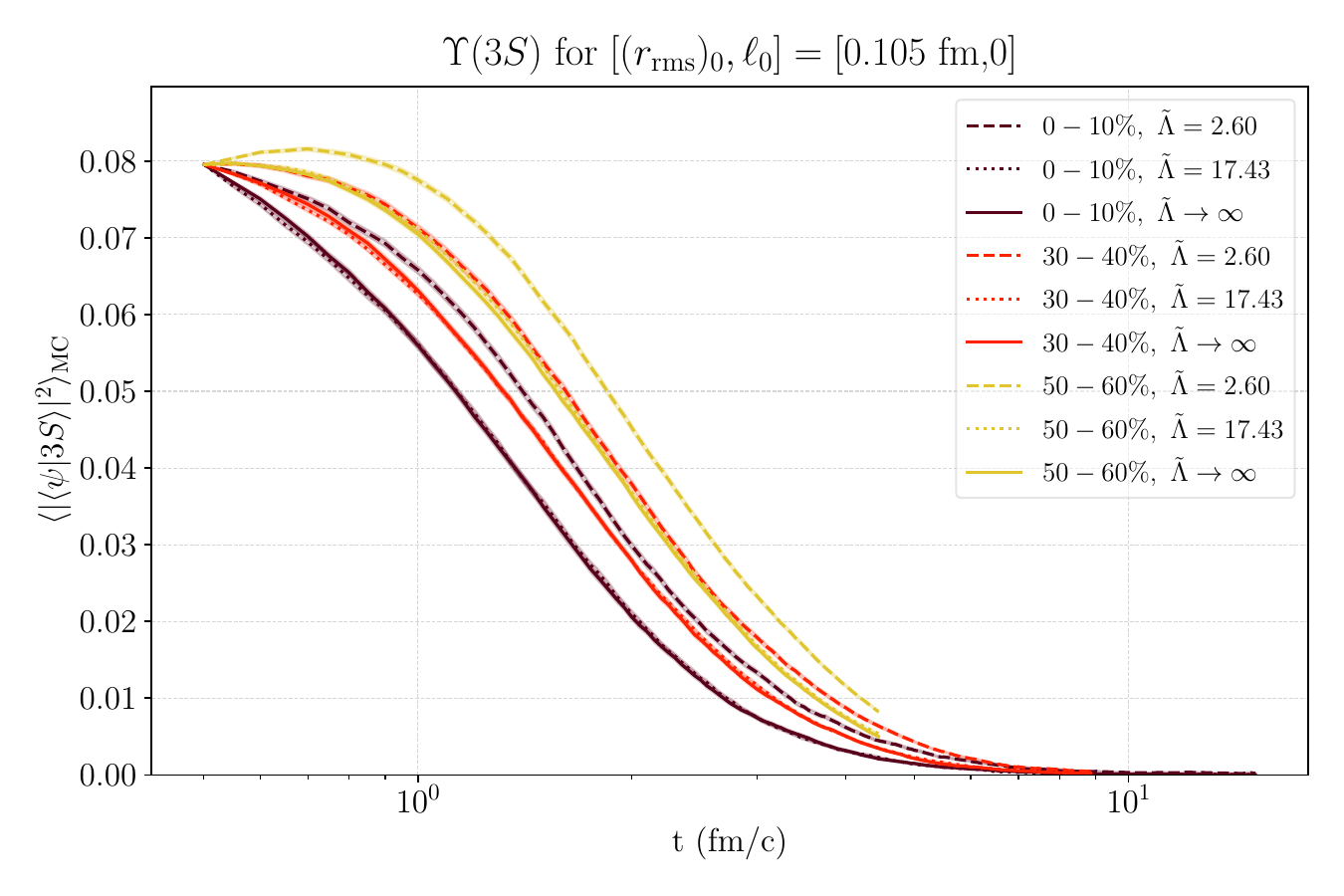} 
\includegraphics[width=0.48\textwidth]{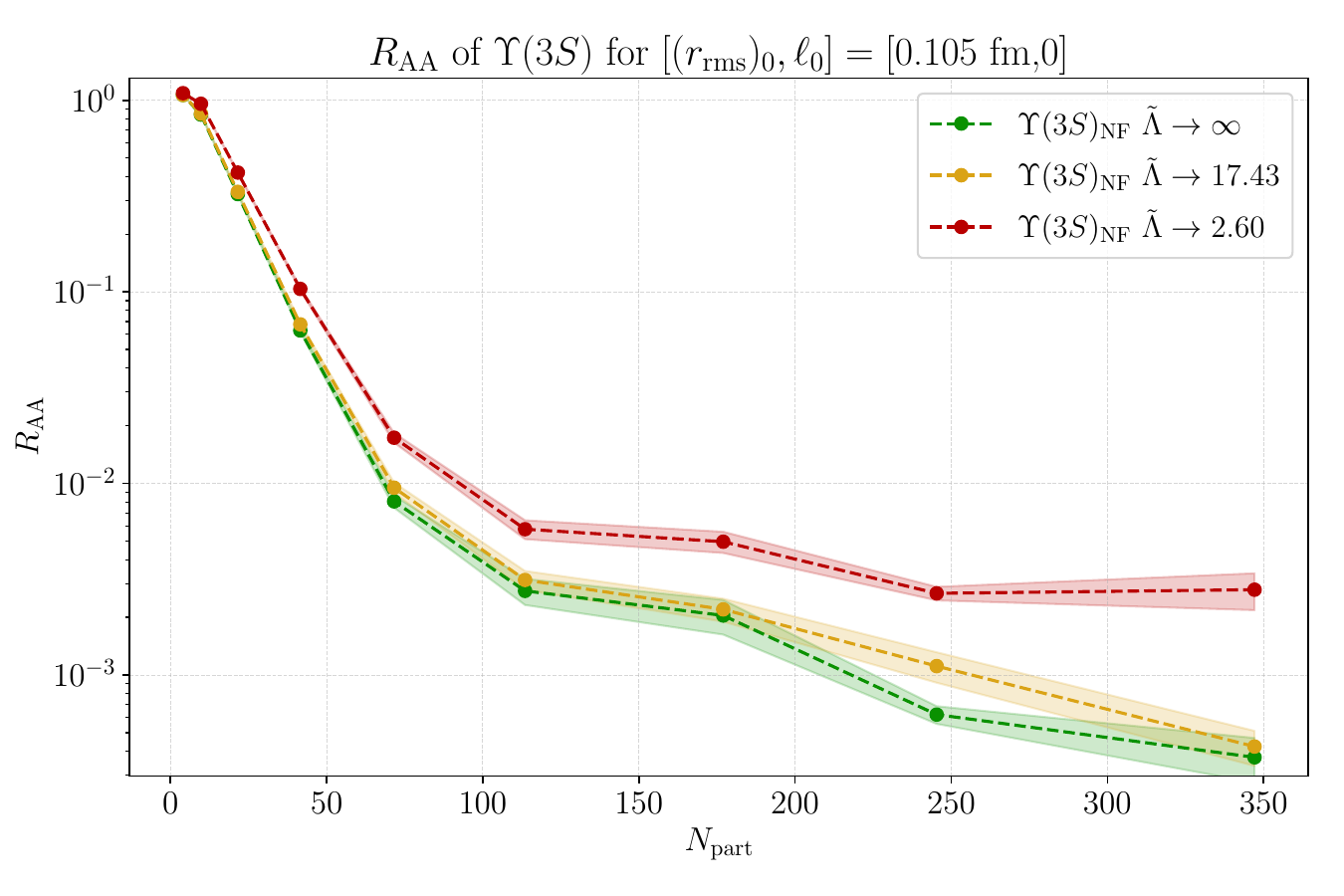} 
\end{center}
\begin{center}
\includegraphics[width=0.48\textwidth]{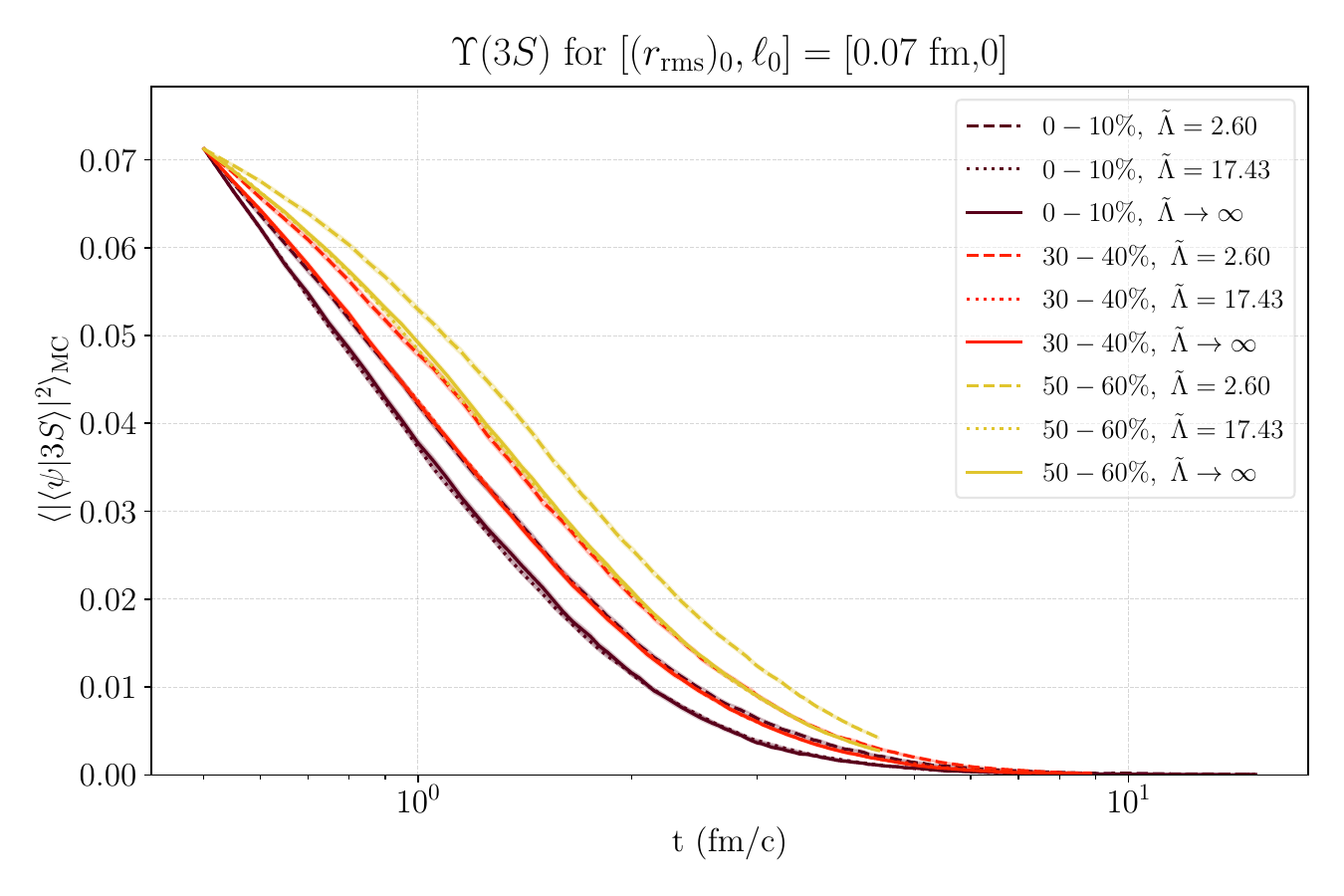} 
\includegraphics[width=0.48\textwidth]{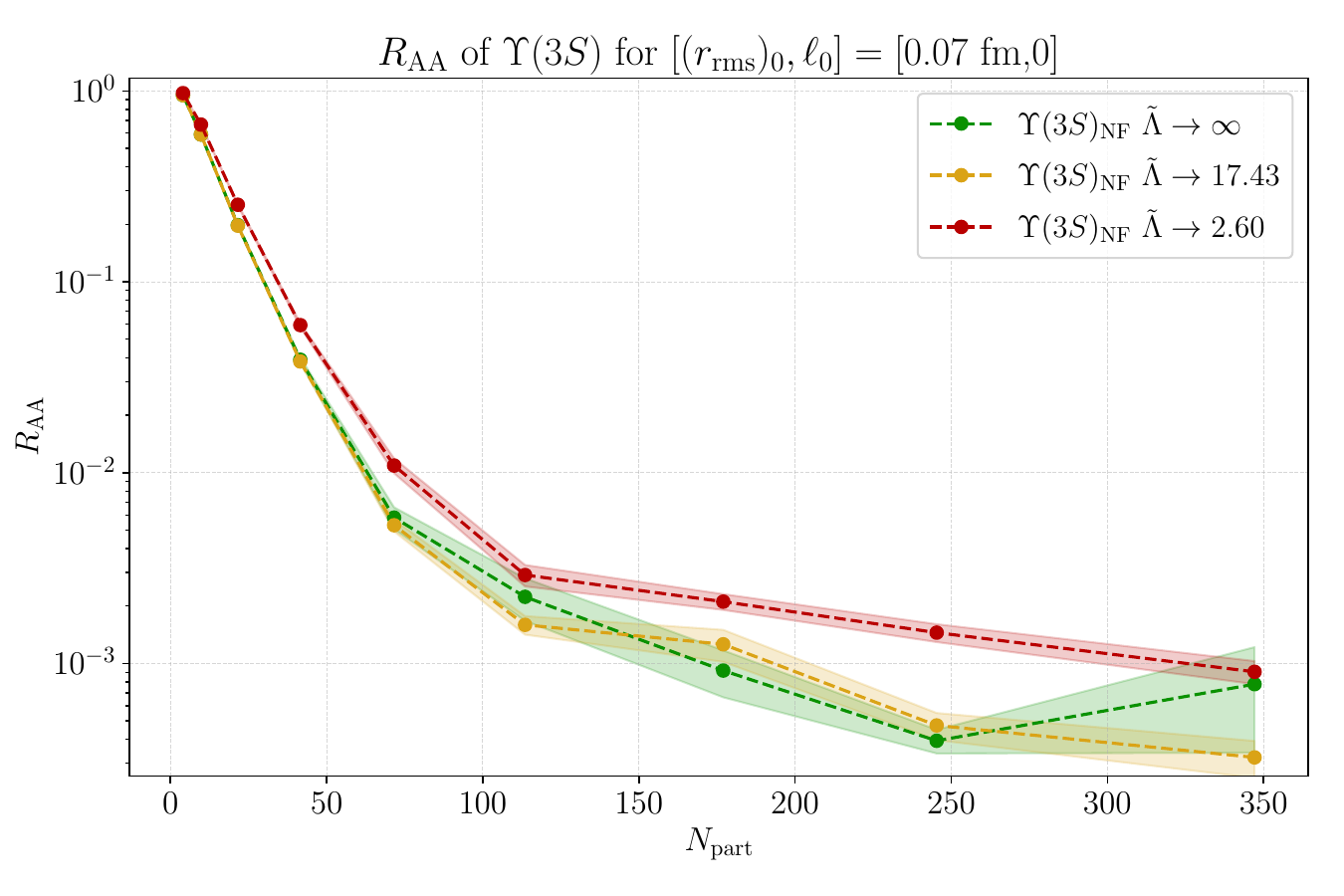} 
\end{center}
\begin{center}
\includegraphics[width=0.48\textwidth]{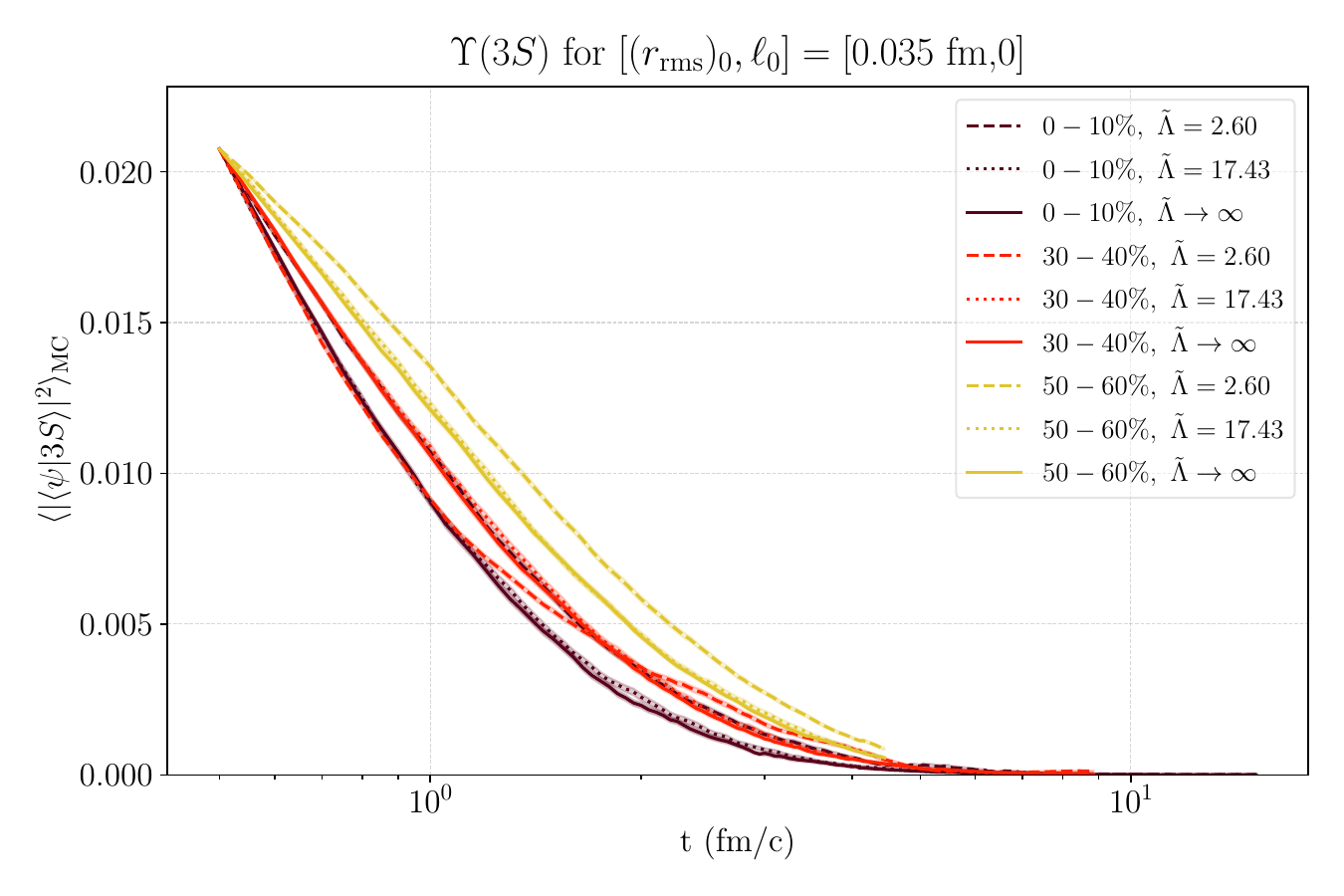} 
\includegraphics[width=0.48\textwidth]{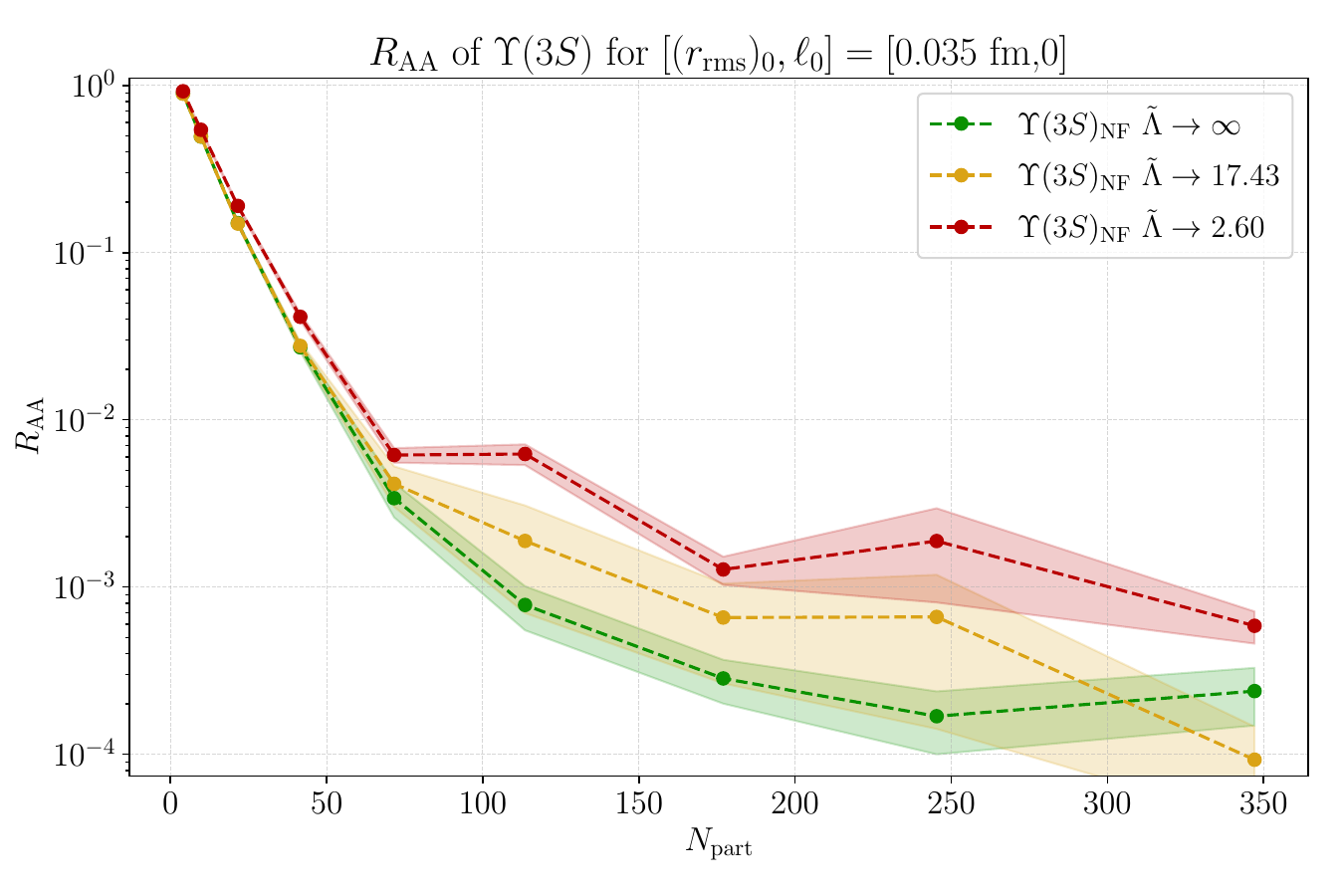}   
\end{center}
\caption{Same as Fig.~\ref{fig:1S-sq-over}, but for $\Upsilon(3S)$. }\label{fig:3S-sq-over}
\end{figure}

\begin{figure}[!ht]
\begin{center}
\includegraphics[width=0.48\textwidth]{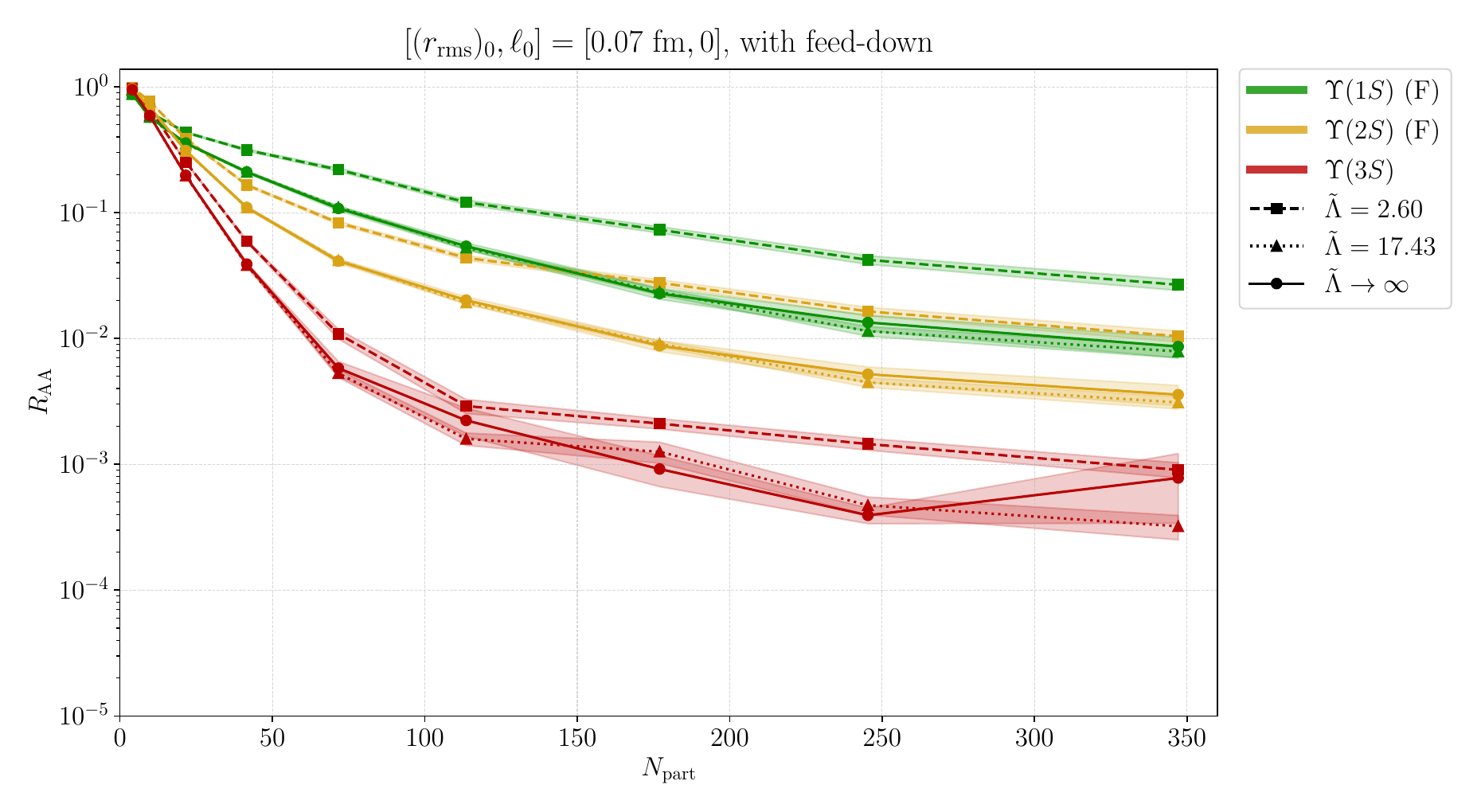}
\includegraphics[width=0.48\textwidth]{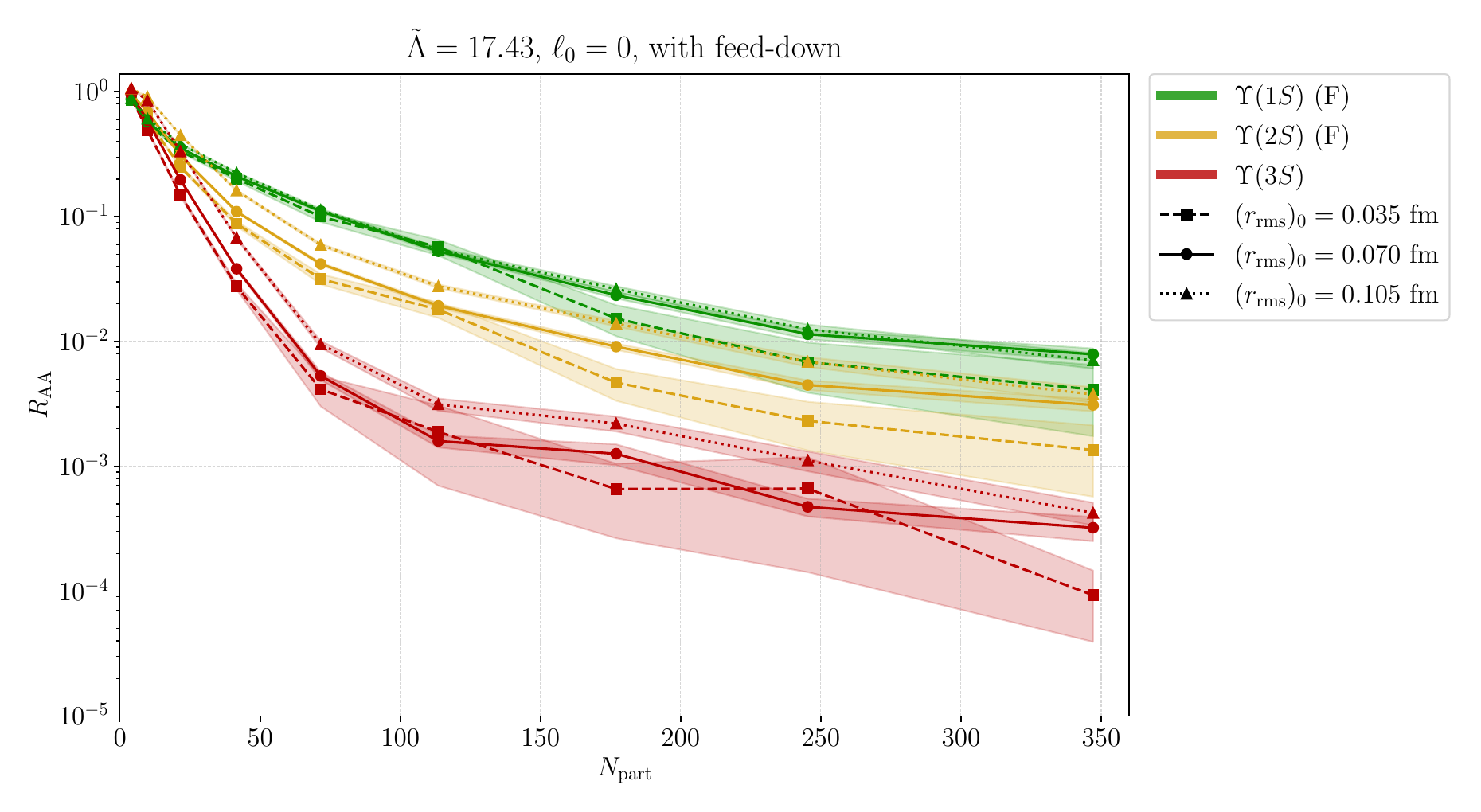}
\end{center}
\caption{Sensitivity of $\Upsilon(nS)$ suppression to the UV cutoff $\wLambda$ (left panel) and to the the width of the initial $S$-wave $b\bar b$ wave-function (right panel).}\label{fig:nS-RAA-summary}
\end{figure}

In Figs.~\ref{fig:2S-sq-over} and~\ref{fig:3S-sq-over}, we display the same results as in Fig.~\ref{fig:1S-sq-over}, but for the $\Upsilon(2S)$ and $\Upsilon(3S)$ states, respectively. Similar considerations apply to these states.
The main qualitative difference with respect to the $\Upsilon(1S)$ case is that, for certain initial conditions, the broadening of the $b\overline b$ wave-function can compensate for the quantum transitions to color-octet states, resulting in an enhancement of the MC-averaged squared overlap with the excited Cornell eigenstates at early times.

In Fig.~\ref{fig:nS-RAA-summary}, we summarize our results for the nuclear modification factor, $R_{AA}$, of all $S$-wave bottomonium states. As expected, we observe a clear hierarchy in the suppression, with the production of the broader, excited states being more strongly suppressed. As shown in the left panel, the magnitude of this suppression depends strongly on the transport properties of the medium, here parametrized in terms of the UV cutoff $\wLambda$, which is directly related to the momentum-broadening coefficient $\kappa$ in the dipole limit. As discussed above, larger values of $\wLambda$ correspond to a higher rate of quantum transitions induced by hard scatterings, thereby resulting in stronger suppression.
In the right panel of the figure, we show the sensitivity of our results to the width of the initial $b\bar b$ wave-function. This parameter plays an important role in determining the suppression of the excited states at all centralities. In the case of $\Upsilon(1S)$ production, only central and semi-central collisions appear to be affected by this uncertainty. Overall, the suppression is stronger for more localized initial conditions. This may seem counterintuitive, since small-size color-singlet $b\bar b$ pairs are expected to remain unresolved by the medium. However, as already discussed, the uncertainty principle leads to their very rapid spatial broadening.

\begin{figure}[!ht]
\begin{center}
\includegraphics[width=0.48\textwidth]{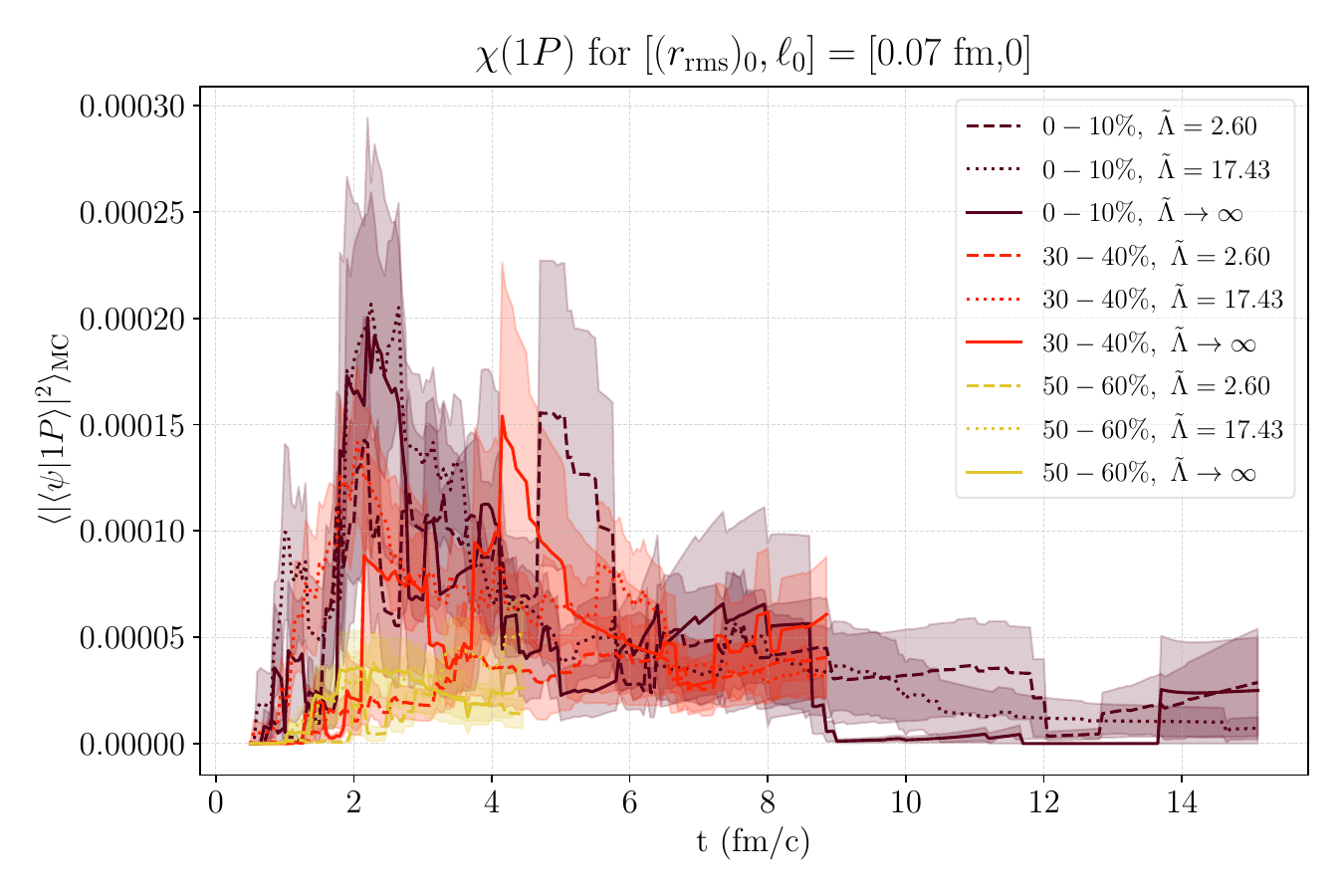}
\includegraphics[width=0.48\textwidth]{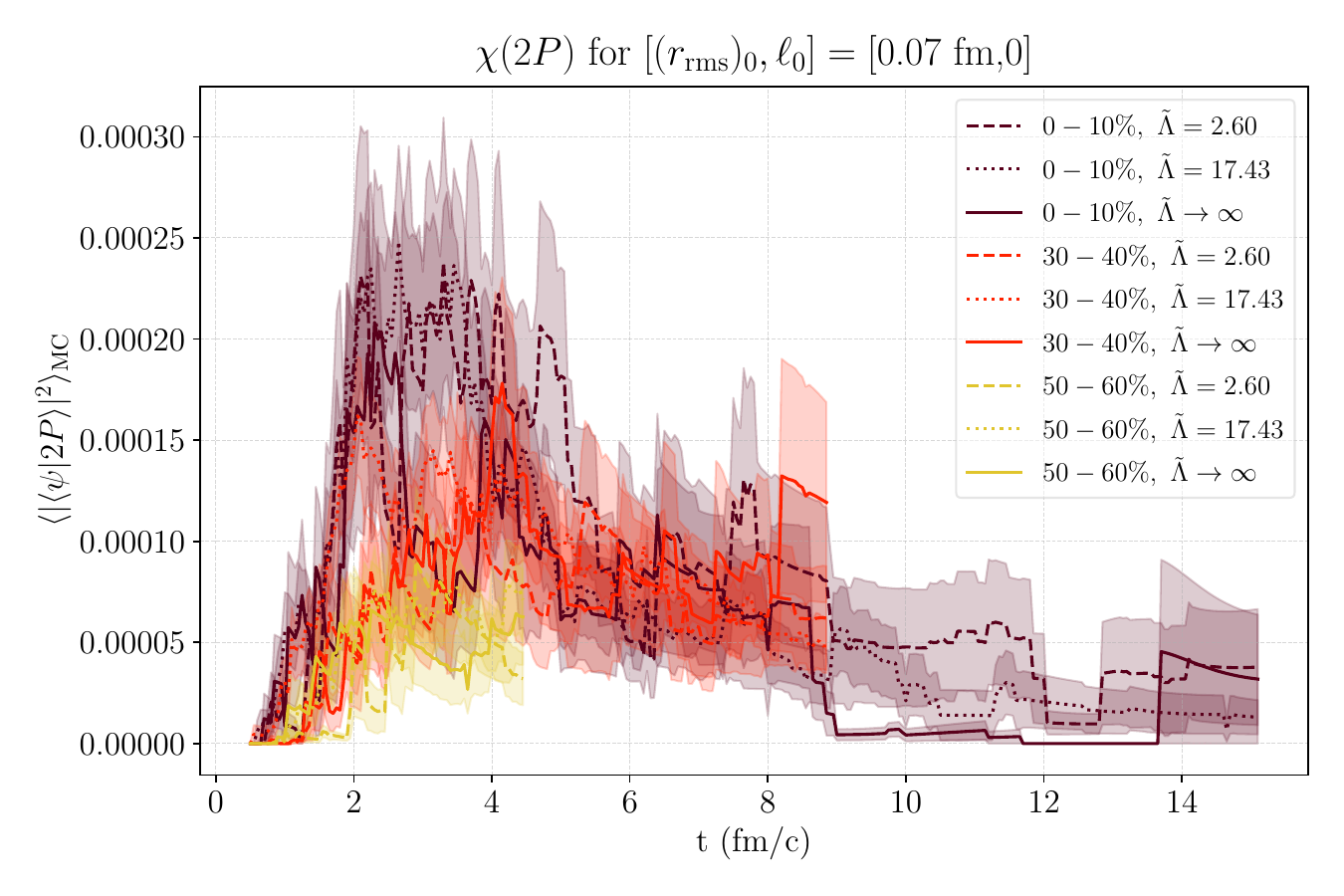}
\end{center}
\caption{MC-averaged squared-overlap, $\langle|\langle nP|\psi\rangle|^2\rangle_{\rm MC}$,
between the $b\overline b$ wave-function and the $|1P\rangle$ (left panel) and $|2P\rangle$ (right panel) eigenstates of the Cornell Hamiltonian starting from the same the same color-singlet $S$-wave initial condition as in Fig.~\ref{fig:r2-and-po}.
As expected, for an $S$-wave initial condition, the squared overlap initially vanishes.}\label{fig:nP-sq-over}
\end{figure}
In Fig.~\ref{fig:nP-sq-over}, we investigate whether the in-medium evolution can contribute to the production of bottomonium states that are orthogonal to the initial wave-function. To this end, we focus on the production of $P$-wave states, using the same initial color-singlet $S$-wave Gaussian wave-function and the same sets of quantum trajectories employed in the previous analysis. We show the time evolution of the MC-averaged squared overlap, $\langle|\langle nP|\psi\rangle|^2\rangle_{\rm MC}$, between the $b\overline b$ wave-function (normalized to unity) and the $|1P\rangle$ (left panel) and $|2P\rangle$ (right panel) eigenstates of the Cornell Hamiltonian.
As can be seen, for both states the squared overlap vanishes at $t=\tau_0$, owing to their orthogonality to the initial wave-function, but then grows rapidly, reaching a maximum at $t\simeq 2$--$4$~fm/$c$, depending on the collision centrality and the UV cutoff. However, compared with the corresponding overlaps for $S$-wave states, these values remain small and decrease rapidly after reaching their maximum. Their contribution to the final observables is therefore expected to be negligible, particularly in the most central collisions. This is consistent with our previous findings for the $\Upsilon(1S)$ and $\Upsilon(2S)$ nuclear modification factors, $R_{AA}$, which showed little difference between calculations with and without feed-down from excited states.

\begin{figure}[!ht]
\begin{center}
\includegraphics[width=0.48\textwidth]{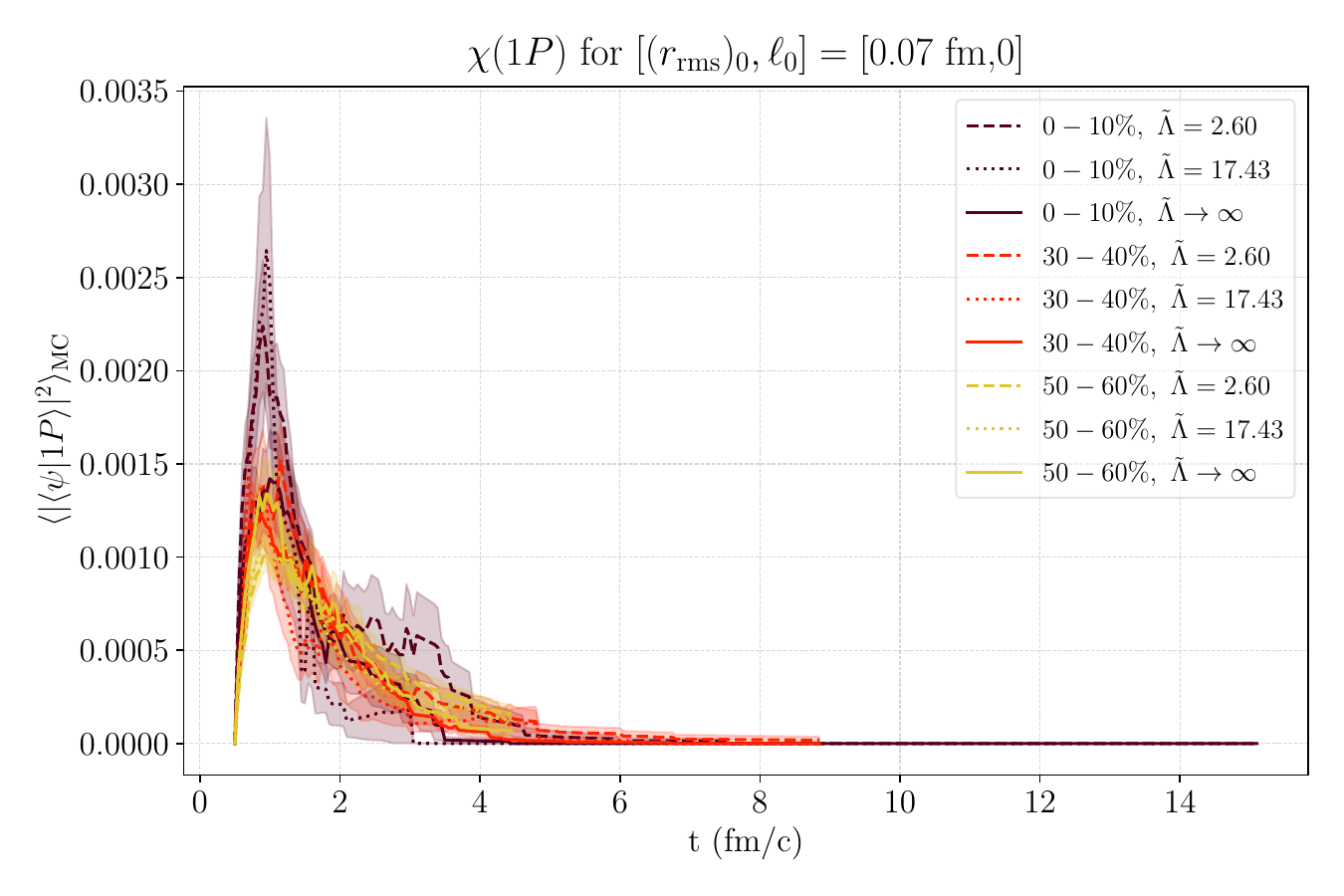}
\includegraphics[width=0.48\textwidth]{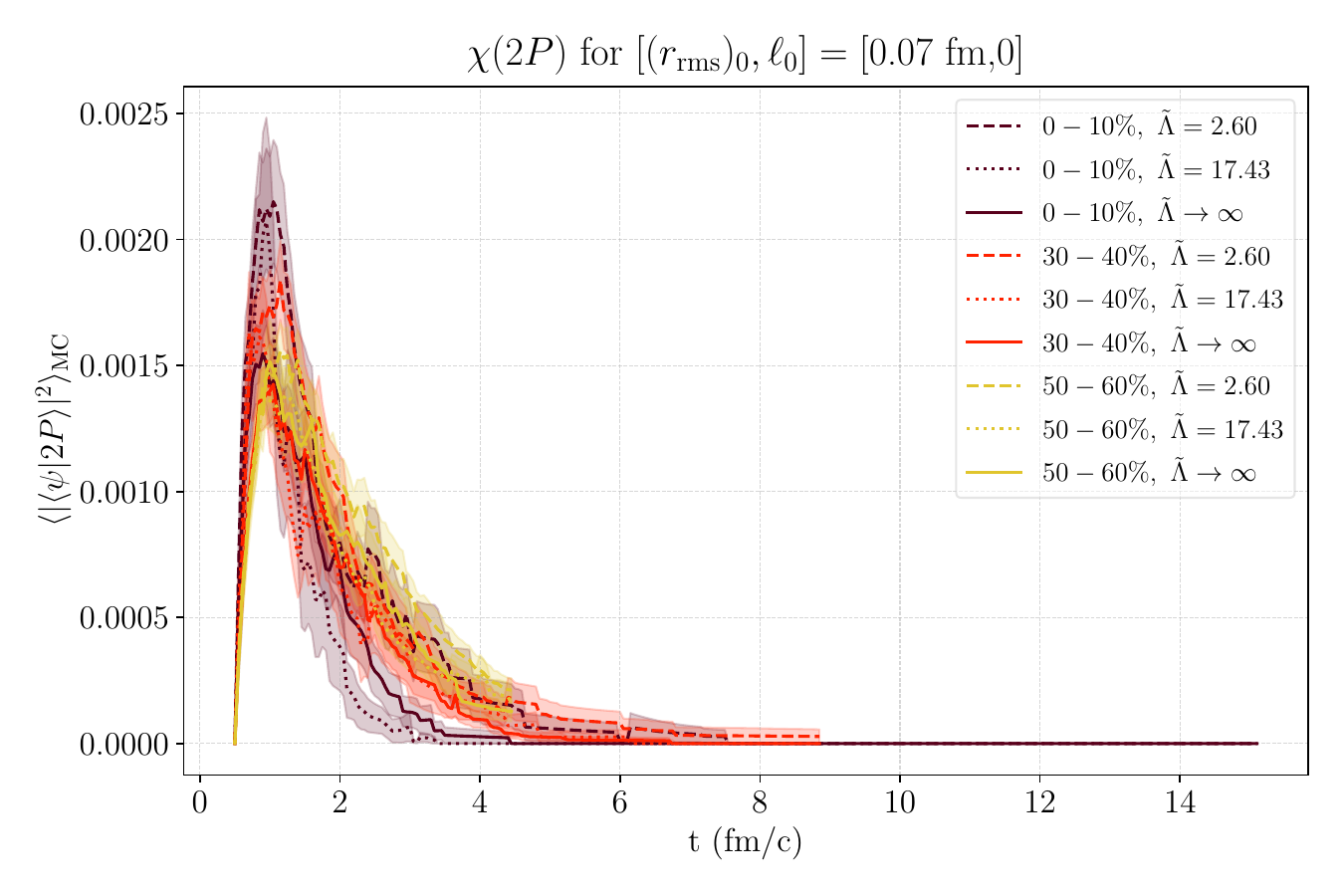}
\end{center}
\caption{Same as in Fig.~\ref{fig:nP-sq-over}, but starting from a \emph{color-octet} $S$-wave initial condition.}\label{fig:nP-sq-over-S-octet}
\end{figure}
So far, all the results presented have referred to a $Q\overline Q$ pair initially produced in a color-singlet state and described by an $S$-wave Gaussian wave packet. As an example of the numerical results obtained with a different initial condition, Fig.~\ref{fig:nP-sq-over-S-octet} shows the QTRAJ-INF predictions for the same squared overlap of the in-medium wave-function with a $1P$ Cornell eigenstate as in Fig.~\ref{fig:nP-sq-over}, but starting from a $b\overline b$ pair in a \emph{color-octet} state with orbital angular momentum $L=0$.
As one can see, its Monte Carlo expectation value, $\langle |\langle \psi|nP\rangle|^2\rangle_\MC$, exhibits a faster rise and reaches a higher value than in the case of a color-singlet initial condition. This can be attributed to the fact that a single $o\to s$ dipole transition with $\Delta\ell=+1$ is sufficient to generate a non-zero overlap with a color-singlet $P$-wave state.

\begin{figure}[!ht]
\begin{center}
\includegraphics[width=0.48\textwidth]{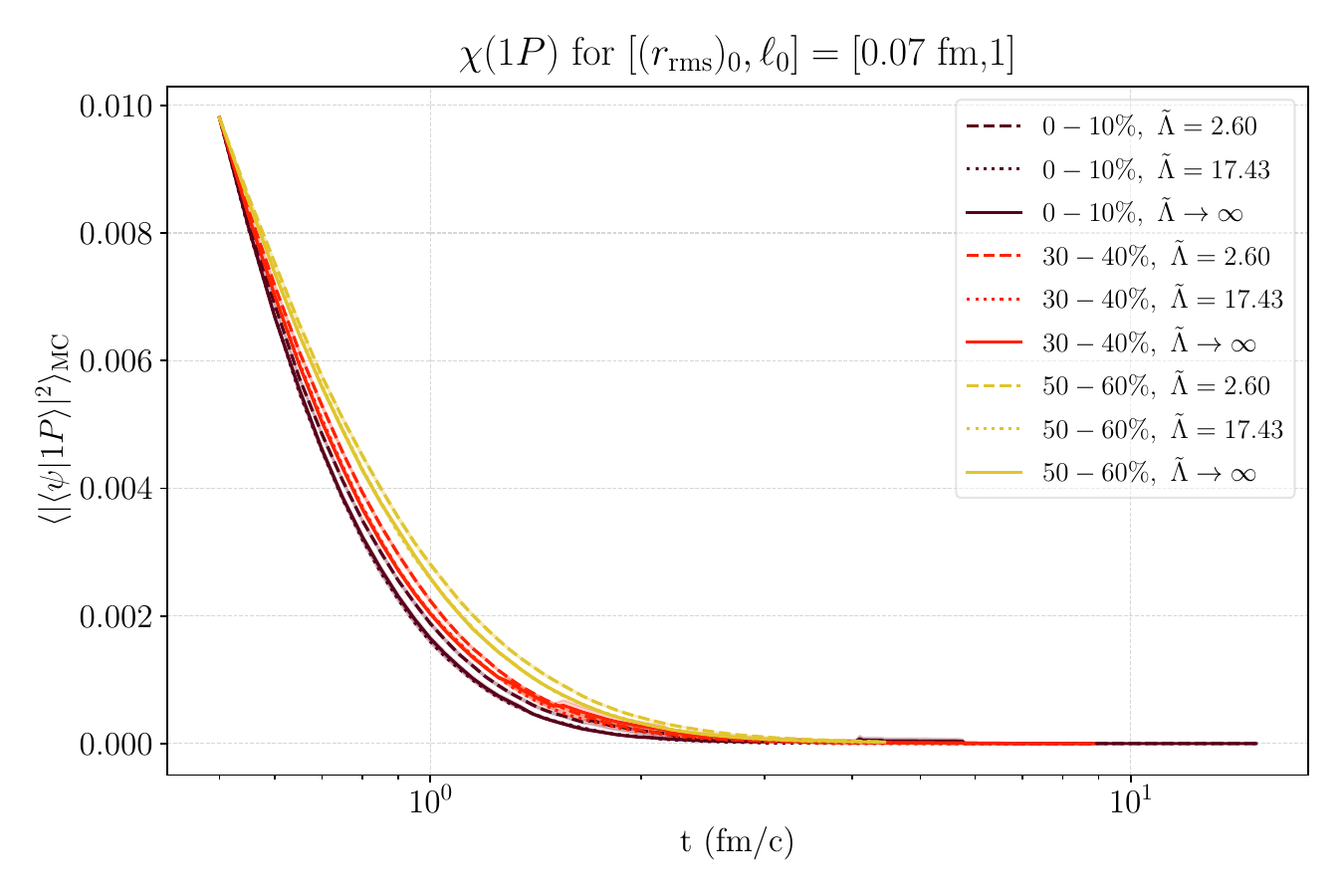}
\includegraphics[width=0.48\textwidth]{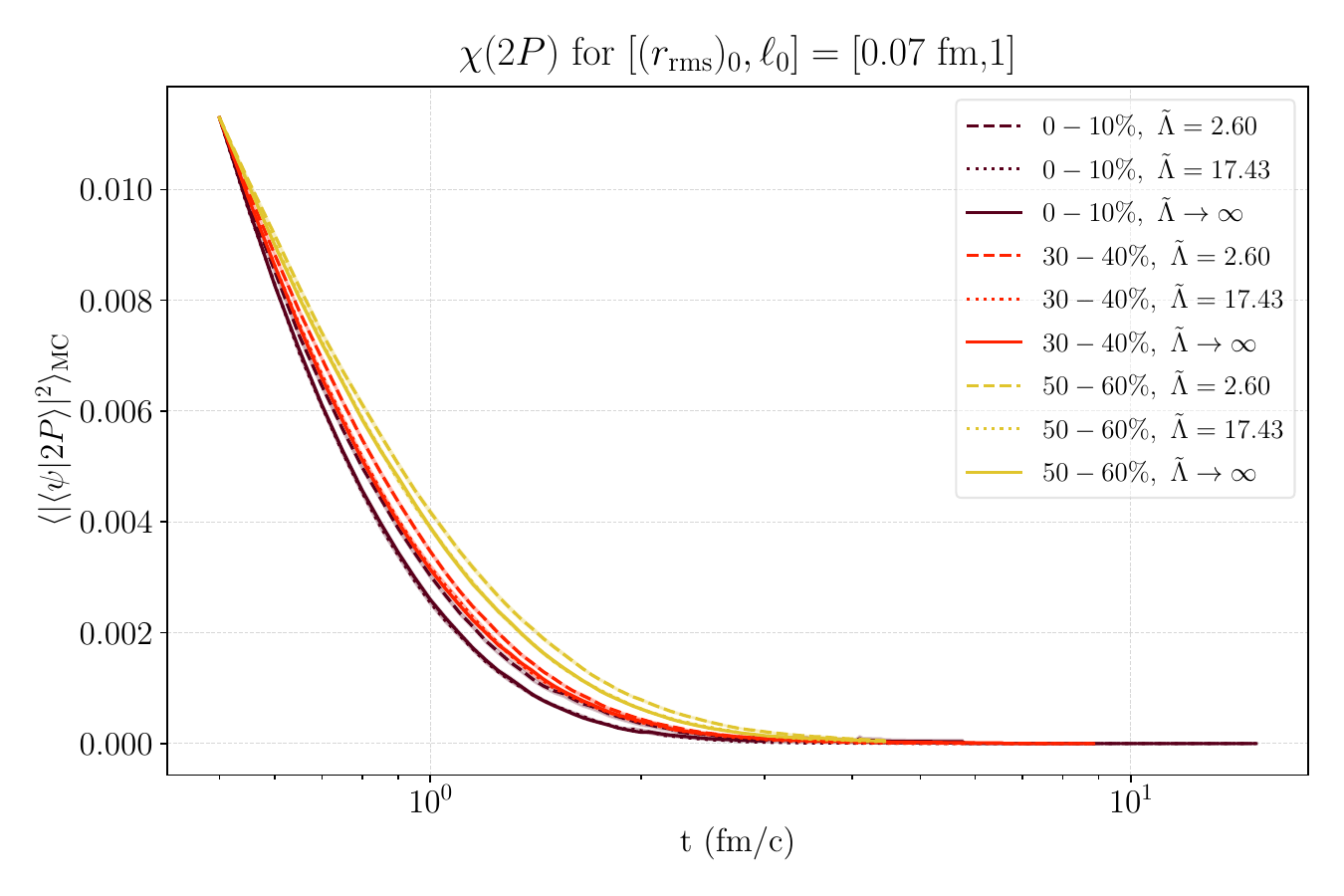}
\end{center}
\caption{Same as in Fig.~\ref{fig:nP-sq-over}, but starting from a color-singlet \emph{$P$-wave} initial condition.}\label{fig:nP-sq-over-P-singlet}
\end{figure}

To assess the relative importance of $\chi_b(nP)$ production induced by the in-medium interaction of $b\overline b$ pairs initially produced in a color-singlet or color-octet $S$-wave state (see Figs.~\ref{fig:nP-sq-over} and~\ref{fig:nP-sq-over-S-octet}, respectively), we also study the evolution of the same MC-averaged squared overlap, $\langle|\langle nP|\psi\rangle|^2\rangle_{\rm MC}$, starting from a color-singlet $P$-wave initial condition. Within our setup, in the absence of a medium, this is the only relevant channel for $\chi_b(nP)$ production. 
Results are shown in Fig.~\ref{fig:nP-sq-over-P-singlet}. For both the $1P$ (left panel) and $2P$ (right panel) states, the initially sizeable squared overlap undergoes a rapid decrease, over a timescale of approximately 1--2 fm/$c$. Over the same time interval, as shown in Figs.~\ref{fig:nP-sq-over} and~\ref{fig:nP-sq-over-S-octet}, the contributions from $b\overline b$ pairs initially produced in different color or angular-momentum channels, which vanish at the initial time, exhibit a significant growth. The phenomenological relevance of this effect, particularly in the case of a fireball with a short lifetime, will be investigated in more detail in a forthcoming publication.

\begin{figure}[!ht]
\begin{center}
\includegraphics[width=0.96\textwidth]{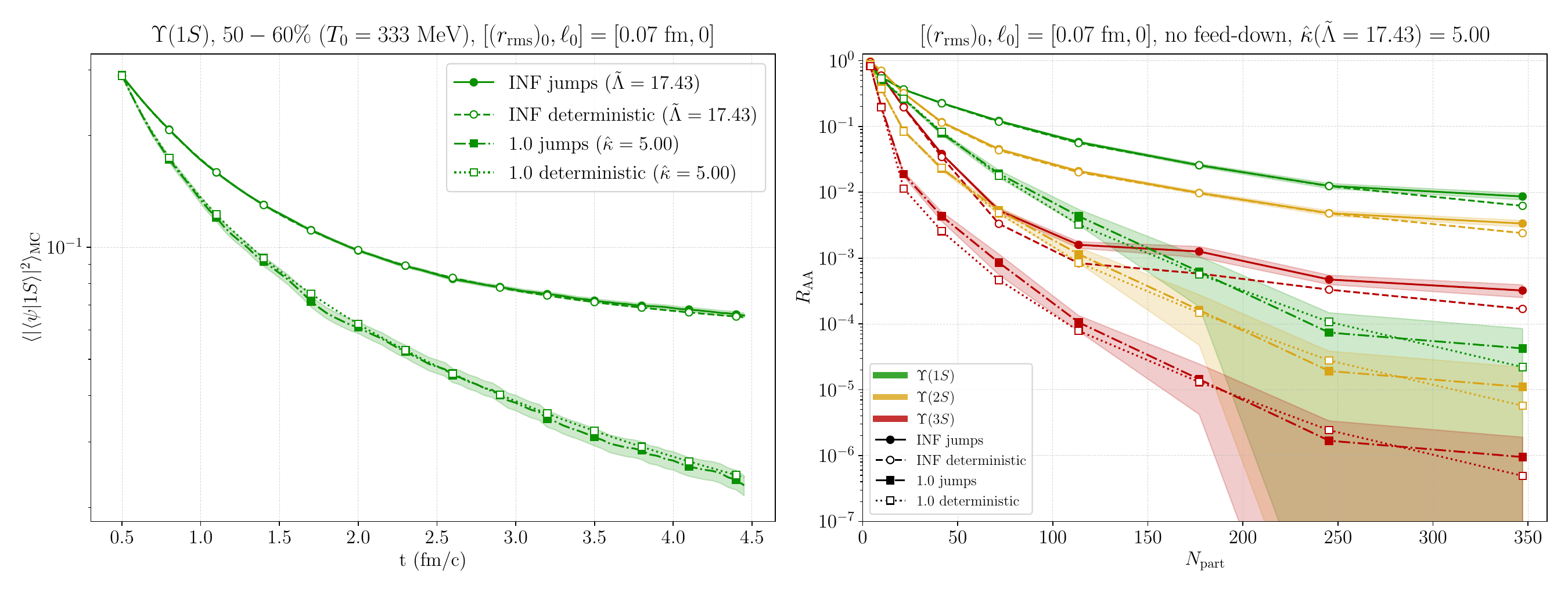}
\end{center}
\caption{Numerical results from the -INF and 1.0 versions of the QTRAJ code for the suppression of $S$-wave bottomonium states, obtained with a UV cutoff $\wLambda=17.43$.
Left panel: time evolution of the MC-averaged squared overlap with the $1S$ Cornell eigenstate, including stochastic quantum transitions (solid curves) or using the deterministic evolution governed by the in-medium complex Hamiltonian (dashed and dotted curves).
Right panel: nuclear modification factor of $\Upsilon(nS)$ production as a function of centrality. Green, yellow and red curves refer to the $1S$, $2S$ and $3S$ states, respectively. Circles (squares) denote results from QTRAJ-INF (1.0), while filled (open) symbols correspond to stochastic (deterministic) evolution.}\label{fig:INFvs1.0_17}
\end{figure}

\begin{figure}[!ht]
\begin{center}
\includegraphics[width=0.96\textwidth]{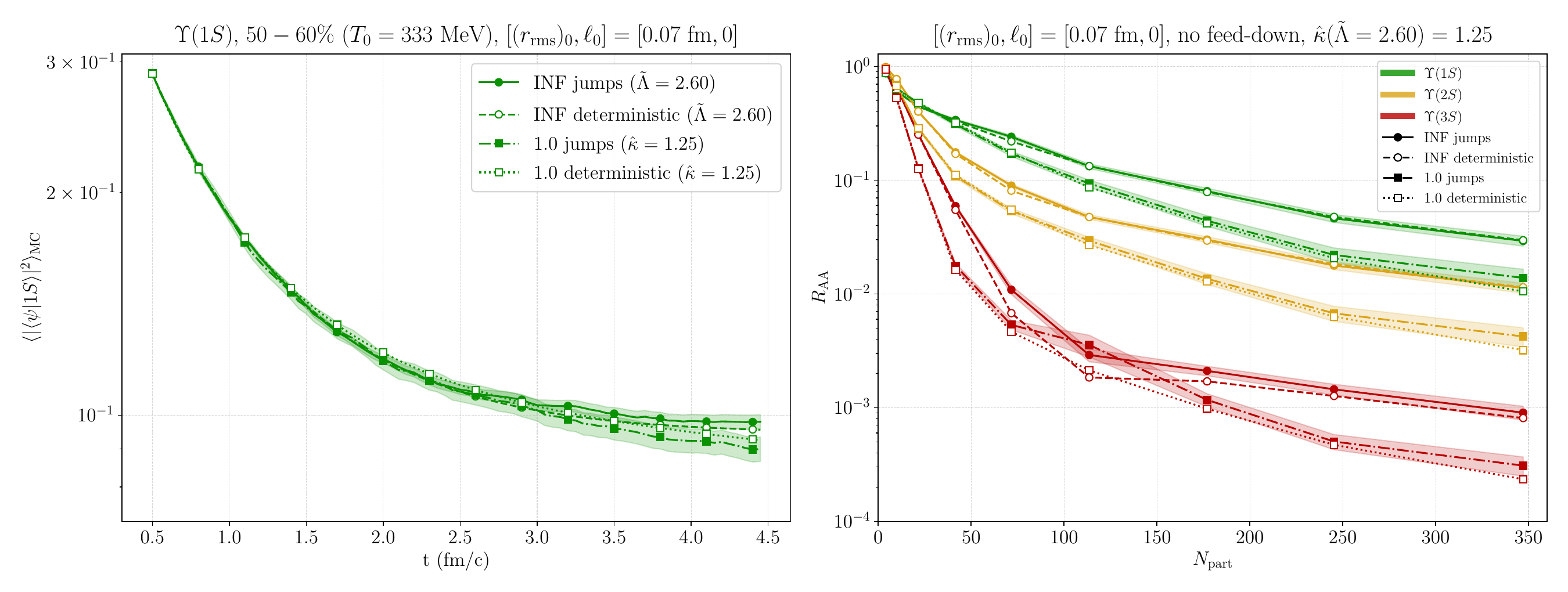}
\end{center}
\caption{Same as in Fig.~\ref{fig:INFvs1.0_17}, but for the UV cutoff $\wLambda=2.60$.}\label{fig:INFvs1.0_2}
\end{figure}
Finally, we conclude our study by comparing the predictions of the QTRAJ-INF code with those of its earlier 1.0 version, focusing in particular on the in-medium suppression of $S$-wave bottomonium states. To ensure a consistent comparison, we use the same initial condition in both cases, namely the $S$-wave Gaussian wave packet with $(r_{\rm rms})_0=0.07$~fm, already employed in most of our previous simulations. Furthermore, the same Debye-screened interaction is adopted for the real part of the in-medium $Q\overline Q$ potential.
Our aim is to highlight the differences between the results of the two codes arising from their different treatments of stochastic quantum jumps. In QTRAJ 1.0, these are restricted to parity-odd dipole transitions with $\Delta\ell=\pm 1$, which lead to a quadratic dependence of the total width of a $Q\overline Q$ pair on its radius.
In contrast, in QTRAJ-INF, transitions involving arbitrary changes in angular momentum are allowed, and the total transition width of the pair saturates, at large separations, to the value expected for two independent quarks.
In the following, the parameters $\wLambda$ (the UV cutoff in QTRAJ-INF) and $\kappa$ (the momentum-broadening coefficient in QTRAJ-1.0) are chosen such that the two codes yield identical results in the dipole limit, consistently with Eqs.~\eqref{eq:kappa-HTL-cutoff} and~\eqref{eq:Gammas-dip}.

In Figs.~\ref{fig:INFvs1.0_17} and~\ref{fig:INFvs1.0_2}, we compare the predictions of the two codes for two quantities relevant to the study of in-medium bottomonium dissociation. In the left panels, focusing on a peripheral centrality class, we show the time evolution of the MC-averaged squared overlap, $\langle|\langle 1S|\psi\rangle|^2\rangle_{\rm MC}$, of the $b\overline b$ wave-function with the $|1S\rangle$ Cornell eigenstate.
In the right panels, we show the nuclear modification factor of the different $\Upsilon(nS)$ states as a function of centrality.
In all panels, and for both codes, results obtained by including stochastic quantum transitions through the Quantum Trajectories method are compared with those from a deterministic evolution governed by the non-Hermitian Hamiltonian in Eq.~\eqref{eq:non-Herm-Hamilt}.
The results in Fig.~\ref{fig:INFvs1.0_17} correspond to a UV cutoff $\wLambda=17.43$, consistent with the recent $N_f=2+1$ lattice-QCD estimate of the momentum-broadening coefficient $\kappa$ reported in Ref.~\cite{Altenkort:2023oms}. In contrast, Fig.~\ref{fig:INFvs1.0_2} shows results obtained with a smaller cutoff, $\wLambda=2.60$, corresponding to a lower value of $\kappa$, within the range explored in the original QTRAJ-1.0 publication~\cite{Brambilla:2020qwo}.

With the choice $\wLambda=17.43$ for the UV cutoff, QTRAJ-1.0 predicts a stronger suppression of all $S$-wave states across all centrality classes. This can be attributed to the quadratic growth of the total color-singlet width with the size of the pair, which results in a much higher rate of singlet-to-octet transitions in QTRAJ-1.0 than in QTRAJ-INF. In the latter, the same width instead saturates at the value corresponding to two uncorrelated quarks. For the $S$-wave color-singlet initial condition considered here, the results obtained with both codes are well reproduced by a deterministic evolution governed by a complex potential, suggesting that octet-to-singlet transitions make a negligible contribution to the final $\Upsilon(nS)$ yields.

With the lower UV cutoff, $\wLambda=2.60$, the two codes still yield markedly different results for the $\Upsilon(2S)$ and $\Upsilon(3S)$ states, with QTRAJ-1.0 predicting a much stronger suppression of their production. On the other hand, the predictions of the two codes for $\Upsilon(1S)$ production appear to be in good agreement in the most peripheral centrality classes. In this regime, characterized by lower temperatures and softer momentum transfers, the inequalities $r\lsim r_D$ and $r/r_D\lsim 1/\wLambda$ ensure the validity of the dipole limit, at least for the bottomonium ground state. Note that for $T=333\,\textrm{MeV}$ and for the $1S$ state of the Cornell potential, $\langle r\rangle/r_D\sim 0.8$. Therefore, we are performing a comparison in a regime in which the $1S$ state is only marginally a small dipole.

A final question remains to be addressed: why does QTRAJ-1.0 appear to reproduce the experimental data for $\Upsilon(1S)$ production reasonably well in Ref.~\cite{Brambilla:2020qwo}, whereas this is not the case with our choice of input parameters? There are at least four possible reasons. First, a relatively small value of the color-singlet width was employed, corresponding to $1\lsim\, \kappa/T^3\lsim\, 2$, given the direct proportionality between the width and $\kappa$. Second, consistently with the pNRQCD framework, no screening effects were included in the real part of the $Q\overline Q$ potential. Third, an earlier bottomonium freeze-out was assumed, at a temperature of $T_{\rm FO}=250$~MeV. Fourth, a more realistic $(3+1)$D hydrodynamic evolution of the background medium was employed, with transverse expansion leading to a faster cooling of the fireball. In particular, the latter two ingredients result in a shorter time spent by the $Q\overline Q$ pairs in the deconfined medium before freeze-out. We also note that in Ref.~\cite{Brambilla:2020qwo} one obtains the $1S$ population by projecting to the corresponding state of the Coulomb potential, here we use the Cornell potential instead.

\section{Conclusions and perspectives}
\label{sec:conclusions}
The purpose of this work was to develop an Open Quantum System (OQS) description of quarkonium dynamics in a Quark--Gluon Plasma, formulated in terms of a closed Lindblad equation for the reduced density matrix of the system. To solve the resulting stochastic dynamics, we developed the QTRAJ-INF numerical code, based on the Quantum Trajectories (QT) method.
Our approach goes beyond the dipole limit adopted in previous studies based on the pNRQCD effective field theory~\cite{Brambilla:2020qwo} and implemented in the 1.0 version of the code. Taking the Debye radius $r_D$ as the relevant physical scale, it provides a consistent description of the interaction between a $Q\overline Q$ pair of dimensionless size $\tilde r\equiv r/r_D$ and the medium, smoothly interpolating between the $\tilde r\ll 1$ regime -- where the medium is transparent to a color-singlet pair, while it views the corresponding color-octet configuration as a single gluon -- and the $\tilde r\gg 1$ regime, where the pair always interacts with the plasma as two independent color charges in the fundamental representation.
To achieve this, we derive and implement in the present QTRAJ-INF version a more comprehensive set of jump operators than that included in QTRAJ~1.0.

The approach developed in this work to describe the interaction between the heavy quarks and of the $Q\overline Q$ pair with the medium is based on the One-Gluon-Exchange approximation. Furthermore, in order to obtain a closed Lindblad equation, the energy difference $\Delta E$ between the states connected by a quantum transition is neglected, under the assumption $\Delta E\ll T$. Relaxing this approximation will be an important direction for future work, in particular in order to provide a more accurate description of tightly bound quarkonium states.

The expressions for the jump operators describing the different possible quantum transitions are derived in full generality, without assuming any specific form of the in-medium gluon propagator.
The numerical implementation presented in this work, however, is obtained by specializing the formalism to the Hard Thermal Loop (HTL) approximation. Such a scheme allows for the self-consistent inclusion of medium effects on the propagation of soft modes carrying momenta of order $q\sim gT$.
However, the very large value of the dimensionless UV cutoff, $\widetilde\Lambda\equiv\Lambda/m_D\approx20$, required to reproduce the value of the momentum-broadening coefficient $\kappa$ inferred from recent lattice-QCD calculations, indicates that this approximation should be improved in future studies as well.
Hard collisions, involving a sizable momentum transfer and therefore not accurately described within the HTL approximation, are relatively rare but give an important contribution to transport coefficients. This limitation is also reflected in the short-distance behavior of the width operator for a color-singlet $Q\overline Q$ pair, which -- in the absence of a UV cutoff -- behaves as $\Gamma_s(\hat r)\sim\hat r^2\ln(1/\hat r)$, rather than exhibiting the purely quadratic scaling predicted by pNRQCD in the dipole limit. On the other hand, by introducing a UV cutoff $\widetilde\Lambda$ on the linear momentum exchange with the medium, one recovers the expected dipole behavior for a very narrow $Q\overline Q$ spatial wave-function.

We explicitly verified that, as long as the condition $\tilde r\ll 1$ is satisfied, the numerical results for a color-singlet $Q\overline Q$ pair obtained with the newly developed QTRAJ-INF code are in statistical agreement with those produced by the previous QTRAJ~1.0 version~\cite{Brambilla:2020qwo}, in which the dipole limit is built in from the outset and only quantum jumps involving a change of one unit of orbital angular momentum are allowed. It is important to stress that, owing to the rapid broadening of the $Q\overline Q$ pair during its evolution -- arising both from the uncertainty principle (a very narrow spatial wave-function entails a broad relative-momentum distribution) and from its in-medium dynamics (the $Q\overline Q$ interaction becomes repulsive following a singlet-to-octet transition) -- the range of validity of the dipole limit is effectively restricted to very short time intervals after the initial $Q\overline Q$ production and to the prediction of the overlap with very small bound states. This has been explicitly confirmed by our numerical simulations and provides strong motivation for the development of a framework that consistently goes beyond the dipole limit.

Our objective in this first paper was not to provide quantitative phenomenological predictions, but rather to introduce the general theoretical framework and its efficient numerical implementation based on the Quantum Trajectories method. Nevertheless, in the last section we presented a simplified phenomenological setup, based on a Bjorken expansion of the hot fireball, to illustrate how the formalism can be applied to predict the production of different bottomonium states in heavy-ion collisions.
We leave to future work the challenge of obtaining predictions that can be meaningfully compared with experimental data. Achieving this goal will require substantial further effort. First, the initial density matrix of the \(Q\overline Q\) pair prior to its in-medium evolution should be constrained using the full set of available data on bottomonium production in proton--proton collisions. Second, a more realistic description of the hydrodynamic evolution of the fireball (the environment in the OQS framework) should be employed.
Third, it may be necessary to account for non-perturbative long-distance contributions to the in-medium \(Q\overline Q\) potential, going beyond OGE approximation. Finally, the most recent lattice-QCD determinations of the Debye mass and the momentum-broadening coefficient \(\kappa\) should be incorporated as non-perturbative inputs to constrain the few free parameters of the model.

\begin{acknowledgements}
A.B. acknowledges financial support by MUR within the Prin$\_$2022sm5yas project. J.M.M.V and M.A.E. acknowledge support from the  María de Maeztu Excellence Program under grant CEX2024-001451-M, from project PID2025-169343NB-C22 funded by MICIU/AEI/10.13039/501100011033, and from grants 2021-SGR-249 and 2025 SGR 00041 of the Generalitat de Catalunya. J.M.M.V.'s research was also supported by a Fulbright Predoctoral Research Fellowship (U.S. Department of State and Fulbright Spain) code FULB-PREDOC-2025 grant number 2025-305. The authors thankfully acknowledge the computer resources at Agustina and technical support provided by BIFI - Universidad de Zaragoza (RES-FI-2025-2-0048).
\end{acknowledgements}

\bibliography{version0.bib}

\appendix

\section{Hard Thermal Loop approximation}
\label{appendix:HTL}
The $q_0\to 0$ limit of the forward propagator of the $A_0$ gauge field (in Coulomb gauge) in the Hard Thermal Loop approximation (HTL) is given by~\cite{Blaizot:2001nr}:
\begin{equation}
    \Delta^>(0,q) =  \frac{\pi m_D^2 T}{q\,(q^2 + m_D^2)^2}\equiv \Delta^>(q), \label{propagator}
\end{equation}
which only depends on the modulus of the linear momentum {$q\equiv|\bm{q}|$} carried by the {gluon}. In the above equation $m_D$ is the Debye screening mass, which is a concept coming from plasma physics and corresponds to the inverse of the Debye screening radius $r_D$. At leading order in perturbation theory it is well defined, reading
\begin{equation}
    m_D^2 \underset{{\rm LO}}{=} \left(\frac{2N_c + N_f}{6}\right) g^2 T^2\,.\label{eq:Debye-HTL}
\end{equation}
Because the Debye mass is obtained by integrating modes with energy of order $T$, the coupling constant $g$ has to be evaluated at a scale of order $\pi T$, the typical energy of a plasma particle. {In Eq.~(\ref{propagator}) the relevant physical scales can be factorized by expressing all momenta in units of the Debye mass, $\tilde q\equiv q/m_D$, and defining
\begin{equation}
\Delta^>(q)\equiv \frac{T}{m_D^3}\widetilde \Delta^>(\tilde q)\,,\quad{\rm with}\quad   \widetilde\Delta^>(\tilde q)\equiv\frac{\pi}{\tilde q\,(\tilde q^2+1)^2}\,. \label{eq:prop-adim}   
\end{equation}}

The HTL approximation is also used to compute the real part of the $Q\overline{Q}$ potential employed in our numerical calculations. One has~\cite{Blaizot:2017ypk}
\begin{equation}
    \begin{split}
        \mathrm{Re} \{ V_s^{\text{scr}}(r) \}=-C_F\frac{\alpha_s}{r}\mathrm{e}^{-m_Dr}-C_F\alpha_s m_D\,, \qquad
        \mathrm{Re}V_o^{\text{scr}}(r)=\frac{1}{2N_c}\frac{\alpha_s}{r}\mathrm{e}^{-m_Dr}-C_F\alpha_s m_D\,.
    \end{split}
\end{equation}
In the above expressions, for the sake of completeness, we added a constant term arising from the the quark and antiquark self-energies, each one given by $-C_F\alpha_s m_D/2$. Being independent of $r$ such terms play no role in the evolution of the pair and were not included in our numerical calculations. However,
it is interesting to appreciate their physical meaning by 
checking how they affect the long and short-distance behavior of the potentials,
of course under the assumption that the only interaction of the HQs with the medium occurs through the $A_0$ gauge field. In the $r\to\infty$ limit one has
\begin{equation}
 \mathrm{Re} \{ V_s^{\text{scr}}(r) \}\underset{r\to\infty}{\sim}\mathrm{Re}V_o^{\text{scr}}(r)\underset{r\to\infty}{\sim}-C_F\alpha_s m_D\,.   
\end{equation}
When the quark and the antiquark are very far apart they do not interact, but they simply cause an energy shift of the system due to their self-energies. On the other hand, at short distance one has
\begin{equation}
\mathrm{Re} \{ V_s^{\text{scr}}(r) \}\underset{r\to 0}{\sim}-C_F\frac{\alpha_s}{r}\,\qquad \mathrm{Re} \{ V_s^{\text{scr}}(r) \}\underset{r\to 0}{\sim}\frac{1}{2N_c}\frac{\alpha_s}{r}-N_c\frac{\alpha_s m_D}{2}\,.
\end{equation}
For very short separation the individual color charges cannot be resolved by the medium. Hence, a color-singlet $Q\overline Q$ pair behaves as in the vacuum, with no modification of the attractive Coulomb potential. On the other hand, if the pair is in a color-octet state, beside the repulsive vacuum-potential it gets a self-energy correction corresponding to the energy-shift arising from the addition of a color-charge in the adjoint representation.

Concerning the strength of the $Q\overline Q$ interaction, the latter involves the exchange of typical momentum modes of order $1/r_Q$. Therefore, a good scale choice for the coupling $\alpha_s$ entering into the $Q\overline Q$ potential would be $1/a_0$, $a_0$ being the Bohr radius of the $J/\Psi$ or $\Upsilon(1S)$ state. Note, however, that the coupling constant within $m_D$ should still be evaluated at the scale $\pi T$ for the same reason that was previously explained.

\section{Spherical-basis decomposition}
\label{appendix:spherical}
In studying parity-flipping/conserving transitions one takes advantage of the expansions
\begin{equation}
    \sin\left(\frac{\bm{q}\!\cdot\!\hat{\bm{r}}}{2}\right)=    4\pi\sum_{t=0}^\infty\sum_{m=-2t-1}^{2t+1} (-1)^tj_{2t+1}\left(\frac{q\hat r}{2}\right)Y^m_{2t+1}(\Omega_{\bm{q}})Y^{m*}_{2t+1}(\Omega_{\hat{\bm{r}}})
=\sum_{t=0}^\infty   (-1)^t (4t+3)\,j_{2t+1}\left(\frac{q\hat r}{2}\right)P_{2t+1}(\cos\hat\theta_{qr})
    \,\label{eq:sin-exp2}
\end{equation}
and
\begin{equation}
\begin{split}
    \cos\left(\frac{\bm{q}\!\cdot\!\hat{\bm{r}}}{2}\right)= 4\pi\sum_{t=0}^\infty\sum_{m=-2t}^{2t} (-1)^tj_{2t}\left(\frac{q\hat r}{2}\right)Y^m_{2t}(\Omega_{\bm{q}})Y^{m*}_{2t}(\Omega_{\hat{\bm{r}}})
=\sum_{t=0}^\infty   (-1)^t (4t+1)\,j_{2t}\left(\frac{q\hat r}{2}\right)P_{2t}(\cos\hat\theta_{qr})    
    \,,\label{eq:cos-exp2}
\end{split}
\end{equation}
where the last equalities -- useful in case one does not need to keep track of the magnetic quantum number -- follow from the identity
\begin{equation}
P_{l}(\cos\hat\theta_{qr})=\frac{4\pi}{2l+1}  \sum_{m=-l}^{l} Y^m_{l}(\Omega_{\bm{q}})Y^{m*}_{l}(\Omega_{\hat{\bm{r}}})\,.  
\end{equation}
With our normalization, spherical harmonics satisfy the orthornormality condition
\begin{equation}
    \int d\Omega_q Y^m_{2t+1}(\Omega_{{q}})Y^{m'*}_{2t'+1}(\Omega_{{q}})=\delta_{tt'}\delta_{mm'}\,.\label{eq:orthonormalYY}
\end{equation}

The matrix element in Eq.~(\ref{eq:matrix-element}) involves the evaluation of the following angular integrations
\begin{subequations}
\begin{align}
\int d\Omega_r Y_{l_1}^{m_1*}(\Omega_r)Y^{m*}_{2t+1}(\Omega_{{r}})Y_l^{m_l}(\Omega_r)&=(-1)^{-m_1-m} \sqrt{\frac{(2l+1)(4t+3)(2l_1+1)}{4\pi}}
\begin{pmatrix}
 l & 2t+1 & l_1 \\
 0 & 0 & 0
 \end{pmatrix}_{\!\!W}
  \begin{pmatrix}
 l & 2t+1 & l_1 \\
 m_l & -m & -m_1
 \end{pmatrix}_{\!\!W}\,,\label{eq:3j1}\\
 \int d\Omega_{r'} Y_l^{m_l*}(\Omega_{r'}) Y^{m}_{2t+1}(\Omega_{{r'}})Y_{l_2}^{m_2}(\Omega_{r'})&=(-1)^{-m_l}\sqrt{\frac{(2l+1)(4t+3)(2l_2+1)}{4\pi}}
 \begin{pmatrix}
 l & 2t+1 & l_2 \\
 0 & 0 & 0
 \end{pmatrix}_{\!\!W}
   \begin{pmatrix}
 l & 2t+1 & l_2 \\
 -m_l & m & m_2
 \end{pmatrix}_{\!\!W}\,.\label{eq:3j2}
\end{align}
\end{subequations}
First of all note that, from the properties of the Wigner-$3j$ symbols, one has
\begin{equation}
m_l=m+m_1\,,\quad m_l=m+m_2\quad\Longrightarrow \quad m_1=m_2\,.\label{eq:magnetic}
\end{equation}
This is already sufficient to prove that $\rho_Q$ maintains its diagonal structure with respect to the magnetic quantum number. To get this result we had to integrate out any information on the direction of the exchanged momentum and on the spatial orientation of the pair.
Furthermore, in the product of Eqs.~(\ref{eq:3j1}) and~(\ref{eq:3j2}), due to Eq.~(\ref{eq:magnetic}), one has
\begin{equation}
    (-1)^{-m_1-m-m_l}=1
\end{equation}
Eq.~(\ref{eq:3j2}) is more conveniently rewritten changing sign to the magnetic quantum numbers, exploting the property
\begin{equation}
   \begin{pmatrix}
 l & 2t+1 & l_2 \\
 -m_l & m & m_2
 \end{pmatrix}_{\!\!W}=(-1)^{l+(2t+1)+l_2}
 \begin{pmatrix}
 l & 2t+1 & l_2 \\
 m_l & -m & -m_2
 \end{pmatrix}_{\!\!W}\,.  
\end{equation}
In the product of Eqs.~(\ref{eq:3j1}) and~(\ref{eq:3j2}), when taking the sum over the magnetic quantum numbers contained in Eq.~(\ref{eq:matrix-element}), referring to the pair before the transition ($m_l$) and to the exchanged gluon ($m$), one can exploit the orthogonality property of the Wigner-$3j$ symbols, obtaining
\begin{equation}
    \sum_{m,m_l}
    \begin{pmatrix}
 l & 2t+1 & l_1 \\
 m_l & -m & -m_1
 \end{pmatrix}_{\!\!W}
 \begin{pmatrix}
 l & 2t+1 & l_2 \\
 m_l & -m & -m_2
 \end{pmatrix}_{\!\!W}=\frac{1}{2l_1+1}\,\delta_{l_1l_2}\,\delta_{m_1 m_2}\,\delta(l,2t+1,l_1)\,,
\end{equation}
where $\delta_{l_1l_2}$ and $\delta_{m_1m_2}$ are two Kronecker deltas and $\delta(l,2t+1,l_1)$ 
enforces the the triangular identity, namely 
\begin{equation*}
    |l-(2t+1)|\le l_1\le l+(2t+1)\,.
\end{equation*}
An analogous calculation holds for parity-conserving transitions.

\section{{Monte Carlo implementation of the selection rules}}
\label{app:acc-rej}
{In this section we illustrate two possible strategies for an efficient numerical implementation of the selection rules governing the quantum jumps of the pair within the HTL approximation, focusing in particular on the extraction of the linear momentum $q$ through an acceptance-rejection method.}

{A first possible approach consists in performing a sampling of the squared radial wave-function of the $Q\overline Q$ pair at the moment of the jump by extracting a set $\{r_i\}$ of $N_r$ values of the radial coordinate $r$, distributed according to $|u_l(r)|^2$, thus getting a Monte Carlo estimate both of the width operators
\begin{equation}
\langle\Gamma_\mp\rangle_{\rm MC}\equiv\frac{1}{N_r}\sum_{i=1}^{N_r}\Gamma_\mp(r_i)
\end{equation}
and of the momentum-exchange distribution:
\begin{equation}
\frac{d\langle\Gamma_\mp\rangle_{\rm MC}}{dq}= \frac{g^2}{2\pi^2}\,q^2\,\Delta^>(q)\frac{1}{N_r}\sum_{i=1}^{N_r}\left( 1\mp\frac{\sin(q r_i)}{q r_i}\right)\underset{\rm HTL}{=} \overline{\Gamma}\,
\frac{2 q\, m_D^2}{(q^2+m_D^2)^2}
\frac{1}{N_r}\sum_{i=1}^{N_r}\left(1\mp \frac{\sin(q r_i)}{qr_i}\right)\label{eq:dGmpdq-MCav}\,.
\end{equation}
Notice that the Monte Carlo average only enters into the interference factor.
Since
\begin{equation*}
1-\frac{\sin(q r_i)}{qr_i}<1.22\quad{\rm and}\quad 1+\frac{\sin(q r_i)}{qr_i}<2\quad
\forall\, r_i\in(0,+\infty)\,,    
\end{equation*}
the same inequalities hold for the weighted radial average of the above expressions. Thus Eq.~(\ref{eq:dGmpdq-MCav}) is well suited to randomly select the exchanged momentum $q$ through an acceptance-rejection method.}

{In the second approach one starts from the expectation value of the parity-flipping/conserving width--operator
\begin{equation}
\langle\Gamma_{\mp}\rangle = \overline{\Gamma}\int_0^\infty dr \int_0^\infty\!\!dq\frac{2q\, m_D^2}{(q^2+m_D^2)^2}\left[1\mp\frac{\sin(q\hat{r})}{q\hat{ r}}\right]|u_l(r)|^2\,,
\end{equation}
which involves a double integration over the pair separation $r$ and the exchanged momentum $q$. From the above expression one can define the following, \emph{process dependent}, marginal probability density,
\begin{equation}
P^{\rm int}_{\mp}(r) = \frac{1}{\langle\Gamma_\mp\rangle }\frac{d\langle\Gamma_{\mp}\rangle}{dr}=\frac{\overline\Gamma}{\langle\Gamma_\mp\rangle }  \int_0^\infty \!\!dq\,\frac{2q m_D^2}{(q^2+m_D^2)^2}\left[1\mp\frac{\sin(q r)}{q r}\right] |u_l(r)|^2
=\frac{\Gamma_\mp(r)|u_l(r)|^2}{\langle\Gamma_\mp\rangle}
\,, \label{eq:Gammma-accrejr}
\end{equation}
which is, by construction, normalized to unity and represents the \emph{probability density that a parity-flipping/conserving transition involves a pair of size $r$}. By differentiating the above expression with respect to $q$ one gets the joint probability density that a $-/+$ transition involves a pair with separation $r$ and momentum exchange $q$, namely:
\begin{equation}
 P^{\rm int}_\mp(r\cap q) =\frac{1}{\langle \Gamma_\mp\rangle} \frac{d\langle\Gamma_{\mp}\rangle}{dr\,dq}=\frac{\overline\Gamma}{\langle \Gamma_\mp\rangle}   \frac{2q m_D^2}{(q^2+m_D^2)^2}\left[1\mp\frac{\sin(q r)}{q r}\right] |u_l(r)|^2. \label{eq:Gammma-accrejq} 
\end{equation}
By exploting the chain rule
\begin{equation*}
 P^{\rm int}_\mp(r\cap q) =  P^{\rm int}_{\mp}(q\,|\,r)\,P^{\rm int}_\mp(r)
\end{equation*}
one gets the conditional probability density
\begin{equation}
P^{\rm int}_\mp(q \,|\,r) = \frac{P^{\rm int}_\mp(r \cap q)}{P^{\rm int}_\mp(r)}=\frac{\displaystyle{\frac{2\,q\, m_D^2}{(q^2+m_D^2)^2}\left[1\mp\frac{\sin(q r)}{q r}\right]}}{\displaystyle{\int_0^\infty\frac{2\,q\, m_D^2}{(q^2+m_D^2)^2}\left[1\mp\frac{\sin(q r)}{q r}\right]}}=\frac{\displaystyle{\overline{\Gamma}\,\frac{2\,q\, m_D^2}{(q^2+m_D^2)^2}\left[1\mp\frac{\sin(q r)}{q r}\right]} }{\Gamma_\mp(r)}\,.\label{eq:Gammma-accrejrq}  
\end{equation}
The procedure is thus the following: one first randomly selects a value of $r$ from the marginal probability density in Eq.~(\ref{eq:Gammma-accrejr}). Then, using this value of $r$, one selects a linear momentum $q$ from the conditional probability in Eq.~(\ref{eq:Gammma-accrejrq})}.

{We have verified that the two methods described above provide identical results within statistical uncertainties. In producing the numerical results presented in this paper, we have adopted the second approach.}

\section{Derivation of the constant $C$ in Eq.~(\ref{eq:HTLnear0})}
\label{App:small-r}
In this appendix we derive the constant $C$ entering the
short-distance expansion of the HTL parity-flipping width operator.
Starting from Eq.~(\ref{eq:Gammahat}), one can isolate the dimensionless width operator
\begin{equation}
\widehat{\Gamma}_-(\tilde r)
=
\int_0^\infty
\frac{2\tilde q\,d\tilde q}
{(\tilde q^2+1)^2}
\left[
1-\frac{\sin(\tilde q\tilde r)}
{\tilde q\tilde r}
\right].
\end{equation}
One then introduces an intermediate cutoff ${\overline\Lambda}$ satisfying the inequalities $1\ll\overline\Lambda\ll 1/\tilde r$ and splits the integration domain as follows \cite{Becher:2014oda}:
\begin{equation}
\widehat{\Gamma}_-(\tilde r)\equiv \widehat{\Gamma}_-^{\rm soft}(\tilde r)+\widehat{\Gamma}_-^{\rm hard}(\tilde r)
=
\int_0^{\overline\Lambda}
\frac{2\tilde q\,d\tilde q}
{(\tilde q^2+1)^2}
\left[
1-\frac{\sin(\tilde q\tilde r)}
{\tilde q\tilde r}
\right]+ \int_{\overline\Lambda}^\infty
\frac{2\tilde q\,d\tilde q}
{(\tilde q^2+1)^2}
\left[
1-\frac{\sin(\tilde q\tilde r)}
{\tilde q\tilde r}
\right]    
\end{equation}
In the soft contribution one is allowed to replace, within the integrand, the interference factor with its Taylor expansion truncated to the lowest non-trivial order,
\begin{equation}
\widehat\Gamma_-^{\rm soft}(\tilde r)\approx
\int_0^{\overline\Lambda}\frac{2\tilde q \,d\tilde q}{(\tilde q^2+1)^2} \frac{(\tilde q\tilde r)^2}{3!}=\frac{\tilde r^2}{6}\left[\ln(1+{\overline\Lambda}^2)+\frac{1}{1+\overline{\Lambda}^2}-1\right]\underset{\overline\Lambda\ll 1}{\approx}\frac{\tilde r^2}{3}\,\left(\ln\overline\Lambda-\frac{1}{2}\right)\,.\label{eq:Gamma-_soft-region}
\end{equation}
In the hard region, since $\tilde q\gg 1$, one instead simplifies the contribution arising from the gluon propagator:
\begin{equation}
\widehat\Gamma_-^{\rm hard}(\tilde r)\approx  \int_{\overline\Lambda}^\infty
\frac{2\tilde q\,d\tilde q}
{\tilde q^4}
\left[
1-\frac{\sin(\tilde q\tilde r)}
{\tilde q\tilde r}
\right]= \int_{\overline\Lambda}^\infty
\frac{2\tilde q\,d\tilde q}
{\tilde q^4}- \int_{\overline\Lambda}^\infty
\frac{2\tilde q\,d\tilde q}
{\tilde q^4}\frac{\sin(\tilde q\tilde r)}{\tilde q\tilde r}=\frac{1}{{\overline\Lambda}^2}-2\tilde r^2\int_{\overline\Lambda\tilde r}^\infty\frac{dx}{x^4}\sin x\,.    
\end{equation}
After integration by parts one finds:
\begin{equation}
\int_{\overline\Lambda\tilde r}^{\infty}\frac{dx}{x^4}\sin x=\frac{1}{2\overline\Lambda^2\tilde r^2}+\frac{1}{6}\ln(\overline\Lambda\tilde r)+\frac{\gamma_E}{6}-\frac{11}{36}\,.   
\end{equation}
Therefore, for the hard contribution one gets:
\begin{equation}
\widehat\Gamma_-^{\rm hard}(\tilde r)\approx-\frac{\tilde r^2}{3}\ln(\overline\Lambda\tilde r)-\tilde r^2\left(\frac{\gamma_E}{3}-\frac{11}{18}\right)\,.\label{eq:Gamma-_hard-region}    
\end{equation}
Finally, after summing Eqs.~\eqref{eq:Gamma-_soft-region} and~\eqref{eq:Gamma-_hard-region} one finds
\begin{equation}
\widehat\Gamma_-(\tilde r)\approx\frac{\tilde r^2}{3}\left[\ln\frac{1}{\tilde r}+\left(\frac{4}{3}-\gamma_E\right)\right]\,,    
\end{equation}
in which the dependence on the intermediate cutoff $\overline\Lambda$ cancels.

Comparing this result with Eq.~(\ref{eq:HTLnear0}), one identifies
\begin{equation}
C=\frac{4}{3}-\gamma_E.
\end{equation}

\end{document}